\newcommand{\paperstyle}{%
  \IfFileExists{icml2027.sty}{\usepackage{icml2027}}{\usepackage{portbench-preview-icml2027}}}
\newcommand{\paperbibliography}{%
  \IfFileExists{iclr2027_conference.bib}{\bibliography{iclr2027_conference}}{\bibliography{portbench-preview-iclr2027_conference}}%
  \IfFileExists{icml2027.bst}{\bibliographystyle{icml2027}}{\bibliographystyle{portbench-preview-icml2027}}}
\documentclass{article}
\usepackage[T1]{fontenc}
\usepackage{microtype}
\usepackage{graphicx}
\usepackage{booktabs}
\PassOptionsToPackage{hyphens}{url}
\usepackage{hyperref}
\PassOptionsToPackage{preprint}{icml2027}
\PassOptionsToPackage{preprint}{portbench-preview-icml2027}
\paperstyle
\hypersetup{pdfsubject={Dragstrip: CPU-to-GPU efficiency benchmark}}
\usepackage{amsmath,amssymb}
\usepackage{longtable,tabularx}
\usepackage{balance}
\usepackage{placeins,refcount,zref-savepos}
\usepackage{pifont,xspace}
\usepackage{tikz}
\usetikzlibrary{arrows.meta,positioning,calc,svg.path}
\usepackage{pgfplots}
\pgfplotsset{compat=1.18}
\usepackage{colortbl}
\definecolor{pbZebra}{HTML}{ECECE9}

\newcommand{\bench}{\textsc{Dragstrip}\xspace}
\newcommand{\pbgraphic}[2]{\IfFileExists{#2}{\includegraphics[width=#1]{#2}}{\fbox{\parbox{#1}{\centering\small Figure file \texttt{\detokenize{#2}} not found.}}}}
\newcommand{\cmark}{\ding{51}}
\definecolor{pbAgentCodex}{HTML}{0072B2}
\definecolor{pbAgentClaude}{HTML}{D55E00}
\definecolor{pbAgentProximus}{HTML}{009E73}
\definecolor{pbAgentAntigravity}{HTML}{CC79A7}
\makeatletter
\@namedef{pbagent@Codex}{\tikz[baseline=-0.6ex]\fill[pbAgentCodex] (0,0) circle (2.1pt);}
\@namedef{pbagent@Claude Code}{\tikz[baseline=-0.6ex]\fill[pbAgentClaude] (0,2.7pt) -- (2.3pt,0) -- (0,-2.7pt) -- (-2.3pt,0) -- cycle;}
\@namedef{pbagent@Proximus}{\tikz[baseline=-0.6ex]\fill[pbAgentProximus] (-1.9pt,-1.9pt) rectangle (1.9pt,1.9pt);}
\@namedef{pbagent@Antigravity}{\tikz[baseline=-0.6ex]\fill[pbAgentAntigravity] (0,2.5pt) -- (2.3pt,-1.6pt) -- (-2.3pt,-1.6pt) -- cycle;}
\newcommand{\pbagent}[1]{\makebox[5.5pt][c]{\@nameuse{pbagent@#1}}\hspace{2.5pt}#1}
\makeatother
\newcommand{\pbparfill}{\setlength{\parfillskip}{0pt plus 0.33\linewidth}}
\pbparfill
\newcommand{\pbgoodbreak}{\par\penalty-9000 }
\renewcommand{\textfraction}{0.15}
\makeatletter
\let\pb@makecol\@makecol
\def\@makecol{%
  \setbox\z@\vbox{\unvcopy\@cclv}\dimen@=\vsize \advance\dimen@-\ht\z@ \xdef\pb@slack{\the\dimen@}%
  \pb@makecol\typeout{PortBench column: page \thepage, \if@firstcolumn first\else second\fi, badness \the\badness, slack \pb@slack}}
\makeatother
\DeclareCaptionJustification{pbjustified}{\pbparfill}
\newcommand{\pbcheckmainpages}{%
  \typeout{PortBench body endpoint: current=\thepage, saved page=\getpagerefnumber{pb:mainend}, x=\zposx{pb:mainendpos}sp, y=\zposy{pb:mainendpos}sp.}%
  \ifnum\getpagerefnumber{pb:mainend}=0\relax
    \PackageWarningNoLine{PortBench}{Body endpoint unresolved; rerun LaTeX}%
  \else
    \ifnum\getpagerefnumber{pb:mainend}=8\relax
      \ifdim\zposx{pb:mainendpos}sp<.5\paperwidth
        \PackageWarningNoLine{PortBench}{Check body occupancy: conclusion is not in page 8's right column}%
      \else
        \ifdim\zposy{pb:mainendpos}sp>105pt
          \PackageWarningNoLine{PortBench}{Check body occupancy: conclusion does not reach the bottom of page 8}%
        \fi
      \fi
    \else
      \PackageWarningNoLine{PortBench}{Body ends on page \getpagerefnumber{pb:mainend}; target is eight full pages}%
    \fi
  \fi}
\newcommand{\statntasks}{258}
\newcommand{\statndomains}{108}
\newcommand{\statngroups}{16}
\newcommand{\statnexact}{219}
\newcommand{\statnnumeric}{39}

\newcommand{\statncasesmin}{4}
\newcommand{\statncasesmax}{24}
\newcommand{\statcpulocmed}{223}
\newcommand{\statcpulocmin}{70}
\newcommand{\statcpulocmax}{725}
\newcommand{\statreflocmed}{311}
\newcommand{\statreflocmin}{87}
\newcommand{\statreflocmax}{941}
}
\icmltitlerunning{Dragstrip: Measuring GPU Optimization by Coding Agents}
\begin{document}
\twocolumn[
\icmltitle{Dragstrip: Measuring GPU Optimization by Coding Agents\\
as Pass Rates Approach Saturation}
\begin{icmlauthorlist}
\icmlauthor{Mingzhe Du}{nus,ntu}
\icmlauthor{Anh Tuan Luu}{ntu,vin}
\icmlauthor{Dong Huang}{nus}
\icmlauthor{See-Kiong Ng}{nus}
\end{icmlauthorlist}
\icmlaffiliation{nus}{National University of Singapore}
\icmlaffiliation{ntu}{Nanyang Technological University}
\icmlaffiliation{vin}{CAIR, VinUniversity}
\icmlcorrespondingauthor{Mingzhe Du}{mingzhe@nus.edu.sg}
\icmlkeywords{Coding agents, CPU-to-GPU code generation, GPU optimization, benchmark reliability}
\vskip 0.3in
]
\printAffiliationsAndNotice{}

\begin{abstract}
A high pass rate can hide large differences in the speed of generated GPU programs. We introduce \bench, a benchmark that asks coding agents to port 258 OpenMP C++ programs to CUDA. Its public grader checks outputs on hidden inputs and times each submission against a direct CUDA port on an NVIDIA H100. Timing covers the entire program, including host computation and data transfers. We evaluate fifteen model--agent configurations. Pass rate is the fraction of tasks an agent solves, and \emph{speedup coverage} is the fraction on which it also exceeds a target speedup. Every task has a passing submission, but only 169 have one with a speedup above $10\times$. The four configurations with the highest pass rates solve 95--97\% of tasks, yet their tenfold coverage ranges from 29\% to 59\%. Astra~6.2 passes one fewer task than Sol~6.1 but exceeds $10\times$ on 153 tasks, compared with 74 for Sol. Astra also achieves a higher speedup on 232 of the 246 tasks both solve. Even at nearly identical pass rates, the choice of agent can more than double the number of programs that meet a performance target.
\end{abstract}

\section{Introduction}
\label{sec:intro}

\suppressfloats[t]
\begin{figure}[t]
\centering
\input{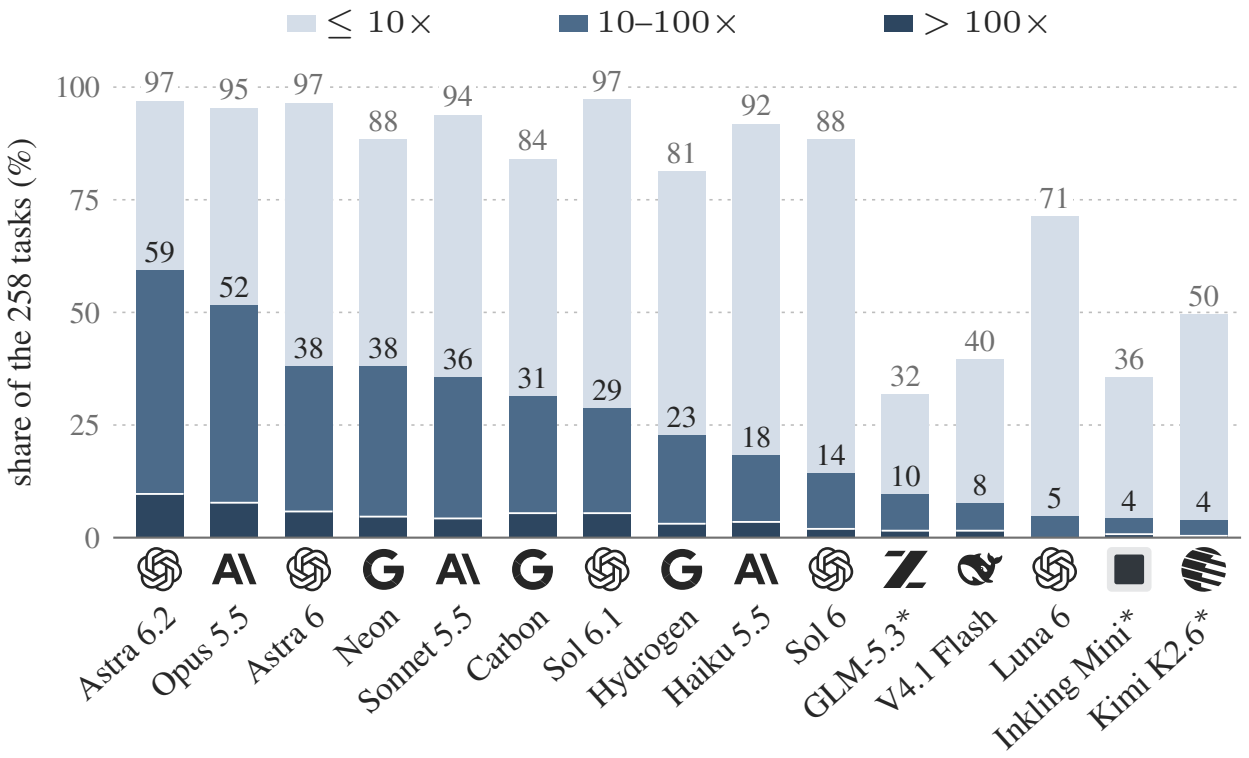}
\caption{\textbf{How often does a correct port run faster?} Each bar shows the share of all 258 tasks that a configuration passes, split by speedup over the CUDA reference. Labels give the pass rate and the share above $10\times$, which determines the order. Icons identify model developers. Asterisks mark self-hosted models.}
\label{fig:teaser}
\end{figure}

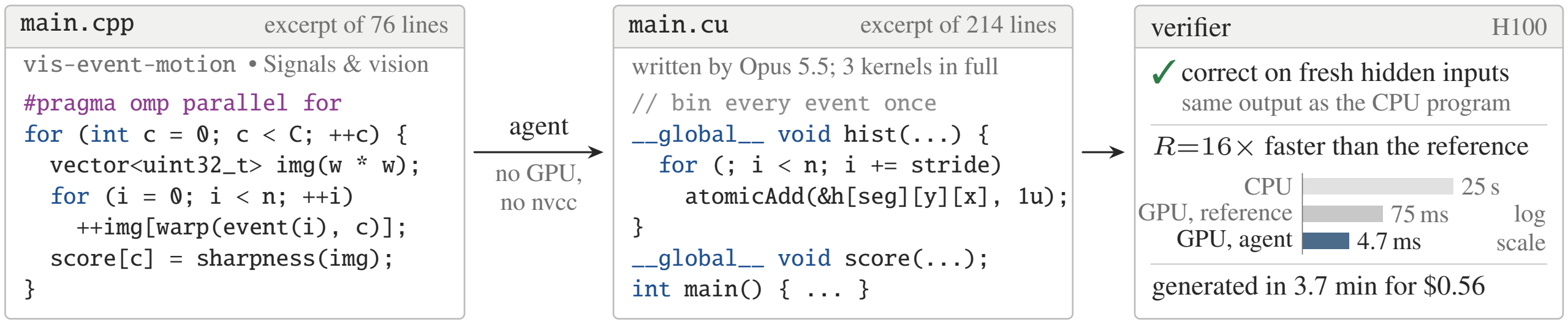
\begin{figure*}[t]
\centering
\begingroup
\definecolor{pbInk}{HTML}{262626}
\definecolor{pbMute}{HTML}{707070}
\definecolor{pbRule}{HTML}{BDBDBD}
\definecolor{pbHead}{HTML}{F1F1EF}
\definecolor{pbKw}{HTML}{1D4F91}
\definecolor{pbPp}{HTML}{8B3A8F}
\definecolor{pbCm}{HTML}{8C8C8C}
\definecolor{pbOk}{HTML}{2D7D46}
\definecolor{pbRef}{HTML}{C8C8C8}
\definecolor{pbSlow}{HTML}{D4DDE8}
\definecolor{pbFast}{HTML}{4C6B8A}
\definecolor{pbDeep}{HTML}{2D4660}
\newcommand\pbtt{\fontfamily{txtt}\fontsize{5.8}{7.1}\selectfont\frenchspacing}
\newcommand\pbsmall{\fontsize{6.3}{7.4}\selectfont}
\newcommand\pbtiny{\fontsize{5.7}{6.6}\selectfont}
\newcommand\pbkw[1]{\textcolor{pbKw}{#1}}
\newcommand\pbpp[1]{\textcolor{pbPp}{#1}}
\newcommand\pbcm[1]{\textcolor{pbCm}{#1}}
\newcommand\pbin{\hphantom{xx}}
\newcommand\pbcard[6]{%
  \begin{scope}
    \clip[rounded corners=1.6pt] (#1,#2) rectangle ++(#3,-#4);
    \fill[white] (#1,#2) rectangle ++(#3,-#4);
    \fill[pbHead] (#1,#2) rectangle ++(#3,-0.34);
  \end{scope}
  \draw[pbRule,line width=0.4pt] (#1,#2-0.34) -- ++(#3,0);
  \draw[pbRule,line width=0.5pt,rounded corners=1.6pt] (#1,#2) rectangle ++(#3,-#4);
  \node[anchor=west,inner sep=0pt,text=pbInk] at (#1+0.12,#2-0.17) {#5};
  \node[anchor=east,inner sep=0pt,font=\pbtiny,text=pbMute] at (#1+#3-0.12,#2-0.17) {#6};}
\begin{tikzpicture}[x=1cm,y=1cm,line cap=round,scale=1.34,transform shape]
\pbcard{0}{2.78}{3.70}{2.52}{\pbtt\fontsize{6.2}{7}\selectfont main.cpp}{excerpt of 76 lines}
\node[anchor=north west,inner sep=0pt,text=pbMute] at (0.14,2.39)
  {{\pbtt vis-event-motion}\hspace{0.10cm}{\pbtiny \textbullet\ Signals \& vision}};
\node[anchor=north west,inner sep=0pt,align=left,font=\pbtt,text=pbInk] at (0.14,2.08) {%
\pbpp{\#pragma omp parallel for}\\
\pbkw{for} (\pbkw{int} c = 0; c < C; ++c) \{\\
\pbin vector<uint32\_t> img(w * w);\\
\pbin\pbkw{for} (i = 0; i < n; ++i)\\
\pbin\pbin ++img[warp(event(i), c)];\\
\pbin score[c] = sharpness(img);\\
\}};
\draw[-{Stealth[length=1.7mm,width=1.4mm]},line width=0.6pt,pbInk] (3.78,1.60) -- (4.82,1.60);
\node[anchor=south,inner sep=0pt,font=\pbsmall,text=pbInk] at (4.30,1.69) {agent};
\node[anchor=north,inner sep=0pt,align=center,font=\pbtiny,text=pbMute] at (4.30,1.51) {no GPU,\\no nvcc};
\pbcard{4.90}{2.78}{3.70}{2.52}{\pbtt\fontsize{6.2}{7}\selectfont main.cu}{excerpt of 214 lines}
\node[anchor=north west,inner sep=0pt,font=\pbtiny,text=pbMute] at (5.04,2.37)
  {written by Opus~5.5; 3 kernels in full};
\node[anchor=north west,inner sep=0pt,align=left,font=\pbtt,text=pbInk] at (5.04,2.08) {%
\pbcm{// bin every event once}\\
\pbkw{\_\_global\_\_ void} hist(...) \{\\
\pbin\pbkw{for} (; i < n; i += stride)\\
\pbin\pbin atomicAdd(\&h[seg][y][x], 1u);\\
\}\\
\pbkw{\_\_global\_\_ void} score(...);\\
\pbkw{int} main() \{ ... \}};
\draw[-{Stealth[length=1.7mm,width=1.4mm]},line width=0.6pt,pbInk] (8.68,1.60) -- (9.02,1.60);
\pbcard{9.10}{2.78}{3.45}{2.52}{\fontsize{6.4}{7}\selectfont verifier}{H100}
\node[anchor=north west,inner sep=0pt,font=\fontsize{7.5}{8}\selectfont,text=pbOk] at (9.23,2.35) {\ding{51}};
\node[anchor=north west,inner sep=0pt,font=\pbsmall,text=pbInk] at (9.47,2.33)
  {correct on fresh hidden inputs};
\node[anchor=north west,inner sep=0pt,font=\pbtiny,text=pbMute] at (9.47,2.08)
  {same output as the CPU program};
\draw[pbRule,line width=0.3pt] (9.23,1.82) -- (12.42,1.82);
\node[anchor=north west,inner sep=0pt,font=\pbsmall,text=pbInk] at (9.23,1.74)
  {$R{=}16{\times}$ faster than the reference};
\foreach \name/\len/\val/\col/\ink/\y in {%
    CPU/1.215/25\,s/pbRef!55/pbMute/1.325,
    {GPU, reference}/0.647/75\,ms/pbRef/pbMute/1.105,
    {GPU, agent}/0.376/4.7\,ms/pbFast/pbInk/0.885}{
  \node[anchor=east,inner sep=0pt,font=\pbtiny,text=\ink] at (10.38,\y) {\name};
  \fill[\col] (10.45,\y-0.065) rectangle ++(\len,0.13);
  \node[anchor=west,inner sep=0pt,font=\pbtiny,text=\ink] at (10.45+\len+0.06,\y) {\val};}
\draw[pbMute,line width=0.3pt] (10.45,1.43) -- (10.45,0.78);
\node[anchor=east,inner sep=0pt,align=right,font=\pbtiny,text=pbMute] at (12.42,0.995) {log\\scale};
\draw[pbRule,line width=0.3pt] (9.23,0.70) -- (12.42,0.70);
\node[anchor=north west,inner sep=0pt,font=\pbsmall,text=pbInk] at (9.23,0.62)
  {generated in 3.7 min for \$0.56};
\end{tikzpicture}
\endgroup
\caption{\textbf{From a CPU program to a graded CUDA port.} In \texttt{vis-event-motion} (\ificmlshowauthors\texttt{elfsong/cpu2gpu@1.5.4}\else version~1.5.4\fi), the direct implementation rebuilds an image for each candidate motion. Opus~5.5 bins each event once and reuses the resulting histograms. The verifier checks the output on fresh hidden inputs. Over eight paired H100 rounds, the reference takes 75\,ms and the submission 4.7\,ms (geometric means), a $16\times$ speedup. The score uses the CUDA reference as its baseline. We show the CPU time for context.}
\label{fig:overview}
\end{figure*}

Correct solutions to the same programming problem can vary widely in runtime \citep{du2024mercury,qing2025effibenchx}. When coding agents port a CPU program to CUDA, that variation can arise even if they write identical GPU kernels. Consider two ports that use one kernel to fill an array and a second kernel to process it. One port leaves the array in GPU memory between calls. The other copies it back to the CPU and then transfers it to the GPU again. Both return the same answer, but a benchmark that times the two kernels in isolation misses the entire cost of that round trip.

When several coding agents solve nearly every task, their pass rates give a developer little basis for choosing among them. To compare performance, a benchmark must specify which parts of a program it times and which implementation serves as the baseline. KernelBench and ParEval measure individual kernels \citep{ouyang2025kernelbench,nichols2024pareval}. AccelEval times whole programs, primarily against sequential CPU code \citep{song2026acceleval}. That comparison includes the benefit of moving work to the GPU. A port that easily beats the CPU program may offer little improvement over a straightforward CUDA implementation. We ask how often an agent can improve on this GPU baseline and by how much (Figure~\ref{fig:teaser}).

We built \bench to measure these gains. Each of its \statntasks{} tasks pairs an OpenMP C++ program with a direct CUDA port (Figure~\ref{fig:overview}). The agent receives the CPU source and public examples and writes a single CUDA file in a CPU-only environment. A separate grader checks the submission on fresh hidden inputs. It then runs the submission and the CUDA reference on the same H100 with the same timing input, alternating which runs first over eight rounds. We time both programs end to end, including input generation, host computation, data transfers and GPU kernels. In the example above, the measured speedup includes the time saved by keeping the array in GPU memory.

We compare fifteen model--agent configurations across four frameworks (Codex, Claude Code, Antigravity and Proximus). Averaging speedups only over successful ports can favor agents that fail on difficult tasks. We therefore use all \statntasks{} tasks as the denominator for both pass rate and speedup coverage. At $10\times$, a task counts toward coverage only if the port passes and runs more than ten times as fast as the CUDA reference. We compare two agents' speedups directly on tasks both solve.

We use a paired bootstrap to estimate how much the choice of tasks affects each comparison. Retesting a program on fresh inputs tells us whether its speedup persists. To see whether the agent can reproduce that gain, we ask it to solve the task again from scratch and compare its new programs on five shared input sets. Because the CUDA reference usually supplies the expected answer, we also check its output against the original CPU program.

\textbf{RQ1: Can speedups distinguish agents with similar pass rates?}
Under the same one-hour limit in Codex, Sol~6.1 passes 251 tasks and Astra~6.2 passes 250. Requiring a speedup above $10\times$ reverses their order. Astra meets that target on 153 tasks and Sol on 74, a gap of 30.6 percentage points (paired 95\% task-bootstrap interval $[24.8,36.4]$). Astra also leads at $5\times$ and $20\times$. On the 246 tasks both agents solve, Astra records a higher speedup on 232. The median ratio of Astra's speedup to Sol's is $1.95$. We then select 60 of these tasks and give each agent three fresh attempts per task. Astra clears $10\times$ on 31 to 34 tasks per round, compared with 12 to 14 for Sol (Section~\ref{sec:gap}).

\textbf{RQ2: Which differences survive regrading, regeneration and oracle audits?}
When we retest the original Astra and Sol programs on fresh inputs, the winner by median speedup stays the same on all 60 tasks. The initial lead was at least 50\% on 46 of them. Narrow leads prove less stable. When we regrade submissions from seven October runs six weeks later, the leader changes on 26 of 251 tasks, including 16 of 39 with initial leads below 10\%. In a separate replay on five shared input sets, the runner-up wins 10 of 57 contests with leads below 20\%, compared with one of 30 with larger leads.

On the 60 tasks from RQ1, Astra~6.2, Sol~6.1 and DeepSeek each produce three fresh solutions per task. Two Astra programs on the same inputs disagree about clearing $10\times$ in 9.8\% of comparisons. For one program on different inputs, the rate is 4.1\%. We find a similar gap for Sol and DeepSeek. Repeated tests can also reproduce a grading error. On one of the five defective tasks we identified, six independently written programs all returned higher counts than the grader expected. The CPU and CUDA references agreed because both applied a rounding rule absent from the specification. Correcting that rule let all six programs pass unchanged (Section~\ref{sec:reliability}).

\textbf{RQ3: How do reference strength and host time shape measured speedups?}
We group tasks by how much faster the CUDA reference runs than the original CPU program. In the October runs, the median best speedup over CUDA falls from $34\times$ in the weakest third to $5.7\times$ in the strongest. The same winning programs show the opposite trend against the CPU, with median speedups rising from $233\times$ to $1{,}944\times$. Profiling also reveals where the gains come from. On 29 of 62 profiled ports above $100\times$, most savings come from shorter intervals with no GPU activity, including host computation and synchronization waits (Section~\ref{sec:attribution}).

We make three contributions to the evaluation of GPU programs written by coding agents.\par\nobreak
\begingroup\makeatletter\@beginparpenalty=\@M\makeatother
\begin{itemize}\itemsep 0pt\topsep 2pt\parsep 0pt
\item \textbf{A whole-program benchmark.} \bench pairs executable CPU specifications with fixed CUDA references and a public H100 grader that checks correctness and measures end-to-end speedups (Sections~\ref{sec:benchmark}--\ref{sec:protocol}).
\item \textbf{A reliability study.} We replay close contests on shared inputs, compare repeated attempts by the same agent and audit all \statntasks{} CUDA references against the original CPU programs.
\item \textbf{An analysis of speedups.} We compare each CUDA reference with the original CPU program and use traces from 1,504 ports to estimate how much time the agents save in kernels, during transfers and on the host.
\end{itemize}
\endgroup
}
\section{Related Work}
\label{sec:related}

\paragraph{Evaluating generated code.}
Functional tests can miss security flaws \citep{wu2026lastsecure} and give little basis for choosing the faster of two correct programs. The choice of baseline shapes how we assess speed. Mercury's Beyond metric places a generated Python program in an empirical distribution of runtimes \citep{du2024mercury}. EffiBench-X compares programs in six languages with expert implementations \citep{qing2025effibenchx}. Both approaches reveal substantial variation among correct solutions.

For GPU programs, the boundary of the timed region matters as well. KernelBench measures individual PyTorch kernels with $\mathrm{fast}_p$, the basis for our coverage metric \citep{ouyang2025kernelbench}. ParEval studies parallel routines \citep{nichols2024pareval} and ParEval-Repo studies migration between GPU platforms \citep{davis2025parevalrepo}. Even the form of the source affects the result. Across twelve HPC kernels, \citet{mukunoki2026deoptreopt} find that undoing CPU optimizations before translation helps some kernel--model pairs more than others. AccelEval comes closest to our setting, timing 42 whole-program CUDA ports at three scales against mostly sequential CPU baselines \citep{song2026acceleval}. We time two CUDA implementations at the same scale, including their host code.

In SWE-Perf, GSO and SWE-fficiency, the agent can build on an existing repository \citep{he2026sweperf,shetty2025gso,ma2025swefficiency}. In numerical optimization, AlgoTune gives agents a chance to profile their code and revise it as they work \citep{press2025algotune}. On GPUPhysBench, even with GPU access, the fastest system passes all 50 simulations but reaches 90\% of expert speed on just 22\% of them \citep{sun2026gpuphysbench}. Our main study measures what an agent can do before receiving feedback from the H100 verifier.

\paragraph{Reliability of performance measurements.}
A speedup can change even when the code stays fixed. KernelBench-Verified studies the effects of baseline precision and input distributions \citep{zhang2026kernelbenchverified}. Omokage checks throughput against validated roofline bounds on 30 PolyBench kernels \citep{zhang2026omokage}. OAK-Forge examines how noise affects adaptive tuning decisions \citep{liu2026oakforge}. Our repeated runs let us ask how much variation comes from changing the program. We compare solutions on identical inputs and use repeated measurements of each solution on different inputs as a baseline.

A faulty checker can keep a correct program out of the timing results altogether. Mutation tests expose errors that GPU benchmark checkers miss \citep{du2026measuringchecker}. Fresh inputs make answers harder to memorize, even if the algorithm appeared in training \citep{wu2025antileakbench}. They offer little protection against an incorrect reference. When several ports agree on an answer the verifier rejects, we replay the input on the CPU and vary the compiler settings.
}
\section{The Dragstrip Benchmark}
\label{sec:benchmark}

\subsection{Task Definition}
\label{sec:anatomy}

A task gives the agent an OpenMP C++ program $f$, a description of its inputs and a set of public examples. The agent writes a CUDA program $g$ with the same interface. The original CPU source resolves any ambiguity in the description. For hidden inputs drawn from a generator $G$, the task's comparator $\mathcal{C}$ defines the output requirement
\[
\mathcal{C}\bigl(f(x),g(x)\bigr)=1 \quad \text{for every test input } x.
\]
Each executable reads a seed and a few parameters, generates its arrays locally, and prints summaries, samples or hashes. The verifier can therefore change the contents of a large array simply by changing the seed in a small input file. We include the time each program spends generating its data. For each task a direct CUDA port $g_{\mathrm{ref}}$ supplies the timing baseline and, in most grades, the expected output (Figure~\ref{fig:overview}). We check disputed outputs by replaying the input with the CPU program $f$ (Section~\ref{sec:reliability}).

On \texttt{astro-dedisp}, for example, the program flags channels in a signal, shifts them by integer delays and searches for pulses with boxcar filters. The same code must handle a single channel, zero dispersion and inputs with no injected pulse. An agent could write separate kernels for the shift and the search. Leaving the shifted data on the GPU between these stages would save a round trip through host memory, without speeding up either kernel. For a sufficiently short stage, running it on the CPU could cost less than launching a kernel. Both choices affect the time we measure. We impose no minimum fraction of runtime in GPU kernels.

\pbgoodbreak
\subsection{Composition and Construction}
\label{sec:construction}

We began with descriptions of computational problems and used coding agents to help draft deterministic OpenMP programs and direct CUDA ports (Appendix~\ref{app:authoring}). We specified seeded inputs, compact outputs and explicit reduction orders, removed 63 duplicates and checked the references against CPU runs. Of the \statntasks{} tasks, \statnexact{} require exact agreement and \statnnumeric{} allow numerical tolerances. Each has \statncasesmin--\statncasesmax{} correctness cases. Median program length is \statcpulocmed{} lines for CPU code and \statreflocmed{} for CUDA references.

\label{sec:categories}
We group \statndomains{} domains into \statngroups{} categories of 5--32 tasks using a mapping independent of agent scores (Appendix~\ref{app:tasks}). Most tasks (250 of 258) use standard algorithms. Sparse indexing, sequential dependencies and exact arithmetic recur in domains as different as graph traversal and signal processing. To check for overlap in implementation, we normalize identifiers in the CPU sources and compare sets of six consecutive tokens. The median Jaccard similarity to the closest other task is 0.24. The only tasks above 0.5 are three particle simulations and four graph workloads.

\subsection{Generation Environment}
\label{sec:environment}

Each agent has eight CPU cores, 16\,GB of RAM, a C++ compiler and public tests. It can run the CPU program, inspect intermediate results and test ideas on the host. The main evaluation supplies neither a GPU nor a CUDA compiler. A separate pilot measures the effect of giving agents feedback from the H100 verifier (Appendix~\ref{app:feedback}).

The agent submits only \texttt{main.cu}. On the grading host, the verifier compiles this file for the target GPU with \texttt{nvcc -O3 -arch=sm\_90 -std=c++17}. Submissions may use the CUDA runtime and header-only libraries such as CUB and Thrust. The verifier rejects submissions that link against external numerical libraries.
}
\section{Evaluation Protocol}
\label{sec:protocol}

\subsection{Correctness and Timing}
\label{sec:gate}

A \emph{grade} is one evaluation of a submitted program. For each grade, the verifier draws a fresh seed for hidden correctness cases and a larger timing input. We cache one CPU runtime per task and check the CUDA reference against CPU outputs. The verifier normally uses this reference to produce expected outputs on fresh inputs and logs which program supplied them. Exact comparison ignores trailing whitespace on each line. Numerical comparison requires aligned tokens, finite values and $|x-y|\leq\epsilon_{\mathrm{abs}}+\epsilon_{\mathrm{rel}}|x|$ for each expected value $x$ and reported value $y$. A build error, wrong answer, crash or timeout earns zero.

\label{sec:timing}
The candidate and reference run on the same NVIDIA H100 80GB GPU with the same timing input. After one warm-up each, they run back to back for eight rounds, alternating which runs first. The verifier checks outputs again during timing. An in-process timer brackets \texttt{main()} after CUDA context initialization and includes input generation, host computation, transfers and kernels. Each task has one timing scale. Leaderboard submissions draw inputs independently. For the matched comparisons in Sections~\ref{sec:gap} and~\ref{sec:reliability}, we verify that input hashes agree across ports.

\subsection{Separating Reliability from Optimization}
\label{sec:score}

Let $C_j$ indicate whether a submission passes task $j$. The pass rate is $P=N^{-1}\sum_j C_j$. For each passing grade, we divide the reference time by the candidate time in each round $i$ and take the geometric mean of the eight ratios,
\[
r_{ji}=\frac{t_{\mathrm{ref},ji}}{t_{\mathrm{agent},ji}},\qquad
R_j=\exp\left(\frac18\sum_{i=1}^{8}\log r_{ji}\right).
\]
With repeated grades, a port is valid only if it passes every grade. We use its median $R_j$ across grades. The \emph{leader} is the valid port with the highest observed speedup on a task.

Adapting KernelBench's $\mathrm{fast}_p$ metric \citep{ouyang2025kernelbench}, we define \emph{speedup coverage} at threshold $p$ as
\begin{equation}
F_p=\frac{1}{N}\sum_{j=1}^{N}\mathbf{1}[C_j=1\ \text{and}\ R_j>p],\quad p>0.
\label{eq:fast}
\end{equation}
A submission that fails or never arrives counts against both $P$ and $F_p$. Both denominators include all $N=258$ tasks, even those with unresolved service errors. We report $F_1$, $F_{10}$ and $F_{100}$ (Table~\ref{tab:fullsuite}). Among the four highest-scoring configurations, 245--250 ports beat the reference, while just 14--25 beat it by more than $100\times$. At $10\times$ the counts spread out, from 74 to 153. An extreme speedup cannot dominate this comparison. Once a port clears $10\times$, increasing its speedup from $11\times$ to $1000\times$ leaves $F_{10}$ unchanged. Section~\ref{sec:gap} also considers intermediate thresholds.

To distinguish gains within each band, we also assign a continuous score to each grade,
\begin{equation}
S_j=\begin{cases}
\frac18\sum_{i=1}^{8}\operatorname{clip}(\log_{10}r_{ji},0,4),&C_j=1,\\
0,&C_j=0
\end{cases}.
\label{eq:score}
\end{equation}
We average $S_j$ over grades for valid ports and assign zero to any port that fails a grade. Each task contributes at most $4/N$ to the suite mean $\bar S=N^{-1}\sum_j S_j$. Clipping each round separately can yield $S_j>0$ even when $R_j\leq1$, so $10^{\bar S}$ has no direct interpretation as a geometric mean speedup. For $P>0$, we can decompose the score as
\begin{equation}
\bar S=P\,\bar S_{\mathrm{valid}},\qquad
\bar S_{\mathrm{valid}}=\frac{\sum_{j:C_j=1}S_j}{\sum_j C_j},
\label{eq:decomposition}
\end{equation}
where $\bar S_{\mathrm{valid}}$ is the mean score over passing tasks. An agent that makes modest gains on nearly every task can have the same suite score as one that makes large gains on the few tasks it solves.

\subsection{Uncertainty and Resources}
\label{sec:integrity}

To estimate how much the choice of tasks matters, we draw 10,000 bootstrap samples of 258 tasks with replacement. Each draw uses the same tasks for all fifteen configurations, keeping the submissions and grades fixed. This gives the intervals in Table~\ref{tab:fullsuite}. When comparing neighbors in the observed ranking, we hold the pairs fixed and report pointwise intervals without adjusting for selection or multiple testing. We also recompute the ranking with equal weight per category or per domain.

We exclude setup, grading and discarded retries from generation time and cost. We estimate API-equivalent cost from logged charges or token counts at published rates. Cost comparisons use the 254 tasks with complete records in the October cohort and omit configurations without usage logs.
}

\begin{table*}[t]
\centering
\caption{\textbf{Correctness and speed on all 258 tasks.} $P$ is the pass rate. $F_p$ is the percentage of all tasks on which a valid port runs more than $p$ times as fast as the direct CUDA reference. $\bar S$ averages scores over all tasks and $\bar S_{\mathrm{valid}}$ over passing tasks. Brackets give 95\% task-bootstrap intervals. Bold and underlining mark the highest and second-highest values. $^{\ast}$ denotes self-hosted models.}
\label{tab:fullsuite}
\begingroup
\footnotesize
%
%
%
%
%
\definecolor{pbThinkingTile}{HTML}{E6E7E8}
\definecolor{pbThinkingInk}{HTML}{31373D}
\tikzset{
  pics/pb-openai/.style={code={
    \fill[even odd rule] svg {
      M-2.795 3.342V5.602C-2.795 5.792 -2.723 5.935 -2.557 6.03L1.986 8.646C2.605 9.003 3.342 9.169 4.103
      9.169C6.957 9.169 8.765 6.957 8.765 4.603C8.765 4.436 8.765 4.246 8.741 4.056L4.031 6.815C3.77 6.981
      3.436 6.981 3.175 6.815L-2.795 3.342L-2.795 3.342ZM7.814 -5.458V-0.06C7.814 0.273 7.671 0.51 7.385
      0.677L1.415 4.15L3.365 5.268C3.509 5.363 3.697 5.363 3.841 5.268L8.384 2.651C9.693 1.891 10.573 0.273
      10.573 -1.297C10.573 -3.105 9.503 -4.77 7.813 -5.46L7.814 -5.458ZM-4.198 -0.703 -6.148 0.439C-6.315
      0.534 -6.387 0.677 -6.387 0.867V6.101C-6.387 8.646 -4.437 10.573 -1.796 10.573C-0.796 10.573 0.131
      10.24 0.916 9.645L-3.77 6.933C-4.055 6.767 -4.198 6.529 -4.198 6.196V-0.702L-4.198 -0.703ZM0 -3.128
      -2.795 -1.558V1.772L0 3.342L2.795 1.772V-1.558L0 -3.128ZM1.796 -10.358C0.796 -10.358 -0.131 -10.026
      -0.916 -9.431L3.77 -6.719C4.055 -6.553 4.198 -6.315 4.198 -5.982V0.916L6.172 -0.226C6.339 -0.321 6.41
      -0.464 6.41 -0.654V-5.887C6.41 -8.432 4.436 -10.359 1.796 -10.359V-10.358ZM-3.841 -5.055 -8.385
      -2.438C-9.693 -1.677 -10.573 -0.06 -10.573 1.51C-10.579 3.335 -9.479 4.981 -7.79 5.673L-7.79
      0.25C-7.79 -0.083 -7.647 -0.321 -7.362 -0.488L-1.415 -3.937L-3.365 -5.055C-3.509 -5.15 -3.697 -5.15
      -3.841 -5.055H-3.841ZM-4.103 -8.955C-6.791 -8.955 -8.765 -6.934 -8.765 -4.436C-8.765 -4.246 -8.741
      -4.056 -8.718 -3.866L-4.032 -6.576C-3.746 -6.743 -3.461 -6.743 -3.176 -6.576L2.794 -3.128V-5.388C2.794
      -5.578 2.724 -5.721 2.557 -5.816L-1.986 -8.432C-2.605 -8.789 -3.342 -8.955 -4.103 -8.955H-4.103ZM1.796
      -11.785C4.622 -11.785 7.057 -9.797 7.623 -7.029C10.287 -6.339 12 -3.84 12 -1.296C12 0.369 11.287 1.986
      10.002 3.152C10.121 3.652 10.192 4.151 10.192 4.65C10.192 8.051 7.433 10.597 4.246 10.597C3.604 10.597
      2.986 10.502 2.366 10.287C1.256 11.38 -0.237 11.994 -1.795 12C-4.621 12 -7.057 10.012 -7.622
      7.243C-10.287 6.553 -12 4.055 -12 1.51C-12 -0.156 -11.287 -1.773 -10.002 -2.938C-10.121 -3.438 -10.192
      -3.938 -10.192 -4.437C-10.192 -7.838 -7.433 -10.383 -4.246 -10.383C-3.604 -10.383 -2.986 -10.288
      -2.366 -10.074C-1.256 -11.167 0.238 -11.782 1.796 -11.787V-11.785Z
    };
  }},
  pics/pb-anthropic/.style={code={
    \fill[even odd rule] svg {
      M1.827 8.48H5.43L12 -8H8.397L1.827 8.48H1.827ZM-5.431 8.48H-1.664L4.906 -8H1.232L-0.111
      -4.539H-6.983L-8.327 -7.999H-12L-5.43 8.478L-5.431 8.48ZM-1.299 -1.479 -3.547 4.313 -5.795
      -1.48H-1.3L-1.299 -1.479Z
    };
  }},
  pics/pb-google/.style={code={
    \fill[even odd rule] svg {
      M11 -0.245C11 0.66 10.925 1.32 10.764 2.005H0.224V-2.078H6.41C6.286 -3.092 5.613 -4.62 4.116
      -5.647L4.095 -5.783L7.427 -8.313L7.657 -8.335C9.779 -6.417 11 -3.593 11 -0.245Z
      M0.225 -11C3.255 -11 5.799 -10.022 7.658 -8.335L4.116 -5.647C3.168 -6.295 1.896 -6.747 0.225
      -6.747C-2.663 -6.747 -5.231 -4.909 -6.161 -2.175L-6.293 -2.186L-9.758 -4.814L-9.803 -4.938C-7.957
      -8.531 -4.165 -11 0.225 -11Z
      M-6.16 -2.175C-6.406 -1.476 -6.533 -0.741 -6.537 0C-6.537 0.758 -6.399 1.491 -6.176 2.175L-6.182
      2.322L-9.69 4.992L-9.805 4.938C-10.589 3.41 -10.999 1.717 -11 0C-11 -1.772 -10.564 -3.447 -9.803
      -4.938L-6.161 -2.175L-6.16 -2.175Z
      M0.225 6.747C2.333 6.747 3.754 5.855 4.565 5.109L7.732 8.14C5.787 9.912 3.255 11 0.225 11C-4.166 11
      -7.957 8.531 -9.803 4.938L-6.173 2.175C-5.235 4.908 -2.665 6.745 0.225 6.747V6.747Z
    };
  }},
  pics/pb-zai/.style={code={
    \fill[even odd rule] svg {
      M0.105 10 -2.073 7.047H-11.347L-9.17 10H0.106H0.105ZM11.254 -7.048 9.078 -10H-0.164L2.01
      -7.048H11.254L11.254 -7.048ZM12 10 -2.736 -10H-12L2.736 10H12Z
    };
  }},
  pics/pb-deepseek/.style={code={
    \fill[even odd rule] svg {
      M11.748 7.518C11.494 7.642 11.384 7.405 11.236 7.284C11.185 7.245 11.142 7.194 11.099 7.148C10.727
      6.751 10.293 6.491 9.726 6.522C8.897 6.568 8.189 6.308 7.563 5.674C7.43 6.456 6.988 6.922 6.316
      7.222C5.964 7.378 5.608 7.533 5.361 7.872C5.189 8.113 5.142 8.382 5.056 8.646C5.001 8.806 4.946 8.969
      4.763 8.996C4.563 9.027 4.485 8.86 4.407 8.72C4.094 8.148 3.973 7.518 3.985 6.88C4.012 5.444 4.618 4.3
      5.823 3.487C5.96 3.394 5.995 3.3 5.952 3.164C5.87 2.884 5.772 2.612 5.686 2.331C5.631 2.152 5.549
      2.114 5.357 2.191C4.708 2.47 4.119 2.87 3.621 3.371C2.764 4.199 1.99 5.113 1.024 5.829C0.8 5.994 0.57
      6.151 0.335 6.3C-0.65 7.257 0.465 8.043 0.723 8.136C0.993 8.234 0.816 8.568 -0.056 8.564C-0.928 8.56
      -1.726 8.269 -2.743 7.88C-2.894 7.822 -3.05 7.776 -3.208 7.743C-4.158 7.922 -5.13 7.956 -6.091
      7.845C-7.976 7.635 -9.481 6.743 -10.588 5.222C-11.918 3.394 -12.231 1.316 -11.848 -0.85C-11.445 -3.134
      -10.279 -5.025 -8.488 -6.503C-6.63 -8.036 -4.491 -8.787 -2.05 -8.643C-0.568 -8.558 1.083 -8.359 2.944
      -6.783C3.414 -7.017 3.906 -7.11 4.724 -7.18C5.354 -7.239 5.96 -7.15 6.429 -7.052C7.164 -6.896 7.113
      -6.215 6.848 -6.091C4.693 -5.087 5.166 -5.496 4.735 -5.165C5.831 -3.869 7.481 -2.523 8.127 1.838C8.177
      2.185 8.134 2.403 8.127 2.683C8.123 2.853 8.162 2.92 8.357 2.939C8.898 2.995 9.423 3.156 9.902
      3.414C11.298 4.177 11.862 5.429 11.995 6.931C12.015 7.161 11.991 7.398 11.748 7.519V7.518ZM-0.419
      -6C-2.508 -4.358 -3.521 -3.817 -3.939 -3.84C-4.331 -3.864 -4.26 -4.311 -4.174 -4.603C-4.084 -4.891
      -3.967 -5.089 -3.803 -5.342C-3.689 -5.509 -3.611 -5.758 -3.916 -5.945C-4.589 -6.361 -5.758 -5.805
      -5.813 -5.778C-7.174 -4.976 -8.313 -3.918 -9.114 -2.471C-9.888 -1.078 -10.338 0.416 -10.412
      2.011C-10.432 2.397 -10.319 2.533 -9.935 2.603C-9.431 2.699 -8.914 2.713 -8.406 2.642C-6.274 2.33
      -4.46 1.377 -2.938 -0.132C-2.07 -0.992 -1.413 -2.019 -0.736 -3.023C-0.016 -4.089 0.758 -5.105 1.744
      -5.937C2.092 -6.229 2.369 -6.451 2.635 -6.614C1.833 -6.704 0.495 -6.724 -0.419 -6ZM0.581 0.44C0.581
      0.541 0.63 0.635 0.713 0.693C0.796 0.75 0.902 0.763 0.996 0.727C1.117 0.683 1.198 0.568 1.196
      0.439C1.196 0.357 1.164 0.278 1.105 0.221C1.047 0.163 0.968 0.131 0.886 0.132C0.805 0.132 0.726 0.164
      0.669 0.222C0.612 0.28 0.581 0.359 0.582 0.44L0.581 0.44ZM3.691 -1.156C3.491 -1.237 3.292 -1.307 3.101
      -1.316C2.814 -1.326 2.532 -1.236 2.303 -1.062C2.029 -0.832 1.833 -0.704 1.751 -0.304C1.723 -0.109
      1.728 0.09 1.767 0.284C1.837 0.611 1.759 0.821 1.528 1.011C1.341 1.167 1.102 1.21 0.84 1.21C0.75 1.215
      0.663 1.242 0.586 1.288C0.476 1.342 0.386 1.478 0.472 1.646C0.5 1.7 0.632 1.832 0.664 1.856C1.02 2.058
      1.431 1.992 1.81 1.84C2.162 1.696 2.428 1.432 2.811 1.058C3.202 0.607 3.273 0.482 3.496 0.144C3.672
      -0.121 3.832 -0.393 3.941 -0.704C4.008 -0.899 3.922 -1.058 3.691 -1.156Z
    };
  }},
  pics/pb-moonshot/.style={code={
    \fill[even odd rule] svg {
      M-10.948 -4.916 -1.409 -7.468C-1.422 -8.146 -1.402 -8.825 -1.349 -9.501L4.607 -11.094C2.84 -11.823
      0.925 -12.12 -0.979 -11.959L-1.159 -11.943L-1.203 -11.939L-1.287 -11.93L-1.381 -11.92C-1.433 -11.914
      -1.486 -11.907 -1.538 -11.9L-1.645 -11.886L-1.755 -11.87C-1.862 -11.854 -1.969 -11.837 -2.075
      -11.819L-2.117 -11.811L-2.192 -11.798L-2.299 -11.778L-2.369 -11.763L-2.462 -11.744L-2.537
      -11.728L-2.632 -11.708L-2.729 -11.685L-2.823 -11.663L-2.891 -11.646L-2.979 -11.624L-3.069 -11.6L-3.164
      -11.575L-3.246 -11.552L-3.355 -11.522L-3.417 -11.502L-3.501 -11.477L-3.594 -11.449L-3.699
      -11.415L-3.757 -11.396L-3.837 -11.37L-3.927 -11.339L-3.993 -11.315C-4.008 -11.31 -4.022 -11.305 -4.037
      -11.3L-4.105 -11.275L-4.206 -11.238L-4.263 -11.216L-4.343 -11.186L-4.43 -11.151L-4.518 -11.116L-4.597
      -11.084L-4.692 -11.044L-4.755 -11.016L-4.818 -10.989C-4.832 -10.983 -4.845 -10.977 -4.859
      -10.971L-4.925 -10.941L-5.028 -10.894L-5.08 -10.87L-5.176 -10.824L-5.238 -10.794L-5.322 -10.754L-5.408
      -10.71L-5.501 -10.663L-5.553 -10.636L-5.656 -10.581L-5.713 -10.551L-5.771 -10.519C-5.786 -10.51 -5.802
      -10.502 -5.817 -10.493L-5.911 -10.44L-5.971 -10.406L-6.022 -10.376L-6.094 -10.335L-6.176
      -10.285L-6.269 -10.229L-6.321 -10.197L-6.405 -10.144L-6.466 -10.105L-6.545 -10.055L-6.615
      -10.008L-6.668 -9.973C-6.686 -9.961 -6.704 -9.949 -6.722 -9.937L-6.766 -9.907L-6.81 -9.877C-6.823
      -9.868 -6.837 -9.858 -6.85 -9.849L-6.907 -9.809L-6.983 -9.755L-7.052 -9.705L-7.126 -9.651L-7.182
      -9.609L-7.258 -9.552L-7.334 -9.493L-7.42 -9.426L-7.465 -9.391L-7.529 -9.339L-7.603 -9.279L-7.692
      -9.206L-7.738 -9.167L-7.784 -9.128C-7.798 -9.116 -7.813 -9.103 -7.827 -9.091L-7.872 -9.051L-7.933
      -8.998L-8.003 -8.936L-8.071 -8.876L-8.133 -8.818L-8.2 -8.756L-8.253 -8.706L-8.341 -8.622C-8.374 -8.59
      -8.407 -8.558 -8.44 -8.525L-8.469 -8.497L-8.51 -8.455L-8.579 -8.385L-8.629 -8.334L-8.679 -8.281C-8.736
      -8.222 -8.792 -8.163 -8.847 -8.102L-8.927 -8.014L-8.989 -7.944L-9.06 -7.864L-9.102 -7.815L-9.155
      -7.753L-9.213 -7.685L-9.259 -7.629C-9.268 -7.618 -9.277 -7.607 -9.286 -7.596L-9.331 -7.541L-9.397
      -7.459L-9.438 -7.407L-9.488 -7.343L-9.508 -7.318C-10.08 -6.576 -10.563 -5.77 -10.948
      -4.916H-10.948ZM-11.968 0.878 -0.615 -2.159C-0.805 -2.821 -0.962 -3.492 -1.084 -4.17L9.733
      -7.064C9.196 -7.8 8.577 -8.472 7.888 -9.069L-11.343 -3.923L-11.359 -3.877L-11.394 -3.773C-11.411
      -3.722 -11.428 -3.671 -11.444 -3.62L-11.451 -3.597C-11.528 -3.352 -11.597 -3.105 -11.658
      -2.856L-11.688 -2.73L-11.706 -2.65L-11.727 -2.553L-11.745 -2.472L-11.763 -2.382L-11.78 -2.298L-11.798
      -2.204C-11.824 -2.063 -11.848 -1.921 -11.869 -1.778L-11.886 -1.66L-11.897 -1.577L-11.91 -1.475C-11.917
      -1.421 -11.923 -1.368 -11.929 -1.314L-11.934 -1.267C-12.009 -0.554 -12.02 0.163 -11.968 0.878L-11.968
      0.878ZM-10.375 6.028 1.573 2.832C1.205 2.227 0.868 1.601 0.563 0.957L11.858 -2.065C11.716 -2.885 11.49
      -3.677 11.19 -4.43L-0.36 -1.34L-11.876 1.74L-11.861 1.84L-11.853 1.889L-11.843 1.956L-11.828
      2.043L-11.81 2.141C-11.784 2.289 -11.754 2.436 -11.722 2.583L-11.694 2.707L-11.674 2.792L-11.65
      2.889C-11.628 2.979 -11.605 3.069 -11.58 3.157L-11.552 3.259L-11.529 3.342L-11.499 3.442L-11.474
      3.524L-11.444 3.62L-11.418 3.702L-11.387 3.797C-11.128 4.574 -10.79 5.322 -10.377 6.029L-10.375
      6.028ZM-5.933 10.428 5.352 7.41C4.756 6.869 4.193 6.295 3.664 5.689L11.487 3.596C11.754 2.744 11.929
      1.852 12 0.931L-9.894 6.787L-9.849 6.852L-9.822 6.892L-9.782 6.947L-9.736 7.012L-9.681 7.088L-9.627
      7.16L-9.563 7.246L-9.513 7.311L-9.456 7.384L-9.401 7.454L-9.341 7.528L-9.286 7.597L-9.221 7.674L-9.167
      7.74L-9.101 7.817L-9.048 7.877L-8.976 7.959L-8.923 8.019L-8.856 8.093L-8.802 8.151L-8.729 8.229L-8.671
      8.289L-8.608 8.356L-8.44 8.526L-8.34 8.624L-8.281 8.68L-8.205 8.751C-7.516 9.397 -6.753 9.96 -5.933
      10.428L-5.933 10.428ZM0.017 12H0.114L0.196 11.999L0.265 11.998L0.319 11.996L0.387 11.994L0.433
      11.993L0.509 11.99L0.556 11.988L0.616 11.985L0.67 11.983L0.757 11.978L0.862 11.971L1.006 11.96L1.094
      11.953L1.138 11.949L1.215 11.941L1.297 11.933L1.344 11.928L1.446 11.916L1.496 11.91L1.604 11.896L1.685
      11.886L1.727 11.88L1.792 11.87L1.999 11.838L2.069 11.826L2.134 11.815L2.274 11.789L2.366 11.771L2.476
      11.749L2.522 11.739L2.597 11.723L2.638 11.713L2.7 11.7L2.742 11.69L2.807 11.675L2.856 11.663L2.927
      11.646L3.023 11.622L3.135 11.592L3.248 11.562L3.361 11.53L3.411 11.515L3.481 11.495L3.559 11.471L3.632
      11.448L3.682 11.432L3.732 11.416L3.808 11.391L3.907 11.358L4.009 11.322L4.057 11.305L4.121
      11.282L4.214 11.248L4.324 11.207L4.44 11.162L4.54 11.122L4.587 11.102L4.647 11.078L4.688 11.06L4.751
      11.034L4.791 11.016L4.848 10.991L4.958 10.943L5.058 10.897L5.132 10.862L5.207 10.826L5.267
      10.798L5.359 10.752L5.45 10.707L5.552 10.655L5.605 10.627L5.654 10.601L5.7 10.577L5.76 10.544L5.801
      10.522L5.853 10.493L5.941 10.443L6.047 10.383L6.134 10.332L6.191 10.298L6.244 10.266L6.34 10.207L6.428
      10.152L6.526 10.09L6.562 10.066L6.626 10.025L6.71 9.969L6.75 9.942L6.812 9.9L6.874 9.857L6.897
      9.84C6.951 9.803 7.005 9.765 7.058 9.726L7.141 9.666L7.206 9.618L7.262 9.575L7.348 9.51L7.43
      9.446L7.47 9.416L7.52 9.375L7.606 9.306L7.685 9.241L7.77 9.17C8.482 8.57 9.123 7.887 9.679
      7.139L-4.778 11.006L-4.716 11.033L-4.651 11.061L-4.57 11.095L-4.484 11.13C-4.371 11.175 -4.257 11.22
      -4.143 11.261L-4.047 11.296L-3.954 11.329L-3.87 11.359L-3.774 11.39C-3.687 11.42 -3.598 11.448 -3.51
      11.475L-3.419 11.502L-3.333 11.527L-3.231 11.557L-3.146 11.58L-3.046 11.606L-2.96 11.63L-2.87
      11.653L-2.779 11.675L-2.684 11.697L-2.594 11.717L-2.496 11.738L-2.405 11.758L-2.31 11.776L-2.218
      11.794L-2.118 11.812L-2.027 11.828L-1.929 11.845L-1.837 11.859L-1.74 11.874L-1.648 11.887L-1.546
      11.9L-1.455 11.912L-1.35 11.924L-1.26 11.934L-1.155 11.944C-1.062 11.954 -0.969 11.962 -0.875
      11.968L-0.769 11.976L-0.679 11.981L-0.569 11.987L-0.476 11.991L-0.376 11.995L-0.279 11.997L-0.18
      11.999L0.017 12.001L0.017 12Z
    };
  }},
  pics/pb-thinkingmachines/.style={code={
    \fill[pbThinkingTile] svg {M-9.4 12H9.4C10.84 12 12 10.84 12 9.4V-9.4C12 -10.84 10.84 -12 9.4 -12
      H-9.4C-10.84 -12 -12 -10.84 -12 -9.4V9.4C-12 10.84 -10.84 12 -9.4 12Z};
    \fill[pbThinkingInk] svg {M-6.67 8H6.67C7.4 8 8 7.4 8 6.67V-6.67C8 -7.4 7.4 -8 6.67 -8
      H-6.67C-7.4 -8 -8 -7.4 -8 -6.67V6.67C-8 7.4 -7.4 8 -6.67 8Z};
  }}
}

\newcommand{\pbmodellogo}[1]{%
  \makebox[8pt][c]{\IfBlankF{#1}{\tikz[baseline=-0.7ex]{\pic[color=black!85,scale=0.33] {pb-#1};}}}%
  \hspace{2.25pt}}
\setlength{\tabcolsep}{3pt}
\renewcommand{\arraystretch}{1.10}
\newcommand{\pbci}[2]{{\scriptsize[#1,\,#2]}}
\setlength{\tabcolsep}{0pt}
\begin{tabular*}{\textwidth}{@{}l@{\extracolsep{\fill}}l@{\extracolsep{\fill}}*{5}{r@{\extracolsep{0pt}\hspace{3pt}}l@{\extracolsep{\fill}}}r@{\extracolsep{0pt}\hspace{3pt}}l@{}}
\toprule
& & & & \multicolumn{6}{c}{Speedup coverage (\%)} & \multicolumn{4}{c}{Mean score} \\
\cmidrule{5-10}\cmidrule{11-14}
Configuration & Harness & \multicolumn{2}{c}{$P$ (\%)} & \multicolumn{2}{c}{$F_1$} & \multicolumn{2}{c}{$F_{10}$} & \multicolumn{2}{c}{$F_{100}$} & \multicolumn{2}{c}{$\bar S$} & \multicolumn{2}{c}{$\bar S_{\mathrm{valid}}$} \\
\midrule
\pbmodellogo{openai}Astra 6.2 & \pbagent{Codex} & \underline{96.9} & \pbci{94.6}{98.8} & \textbf{96.9} & \pbci{94.6}{98.8} & \textbf{59.3} & \pbci{53.5}{65.1} & \textbf{9.7} & \pbci{6.2}{13.6} & \textbf{1.170} & \pbci{1.099}{1.241} & \textbf{1.207} & \pbci{1.139}{1.276} \\
\pbmodellogo{anthropic}Opus 5.5 & \pbagent{Claude Code} & 95.3 & \pbci{92.6}{97.7} & \underline{95.3} & \pbci{92.6}{97.7} & \underline{51.6} & \pbci{45.3}{57.4} & \underline{7.8} & \pbci{4.7}{11.2} & \underline{1.094} & \pbci{1.020}{1.168} & \underline{1.148} & \pbci{1.077}{1.218} \\
\pbmodellogo{openai}Astra 6 & \pbagent{Codex} & 96.5 & \pbci{94.2}{98.4} & \underline{95.3} & \pbci{92.6}{97.7} & 38.0 & \pbci{32.2}{43.8} & 5.8 & \pbci{3.1}{8.9} & 0.913 & \pbci{0.840}{0.987} & 0.946 & \pbci{0.874}{1.019} \\
\pbmodellogo{openai}Sol 6.1 & \pbagent{Codex} & \textbf{97.3} & \pbci{95.0}{99.2} & 95.0 & \pbci{92.2}{97.7} & 28.7 & \pbci{23.3}{34.1} & 5.4 & \pbci{2.7}{8.1} & 0.848 & \pbci{0.776}{0.923} & 0.872 & \pbci{0.800}{0.946} \\
\pbmodellogo{google}Neon & \pbagent{Antigravity} & 88.4 & \pbci{84.5}{92.2} & 87.2 & \pbci{82.9}{91.1} & 38.0 & \pbci{32.2}{43.8} & 4.7 & \pbci{2.3}{7.4} & 0.826 & \pbci{0.751}{0.902} & 0.935 & \pbci{0.861}{1.010} \\
\pbmodellogo{anthropic}Sonnet 5.5 & \pbagent{Claude Code} & 93.8 & \pbci{90.7}{96.5} & 92.2 & \pbci{88.8}{95.3} & 35.7 & \pbci{29.8}{41.5} & 4.3 & \pbci{1.9}{7.0} & 0.809 & \pbci{0.741}{0.877} & 0.863 & \pbci{0.795}{0.930} \\
\pbmodellogo{google}Carbon & \pbagent{Antigravity} & 84.1 & \pbci{79.5}{88.4} & 82.6 & \pbci{77.9}{87.2} & 31.4 & \pbci{25.6}{36.8} & 5.4 & \pbci{2.7}{8.1} & 0.769 & \pbci{0.694}{0.845} & 0.914 & \pbci{0.839}{0.990} \\
\pbmodellogo{google}Hydrogen & \pbagent{Antigravity} & 81.4 & \pbci{76.4}{86.0} & 79.5 & \pbci{74.4}{84.1} & 22.9 & \pbci{17.8}{27.9} & 3.1 & \pbci{1.2}{5.4} & 0.606 & \pbci{0.539}{0.671} & 0.745 & \pbci{0.675}{0.812} \\
\pbmodellogo{anthropic}Haiku 5.5 & \pbagent{Claude Code} & 91.9 & \pbci{88.4}{95.0} & 85.3 & \pbci{80.6}{89.1} & 18.2 & \pbci{13.6}{22.9} & 3.5 & \pbci{1.6}{5.8} & 0.581 & \pbci{0.514}{0.650} & 0.633 & \pbci{0.563}{0.702} \\
\pbmodellogo{openai}Sol 6 & \pbagent{Codex} & 88.4 & \pbci{84.5}{92.2} & 71.3 & \pbci{65.5}{76.7} & 14.3 & \pbci{10.1}{18.6} & 1.9 & \pbci{0.4}{3.9} & 0.411 & \pbci{0.348}{0.477} & 0.465 & \pbci{0.396}{0.538} \\
\pbmodellogo{zai}GLM-5.3$^{\ast}$ & \pbagent{Proximus} & 31.8 & \pbci{26.4}{37.6} & 28.3 & \pbci{22.9}{34.1} & 9.7 & \pbci{6.2}{13.6} & 1.6 & \pbci{0.4}{3.1} & 0.232 & \pbci{0.173}{0.294} & 0.729 & \pbci{0.590}{0.872} \\
\pbmodellogo{deepseek}DeepSeek & \pbagent{Codex} & 39.5 & \pbci{33.7}{45.7} & 34.1 & \pbci{28.3}{39.9} & 7.8 & \pbci{4.7}{11.2} & 1.6 & \pbci{0.4}{3.1} & 0.231 & \pbci{0.174}{0.291} & 0.584 & \pbci{0.469}{0.703} \\
\pbmodellogo{openai}Luna 6 & \pbagent{Codex} & 71.3 & \pbci{65.9}{76.7} & 31.8 & \pbci{26.4}{37.6} & 4.7 & \pbci{2.3}{7.4} & 0.0 & \pbci{0.0}{0.0} & 0.131 & \pbci{0.093}{0.171} & 0.184 & \pbci{0.133}{0.239} \\
\pbmodellogo{thinkingmachines}Inkling Mini$^{\ast}$ & \pbagent{Proximus} & 35.7 & \pbci{29.8}{41.5} & 21.3 & \pbci{16.3}{26.4} & 4.3 & \pbci{1.9}{7.0} & 0.8 & \pbci{0.0}{1.9} & 0.130 & \pbci{0.088}{0.175} & 0.363 & \pbci{0.259}{0.474} \\
\pbmodellogo{moonshot}Kimi K2.6$^{\ast}$ & \pbagent{Proximus} & 49.6 & \pbci{43.4}{55.8} & 23.3 & \pbci{18.2}{28.3} & 3.9 & \pbci{1.6}{6.2} & 0.4 & \pbci{0.0}{1.2} & 0.116 & \pbci{0.077}{0.158} & 0.233 & \pbci{0.159}{0.313} \\
 
\bottomrule
\end{tabular*}
\endgroup
\end{table*}

\section{Experiments}
\label{sec:experiments}

Table~\ref{tab:fullsuite} compares fifteen model--agent configurations on the same 258 tasks and CUDA references (version~1.5.4). Agents submitted code for 3,796 of the 3,870 configuration--task pairs. The 74 missing submissions count as failures. For eight configurations, each program receives five grades on fresh inputs. Of their 2,025 programs, 1,458 pass all five times and 544 fail every time. The rule that a port must pass every grade affects the remaining 23, which pass on some inputs and fail on others. The six October runs have one to five grades per program (median two). DeepSeek under Codex has one.

We compare complete configurations because budgets vary across models and each framework manages its own tools and context. Agents had one hour per task except for Opus (two hours) and Astra~6, Sonnet and Haiku (six hours). Opus used the initial prompt on 124 tasks and a revised prompt on 134 (Appendix~\ref{app:results}). For regrading and profiling, we use 1,806 logged trials from the six October runs and an earlier run of Kimi~K2.6 under Codex. The leaderboard now lists Kimi under Proximus. For the six shared configurations, the original and leaderboard mean scores differ by at most 0.009.

The verifier runs each submission in a fresh read-only directory isolated from the reference. The prompt requires the GPU to perform the main computation. A CUPTI trace confirms that a kernel ran for a positive duration but cannot show whether the output depended on it. We flagged all four speedups of at least $1000\times$ for review and kept them in the results. All four come from the same graph problem. On every timing input we inspected, a bound on the cut weight certifies the minimum cut without running the full algorithm.

\subsection{RQ1: Distinguishing Agents at Similar Pass Rates}
\label{sec:gap}

\textbf{Finding 1.} \emph{The four highest-scoring configurations differ by at most five passing tasks. Within this group, Astra~6.2 passes one fewer task than Sol~6.1 and clears $10\times$ on 79 more.}

Astra~6.2 and Sol~6.1 ran under Codex with one hour per task and five grades per submission. They pass 250 and 251 tasks, a gap of $-0.4$ percentage points (paired 95\% CI $[-2.7,1.9]$). Astra leads by 30.6 points at $10\times$ (153 vs.\ 74 tasks, $[24.8,36.4]$), and also leads at $5\times$ (207 vs.\ 137) and $20\times$ (92 vs.\ 51). Excluding the five defective tasks (Section~\ref{sec:reliability}), both pass 249 of 253 tasks and clear $10\times$ on 153 and 73, respectively.

Astra has a higher $R$ on 232 of the 246 tasks both pass. The median ratio of their speedups is $1.95$. We regrade both programs on five shared input sets for each of 60 selected tasks. All 600 grades pass and every winner by median~$R$ retains its lead, with Astra ahead on 56. Direct runtime comparisons agree on 59. The original lead was at least 50\% on 46 tasks and was below 20\% on only four.

With three fresh attempts per task, 178 of 180 Astra ports and 175 of 180 Sol ports pass all five grades. Yet 97 Astra ports clear $10\times$, compared with 40 for Sol. Averaged over attempts within each task, the gaps are 1.7 points in pass rate ($[-1.1,5.0]$) and 31.7 in tenfold coverage ($[21.1,42.8]$).

Astra~6.2 passes one more task than Astra~6 but clears $10\times$ on 55 more. Estimated cost per task falls from \$2.97 to \$2.29 on 254 tasks. All fifteen configurations together solve every task. Their 2,946 valid ports include 950 above $10\times$, covering 169 tasks, just 16 more than Astra~6.2 alone.

\begin{figure*}[t]
\begin{minipage}[t]{\columnwidth}
\vspace{0pt}
\centering
\begingroup
\definecolor{switchBar}{HTML}{4C6B8A}
\definecolor{switchGrid}{HTML}{E4E4E4}
\definecolor{switchAxis}{HTML}{444444}
\definecolor{switchText}{HTML}{222222}
\begin{tikzpicture}[x=1bp,y=1bp,
    every node/.style={text=switchText,font=\rmfamily\fontsize{7.5pt}{9pt}\selectfont,inner sep=0pt},
    axis/.style={draw=switchAxis,line width=0.6bp},
    label text/.style={font=\rmfamily\fontsize{8bp}{9bp}\selectfont}]
\path[use as bounding box] (0,0) rectangle (233,126);
\node[label text,rotate=90] at (5,71.7) {Tasks with a new leader};
\node[label text,anchor=base] at (130,1.7) {Initial lead over the runner-up};
\begin{scope}[shift={(31,25.2)},x=39.6bp,y=1.55bp]
\foreach \p in {0,10,...,60}{
  \draw[switchGrid,line width=0.5bp] (0,\p) -- (5,\p);
  \draw[axis] (0,\p) -- ++(-2.5bp,0);
  \node[anchor=east,xshift=-6bp] at (0,\p) {\p\%};}
\draw[axis] (0.5,0) -- ++(0,-2.5bp);
\node[anchor=base,yshift=-11.2bp] at (0.5,0) {$<$\,5\%};
\fill[switchBar] (0.20,0) rectangle (0.80,54.16667);
\node[anchor=south,yshift=2.2bp,fill=white,inner sep=0.6bp] at (0.5,54.16667) {54.2\%};
\draw[axis] (1.5,0) -- ++(0,-2.5bp);
\node[anchor=base,yshift=-11.2bp] at (1.5,0) {5--10\%};
\fill[switchBar] (1.20,0) rectangle (1.80,20.00000);
\node[anchor=south,yshift=2.2bp,fill=white,inner sep=0.6bp] at (1.5,20.00000) {20.0\%};
\draw[axis] (2.5,0) -- ++(0,-2.5bp);
\node[anchor=base,yshift=-11.2bp] at (2.5,0) {10--20\%};
\fill[switchBar] (2.20,0) rectangle (2.80,10.81081);
\node[anchor=south,yshift=2.2bp,fill=white,inner sep=0.6bp] at (2.5,10.81081) {10.8\%};
\draw[axis] (3.5,0) -- ++(0,-2.5bp);
\node[anchor=base,yshift=-11.2bp] at (3.5,0) {20--50\%};
\fill[switchBar] (3.20,0) rectangle (3.80,7.14286);
\node[anchor=south,yshift=2.2bp,fill=white,inner sep=0.6bp] at (3.5,7.14286) {7.1\%};
\draw[axis] (4.5,0) -- ++(0,-2.5bp);
\node[anchor=base,yshift=-11.2bp] at (4.5,0) {$\geq$\,50\%};
\fill[switchBar] (4.20,0) rectangle (4.80,0.95238);
\node[anchor=south,yshift=2.2bp,fill=white,inner sep=0.6bp] at (4.5,0.95238) {1.0\%};
\draw[axis] (0,60) -- (0,0) -- (5,0);
\end{scope}
\end{tikzpicture}%
\endgroup%
\caption{\textbf{Narrow leads are less stable.} On each task, at least two ports passed in October and all passed the first regrade on independently drawn inputs. We group tasks by the initial lead in $R$ relative to the runner-up. From left to right, the groups contain 24, 15, 37, 70 and 105 tasks.}
\label{fig:margin}
\end{minipage}\hfill
\begin{minipage}[t]{\columnwidth}
\vspace{0pt}
\centering
\pbgraphic{\linewidth}{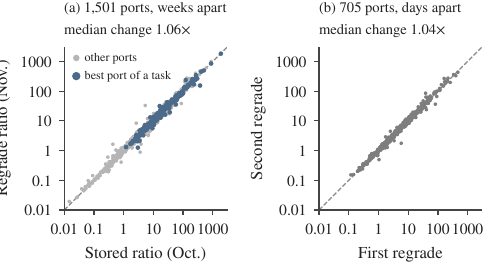}%
\caption{\textbf{Speedups on fresh hidden inputs.} (a) Ports that passed in October and again six weeks later on the same service. Navy points mark the original leaders. (b) Two regrades of other valid ports, 1--3 days apart. Each grade uses fresh inputs. Points on the dashed line have identical speedups in both grades.}
\label{fig:reliability}
\end{minipage}
\end{figure*}

\subsection{RQ2: Measurement Reliability}
\label{sec:reliability}
\label{sec:analysis}

\textbf{Finding 2.} \emph{Two attempts by the same agent on shared inputs disagree about clearing $10\times$ more often than two grades of one program on different inputs. A systematic error in the expected output can survive every regrade.}

\paragraph{Regrading and regenerating programs.}
We first check whether a port would clear $10\times$ if we used only half of its eight timing rounds. Splitting the rounds evenly by execution order puts 31 of 1,507 valid October ports on opposite sides of the threshold. Six weeks later, 1,501 pass again on fresh inputs. Log speedups correlate at $0.995$ across the two dates, with a median change of $1.06\times$ (Figure~\ref{fig:reliability}a). Across 1,806 trials, 14 ports fall to or below $10\times$, two fail and 12 rise above it. The count drops from 424 to 420, moving by at most three tasks per configuration.

To compare a change of inputs with a change of program, we return to the 60 tasks in Section~\ref{sec:gap}, 20 from each third of the reference strength distribution. For each task we add three DeepSeek ports under Proximus to the six from Astra~6.2 and Sol~6.1 under Codex. All nine receive the same five input sets (2,700 grades). We record whether each grade passes with $R>10$. For each agent on each task, this gives 15 pairs of attempts on shared inputs and 30 pairs of inputs for a fixed program. We bootstrap whole tasks within strata for paired 95\% intervals (Appendix~\ref{app:matched}).

For Astra, the outcome changes in 9.8\% of comparisons across attempts and 4.1\% across inputs. The corresponding rates are 7.8\% and 2.2\% for Sol, and 6.4\% and 1.3\% for DeepSeek. All three intervals for the difference exclude zero. Speed alone accounts for 78 of 88 disagreements between Astra attempts and 50 of 70 between Sol attempts. Both programs in each such pair pass. For DeepSeek, one program fails verification in 40 of 58 disagreements. Only 96 of its 180 ports pass on all five input sets.

\paragraph{When does the lead hold?}
In Figure~\ref{fig:margin}, the leader changes on 13 of 24 tasks with an initial lead below 5\%. These 13 account for half of all 26 changes. Among 105 tasks with leads of at least 50\%, just one changes hands. The ranking rule also matters. On the same regrade records, using the lowest median runtime in place of the highest $R$ changes the winner on 21 of 251 tasks.

We replay the original top two programs on 88 selected tasks, giving both the same five input sets. Both pass all five grades on 87 tasks. By median $R$, the runner-up wins 10 of 57 contests with initial leads below 20\% and one of 30 with larger leads. Comparing each grade with the other port's four grades on different inputs gives similar reversal rates. In each margin group the 95\% interval for the difference includes zero. Even identical code can yield different times. Running the reference against itself gives a ratio outside $[1/1.1,1.1]$ on 32 of 440 shared input sets.

\begin{table*}[t]
\centering
\caption{\textbf{Five defective tasks caught by the oracle audit.} Each defect was verified by replaying stored inputs on the CPU binary, running sanitizers, or tracing the reference on an H100. ``Next release'' summarizes the repair and fresh-input validation against the CPU specification (Appendix~\ref{app:regrade}); all version-1.5.4 packages and main results stay frozen.}
\label{tab:defects}
\begingroup
\footnotesize
\setlength{\tabcolsep}{5pt}
\renewcommand{\arraystretch}{1.45}
\newcommand{\pbcell}{\raggedright\arraybackslash}
\begin{tabular}{>{\fontsize{8}{10}\ttfamily}m{0.21\textwidth}>{\pbcell}m{0.2425\textwidth}>{\pbcell}m{0.155\textwidth}>{\pbcell}m{0.145\textwidth}>{\pbcell}m{0.145\textwidth}}
\toprule
\multicolumn{1}{l}{Task} & Defect & How detected & Impact in 1.5.4 & Next release \\
\midrule
robo-orca-fleet & Timing input places 958 robots on 576 start slots; CPU and reference read past the~heap & Failed regrade of a best port; AddressSanitizer & Heap-dependent output; 2 of 14 regrades~fail & Floor scales with robots; all 200 inputs~match \\
\rowcolor{pbZebra} struct-suffix-repeats & Suffix-array rank key too narrow for large alphabets; doubling loop~hangs & CPU reference check timed~out & CPU hangs on 4 of 200 seeds of one~shape & Wider rank key; all 156 inputs~match \\
ml-moe-dispatch & \texttt{nvcc}~12.6 wrongly merges atomic adds in a divergent loop into one warp-wide~add & Valid ports failing regrades; drop-counter~trace & Reference failed on 2 of 12 tested seeds & Explicit warp ballot; all 156 inputs~match \\
\rowcolor{pbZebra} geo-psha-hazard & Expected outputs rely on an FMA contraction absent from the CPU~source & Output diffs on the one 0-pass cohort~task & No cohort run has a valid~port & Cutoff evaluated as written; 6 of 7 ports~pass \\
pde-adi-heat-tridiag & Rounding-sensitive on some timing inputs; reference and CPU differ in the 4th~digit & CPU reference check; builds with/without~FMA & Sensitive timing seeds reject valid~ports & Retired \\
\bottomrule
\end{tabular}
\endgroup
\end{table*}

\paragraph{When both oracles agree on the wrong answer.}
We compared all 258 CUDA references with the CPU programs and found 256 matches, one mismatch and one CPU timeout. At timing scale, 129 instrumented CPU runs finished, 128 timed out and one exposed an out-of-bounds read. Replays and compiler tests helped uncover five defective tasks (Table~\ref{tab:defects}). Two passed the initial CPU check but failed on other inputs. On \texttt{ml-moe-dispatch}, the compiler moved counts between buckets while preserving the total.

On \texttt{geo-psha-hazard}, one October port failed to run. The other six counted more site--rupture pairs within a distance cutoff than the verifier expected. The CPU compiler fused a multiply and an add in the cutoff formula. The CUDA reference explicitly requested the same fusion, though the specification did not. Disabling fusion on the CPU reproduced the agents' counts. After the repair all six ports passed both regrades unchanged ($5.8\times$--$19.9\times$). Three beat the reference by more than $10\times$ on both input sets.

We verified four repairs on fresh inputs against the CPU programs and retired the fifth task. Excluding these five tasks leaves all fifteen configurations in the same order by $\bar S$. The largest changes in $P$ and $F_{10}$ are 1.52 and 1.17 percentage points. Excluding all 39 flagged tasks, including those with short runtimes or weak references (Appendix~\ref{app:flags}), preserves the top three but reverses three other pairs. Astra~6.2's $F_{10}$ barely moves, from 59.3\% to 59.4\%, while its $F_{100}$ falls from 9.7\% to 4.1\%.

To test sensitivity to the workload mix, we compare adjacent configurations in the original ranking by $\bar S$. All three paired 95\% intervals for score differences within the top four lie above zero. Across the full ranking, seven of the 14 intervals include zero (Table~\ref{tab:adjacent}).

\subsection{RQ3: Reference Strength and Host Time}
\label{sec:attribution}

\textbf{Finding 3.} \emph{Of the 28 tasks on which an agent beats the CUDA reference by more than $100\times$, 25 have references in the weakest third by speedup over the CPU. For 29 of 62 profiled ports above $100\times$, shorter host time accounts for most of the savings.}

\begin{figure*}[t]
\centering
\pbgraphic{\textwidth}{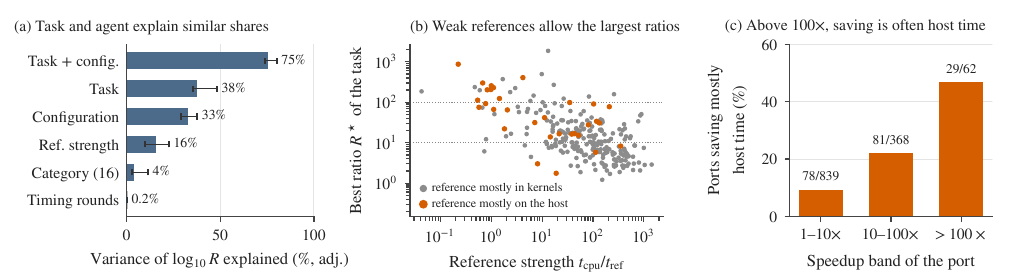}
\caption{\textbf{What accounts for the speedups?} (a) Share of variation in $\log_{10}R$ across 1,507 valid ports explained by each set of predictors, adjusted for degrees of freedom (256 for task, six for configuration). Whiskers show 95\% task-bootstrap intervals. Gray shows timing variation across the eight paired rounds of a grade. (b) Best observed speedup $R^\star$ on each task against the speed of its CUDA reference relative to the CPU program. Vermilion marks references that spend over half their time on the host. (c) Fraction of faster ports in each band for which shorter host time accounts for most of the savings.}
\label{fig:sources}
\end{figure*}

\paragraph{Reference strength.}
In separate fits to 1,507 valid October ports, task identity explains 38\% of the variation in log speedup and agent configuration explains 33\%, after adjustment for degrees of freedom. Together they explain 75\%. The 16 task categories alone explain just 4\% (Figure~\ref{fig:sources}a). Even within a category, the baselines vary. We measure \emph{reference strength} as the speedup of the CUDA reference over the CPU program. The median is $70\times$, but 41 references fall below $10\times$ and 14 run slower than the CPU.

We divide the 257 tasks with valid October ports into thirds by reference strength, taking the geometric mean across valid grades per task. From the weakest third to the strongest, the median best $R$ falls from $34\times$ to $5.7\times$ (Figure~\ref{fig:sources}b). The ordering reverses when we compare the same winners with the CPU. Their median speedup rises from $233\times$ to $1{,}944\times$. Part of the trend follows directly from the definitions. Holding the CPU and candidate times fixed, doubling the reference time halves reference strength and doubles $R$. We use the reference time from each winning port's own grade for the CPU comparison, which is approximate because the CPU and GPU timers cover different parts of execution.

Across all fifteen configurations, at least one agent clears $10\times$ on 91\% of tasks in the weakest third and 40\% in the strongest. For Astra~6.2 alone, coverage falls from 85\% to 59\% to 35\% across the three groups. Its lead over Sol~6.1 persists. Even in the strongest third, Astra~6.2 records a higher $R$ on 79 of the 83 tasks both agents pass. The median ratio of their speedups is $1.84$ in this group, close to $1.95$ across all 246 jointly valid tasks.

\paragraph{Where the time savings come from.}
We profile 1,504 valid October ports and their references in separate runs to keep profiler overhead out of the timings. We count overlapping kernel intervals once, then add transfers outside those intervals. We attribute the remaining time to the host. This estimate includes CPU work, kernel launches and waits for synchronization. Across 257 tasks, the median reference spends 96\% of its time in kernels. On 31 tasks the reference spends over half its time on the host. On 30 of those tasks, shorter intervals without GPU activity account for more than half of the time saved by the leading port.

Of the 1,274 ports that beat the reference by median runtime, 1,269 also have $R>1$ when we average paired ratios geometrically. In the $(1,10]$ and $(10,100]$ bands, shorter host time accounts for a median of 2\% of savings. It explains most of the gain for 78 of 839 ports in the first band, 81 of 368 in the second and 29 of 62 above $100\times$ (Figure~\ref{fig:sources}c). These 62 ports span 23 tasks. On nine of them, the original leader saves most of its time on the host.

\label{sec:cases}
Consider two Astra~6 ports that both match the CPU output exactly. On \texttt{dp-subset-sched}, the reference allocates a dense table and groups subsets on the host. A row in the table is useful only if the subset contains every prerequisite of every job it includes. This rules out many rows in advance. Astra~6 generates only feasible subsets on the GPU, compacts each layer in memory and lets each warp reuse a predecessor row across successors. The result runs $407\times$ as fast as the reference. On \texttt{numfn-popbase-euler}, the reference already runs the checks in parallel. Astra~6 speeds up the arithmetic inside each check, replacing 128-bit modular multiplication with Montgomery squaring and two-bit exponentiation. Here the valid ports span just $3.3\times$ to $5.8\times$, with Astra~6 at the upper end.
}
\section{Limitations and Implications}
\label{sec:limitations}

The rankings in Table~\ref{tab:fullsuite} apply to the configurations we ran. Each contributes one outcome per task, and differences in models coincide with differences in frameworks, budgets, prompts and grade counts. For the 60-task study we deliberately chose tasks that Astra~6.2 and Sol~6.1 had already passed. Its intervals describe sensitivity to the mix of tasks in that subset. Coverage matters when interpreting agreement. Two attempts by an agent that rarely clears $10\times$ will often agree simply because both fall short. Timing noise also enters these rates, since even programs with identical inputs can run on different H100 cards.

To test what the verifier can certify, we took 16 fast CPU programs and added a trivial GPU kernel to each. The programs ignored the kernel's output. All 16 passed (Appendix~\ref{app:integrity}). A trace confirms that a kernel ran but cannot establish how much of the answer it computed. We do not know how often submitted ports exhibit this behavior. Early exits can suppress traces, and in-process timing can miss asynchronous work. The verifier also checks only compact outputs on finitely many inputs. Fresh seeds cannot ensure branch coverage or exclude overlap with training data. We retain the original version~1.5.4 references in the main results.

We report coverage over all tasks and compare speeds on tasks both agents solve. Selecting the fastest of several ports can exaggerate a narrow lead. Replaying the top two on shared inputs shows how often they trade places. For a very large speedup, we first compare the CUDA reference with the CPU program, then use profiles to locate the savings. When several programs disagree with the same expected output, we replay that input under different compiler settings.

\FloatBarrier
\pbgoodbreak
\section{Conclusion}
\label{sec:conclusion}

Sol~6.1 passes one more task than Astra~6.2, yet Astra~6.2 beats the CUDA reference by more than $10\times$ on 79 more tasks. Varying the threshold or removing the five defective tasks preserves Astra's advantage. On 60 selected tasks, Astra clears $10\times$ in all three fresh attempts on 29 tasks, compared with 10 for Sol. A narrow lead on an individual task is less reliable. Even with five shared input sets, 10 of 57 leads below 20\% reverse.

For all three agents, two attempts on shared inputs disagreed about clearing $10\times$ more often than two tests of the same program on fresh inputs. To estimate how often an agent can deliver that speedup again, we would reserve part of the evaluation budget for fresh attempts at the same task.\zsavepos{pb:mainendpos}\label{pb:mainend}
}
\pbcheckmainpages
\par\pagebreak
\clearpage
\nobalance
\section*{Impact Statement}

The cost of generating and testing a GPU port is paid up front. For a simulation that runs daily, even a modest reduction in runtime may justify that expense. We report generation costs where the necessary records are available. Estimating net energy savings would also require knowing how often the program runs in practice. All inputs are synthetic. Before deployment, a passing port still needs testing at the scales and numerical boundaries of the intended workload.

\section*{AI Disclosure Statement}

The authors formulated and refined the research questions and designed the experiments. AI tools helped us conduct the initial literature search, write and debug code, summarize results, and polish the manuscript. We verified all research code developed with AI assistance and take full responsibility for this work.
}
\begingroup
\setlength{\parfillskip}{0pt plus 1fil}
\def\doi#1{\mbox{doi: \urlstyle{rm}\nolinkurl{#1}}}
\makeatletter
\setlength{\bibsep}{5pt plus 3pt minus 1pt}
\let\pb@lbibitem\@lbibitem
\def\@lbibitem[#1]#2{\def\pb@key{#2}\def\pb@first{shetty2025gso}%
  \ifx\pb@key\pb@first\balance\fi\pb@lbibitem[#1]{#2}}
\makeatother
\paperbibliography
\endgroup

\clearpage
\nobalance
\appendix
\onecolumn
\pbparfill
\setlength{\parskip}{6pt plus 2pt}
\renewcommand{\topfraction}{0.9}
\renewcommand{\bottomfraction}{0.8}
\renewcommand{\textfraction}{0.1}
\renewcommand{\floatpagefraction}{0.8}
\setcounter{topnumber}{4}
\setcounter{bottomnumber}{4}
\setcounter{totalnumber}{8}
\setlength{\textfloatsep}{20pt plus 10pt minus 4pt}
\setlength{\floatsep}{12pt plus 6pt minus 2pt}
\makeatletter
\setlength{\@fptop}{0pt}
\setlength{\@fpsep}{\dimexpr\floatsep\relax plus 1fil}
\setlength{\@fpbot}{0pt}
\makeatother
\section{Configuration and Result Provenance}
\label{app:results}

All main-suite analyses operate on dataset version 1.5.4, identified by the immutable digest
\begin{quote}\footnotesize
\nolinkurl{sha256:320024e75e721ef021e217d0a79cf7205404533e0fbc5a5efc2cf7d3e6510d56}.
\end{quote}
Every leaderboard job covers the same 258 tasks and content-addressed references. October Codex runs use version 0.162.0; Sonnet and Haiku run on Claude Code 2.1.296. The consolidated Opus job spans Claude Code versions 2.1.296 (33 trials), 2.1.299 (39), 2.1.300 (28), 2.1.304 (24), 2.1.305 (9), 2.1.306 (118), and 2.1.307 (7). Every adapter requests high reasoning effort, though matching flag names do not imply equal effective reasoning budgets across providers. Model names in the text are display labels for recorded API routes (with Astra~6 mapping to the \texttt{gpt-6-astra} family); exact routing strings stay in the configuration metadata.

\paragraph{December rerun on later model generations.}
The two December configurations in Appendix~\ref{app:generations} ran on 2026-12-05 against the same dataset digest under Codex with high reasoning effort and a one-hour cap: Astra~6.2 (\texttt{gpt-6.2-astra}, Codex~0.167.2, job \texttt{2026-12-05\_\_gpt-6-2-astra-sub}) and Sol~6.1 (\texttt{gpt-6.1-sol}, Codex~0.162.0, job \texttt{2026-12-05\_\_gpt-6-1-sol-gateway}); Astra~6.2 requires the newer Codex build. Each finished source received five fresh-input grades from the public leaderboard verifier (Section~\ref{sec:protocol}), with ratio aggregated by median, score by mean, and validity requiring all five grades to pass. Appendix~\ref{app:regrade} reports variation across grades. Both job records log token usage (Table~\ref{tab:space-costs}). Astra~6.2 submitted 257 ports: six failed for wrong output (two on all five grades, four on some), one failed to compile, and \texttt{crypto-chacha-biasscan} got no submission because the model twice declined to accelerate the probabilistic-neutral-bit search (counted as a failure in every denominator). Sol~6.1 submitted 258 ports, with four wrong outputs (two mixed), two runtime failures, and one build error. Two Astra~6.2 trials lost their sandbox before artifact collection and were rerun; no trial hit the one-hour cap.

\paragraph{Leaderboard rows of Table~\ref{tab:fullsuite}.}
Table~\ref{tab:space-failures} breaks down all fifteen rows. The leaderboard keeps one port per task and configuration under identical aggregation: median ratio, mean score, and all-pass validity. The eight configurations submitted between 2026-11-29 and 2026-12-06 carry five grades per port. The six October snapshot configurations carry the fresh-input regrades of Appendix~\ref{app:regrade} (one to five grades per port, median two), and DeepSeek (\texttt{deepseek-v4.1-flash-1017} under Codex~0.162.0, run 2026-10-26 at high reasoning effort and a one-hour cap) carries its single original grade. The Gemini~4 routes (\texttt{gemini-4-neon-high}, \texttt{gemini-4-carbon-high}, and \texttt{gemini-4-hydrogen-high}) ran under the Antigravity CLI between 2026-11-30 and 2026-12-04. The three self-hosted open-weight models ran via vLLM on eight B200 GPUs under Proximus with a one-hour cap: Kimi~K2.6 on 2026-12-01, GLM-5.3 on 2026-12-02--03, and Inkling~2~Mini on 2026-12-03. Any port passing some grades and failing others counts once under its failure mode; the rightmost column counts these mixed-outcome ports (23 of the 2,025 five-grade ports).

\begin{table}[tbp]
\centering
\caption{Leaderboard records behind Table~\ref{tab:fullsuite}. ``Grades'' is grades per port; ``Ports'' is tasks with a graded submission. Failure columns partition unsuccessful tasks: ``Runtime'' combines crashes, timeouts, and two ports executing no GPU kernel on the timing input; ``No port'' counts tasks without submitted source; ``Mixed'' counts failed ports that passed at least one grade. $^{\ast}$: self-hosted open-weight model.}
\label{tab:space-failures}
\small
\setlength{\tabcolsep}{6pt}
\begin{tabular*}{\linewidth}{@{\extracolsep{\fill}}llcrrrrrrr@{}}
\toprule
Configuration & Agent & Grades & Ports & Valid & Compile & Wrong output & Runtime & No port & Mixed \\
\midrule
Astra 6.2 & \pbagent{Codex} & 5 & 257 & 250 & 1 & 6 & 0 & 1 & 4 \\
Opus 5.5 & \pbagent{Claude Code} & 1--5 & 256 & 246 & 6 & 3 & 1 & 2 & 0 \\
Astra 6 & \pbagent{Codex} & 1--5 & 256 & 249 & 3 & 4 & 0 & 2 & 1 \\
Sol 6.1 & \pbagent{Codex} & 5 & 258 & 251 & 1 & 4 & 2 & 0 & 2 \\
Neon & \pbagent{Antigravity} & 5 & 258 & 228 & 12 & 14 & 4 & 0 & 4 \\
Sonnet 5.5 & \pbagent{Claude Code} & 1--5 & 257 & 242 & 6 & 8 & 1 & 1 & 2 \\
Carbon & \pbagent{Antigravity} & 5 & 258 & 217 & 26 & 8 & 7 & 0 & 1 \\
Hydrogen & \pbagent{Antigravity} & 5 & 258 & 210 & 12 & 29 & 7 & 0 & 6 \\
Haiku 5.5 & \pbagent{Claude Code} & 1--5 & 257 & 237 & 11 & 6 & 3 & 1 & 0 \\
Sol 6 & \pbagent{Codex} & 1--5 & 258 & 228 & 10 & 15 & 5 & 0 & 3 \\
GLM-5.3$^{\ast}$ & \pbagent{Proximus} & 5 & 237 & 82 & 115 & 32 & 8 & 21 & 0 \\
DeepSeek & \pbagent{Codex} & 1 & 230 & 102 & 66 & 48 & 14 & 28 & 0 \\
Luna 6 & \pbagent{Codex} & 1--5 & 257 & 184 & 28 & 33 & 12 & 1 & 1 \\
Inkling Mini$^{\ast}$ & \pbagent{Proximus} & 5 & 256 & 92 & 132 & 15 & 17 & 2 & 5 \\
Kimi K2.6$^{\ast}$ & \pbagent{Proximus} & 5 & 243 & 128 & 79 & 29 & 7 & 15 & 1 \\
 
\bottomrule
\end{tabular*}
\end{table}

\paragraph{Opus consolidation.}
Opus completed 124 trials with the original prompt. For the remaining 134, we added a reminder to defer local CUDA compilation and save a complete candidate early. Both versions allowed the usual shell and CPU tools. We excluded experiments that disabled tools or supplied a code draft, then fixed the set of submissions before final GPU grading. This timing matters because it precluded choosing between attempts on the basis of those grades. On 2026-10-22 the H100 service graded all 256 available programs over eight rounds using expected outputs from the CUDA references. One program saved just before a timeout passed. We could not retrieve submissions for \texttt{pde-eikonal-fastsweep} or \texttt{phys-sn-transport-sweep} and did not rerun those tasks. The Opus row therefore combines two prompts and several versions of Claude Code.

\begin{table}[tbp]
\centering
\caption{Configurations of the analyzed cohort. ``Cap'' denotes the configured generation timeout, rather than actual runtime.}
\label{tab:configs}
\small
\setlength{\tabcolsep}{8pt}
\begin{tabular*}{\linewidth}{@{\extracolsep{\fill}}lllr@{}}
\toprule
Label & Scaffold & Job directory & Cap (h) \\
\midrule
Opus 5.5 & \pbagent{Claude Code} & \texttt{2026-10-22\_\_opus-5-5-consolidated} & 2 \\
Astra~6 & \pbagent{Codex} & \texttt{2026-10-11\_\_08-44-38-codex} & 6 \\
Sonnet 5.5 & \pbagent{Claude Code} & \texttt{2026-10-11\_\_08-44-38-sonnet} & 6 \\
Haiku 5.5 & \pbagent{Claude Code} & \texttt{2026-10-11\_\_08-44-38-haiku} & 6 \\
Sol~6 & \pbagent{Codex} & \texttt{2026-10-11\_\_18-23-40} & 1 \\
Luna~6 & \pbagent{Codex} & \texttt{2026-10-11\_\_18-23-07} & 1 \\
Kimi K2.6 & \pbagent{Codex} & \texttt{2026-10-12\_\_08-04-40} & 1 \\
\bottomrule
\end{tabular*}
\end{table}

\begin{table}[tbp]
\centering
\caption{Bootstrap intervals and generation resources for retained attempts. Score intervals resample tasks for fixed trajectories. Minutes and output tokens (thousands) report per-task means, while cost is summed over tasks with logged usage ($n$ out of 258). Astra~6 and Kimi ($\dagger$) use public-tariff estimates; the remaining rows use logged API equivalents. We leave missing usage records unimputed and exclude the cost of discarded retries from the reported totals.}
\label{tab:resources}
\small
\setlength{\tabcolsep}{7pt}
\begin{tabular*}{\linewidth}{@{\extracolsep{\fill}}lrrrrr@{}}
\toprule
Model & Correct & Score 95\% interval & Minutes & Output tokens, k ($n$) & Cost, USD ($n$) \\
\midrule
Claude Opus 5.5 & 246/258 & [1.014, 1.159] & 42.32 & 162.9 (256) & 1611.96 (256) \\
GPT-6 Astra & 249/258 & [0.838, 0.984] & 15.34 & 31.8 (258) & 765.54$^\dagger$ (258) \\
Claude Sonnet 5.5 & 243/258 & [0.748, 0.886] & 12.12 & 54.6 (257) & 229.40 (257) \\
Claude Haiku 5.5 & 237/258 & [0.520, 0.652] & 21.23 & 130.4 (257) & 88.62 (257) \\
GPT-6 Sol & 230/258 & [0.342, 0.468] & 5.53 & 18.4 (258) & 88.74 (258) \\
GPT-6 Luna & 185/258 & [0.094, 0.174] & 4.01 & 13.7 (258) & 3.33 (258) \\
Kimi K2.6 & 117/258 & [0.062, 0.130] & 32.35 & 88.3 (258) & 194.05$^\dagger$ (258) \\
 
\bottomrule
\end{tabular*}
\end{table}

\begin{table}[tbp]
\centering
\caption{Breakdown of unsuccessful final outcomes. ``Runtime'' combines crashes and timeouts, ``No source'' indicates a missing submission artifact, and ``Unresolved'' counts service errors that returned no grade. Row sums equal 258 minus the valid count.}
\label{tab:failures}
\small
\setlength{\tabcolsep}{8pt}
\begin{tabular*}{\linewidth}{@{\extracolsep{\fill}}lrrrrr@{}}
\toprule
Model & Compile & Wrong output & Runtime & No source & Unresolved \\
\midrule
Claude Opus 5.5 & 6 & 3 & 1 & 0 & 2 \\
GPT-6 Astra & 3 & 4 & 0 & 2 & 0 \\
Claude Sonnet 5.5 & 6 & 7 & 1 & 0 & 1 \\
Claude Haiku 5.5 & 11 & 6 & 3 & 0 & 1 \\
GPT-6 Sol & 10 & 13 & 5 & 0 & 0 \\
GPT-6 Luna & 28 & 30 & 14 & 1 & 0 \\
Kimi K2.6 & 95 & 33 & 11 & 2 & 0 \\
 
\bottomrule
\end{tabular*}
\end{table}

\paragraph{Snapshot reconstruction.}
The script \texttt{scripts/paper\_results.py} reads each selected trial's final result and verifier detail record, verifies matching immutable task digests, and recomputes every valid trial's clipped reward directly from its eight paired timings. It outputs a frozen 1,806-row CSV holding task, job, and trial identifiers, outcomes, token usage, cost basis, expected-output provenance, and source-record hashes. Cached input tokens are already folded into recorded input-token totals and are never double-counted. Consolidation metadata retains original paths and hashes; superseded runs and intermediate summaries are excluded from the analysis.

\paragraph{Missing records and denominators.}
The main metrics use all 258 tasks. Unresolved service errors contribute zero to $P$, $F_p$, and $\bar S$, but we count them separately from build and output failures. In October, Opus had 246 valid ports and ten graded failures. Its mean was 1.0946 on 256 graded trials and 1.0861 on all 258 tasks. The conditional score $\bar S_{\mathrm{valid}}$ in Table~\ref{tab:fullsuite} uses only the 246 valid ports.

Usage records are missing for four distinct tasks, one each for Sonnet and Haiku and two for Opus. Table~\ref{tab:main} and the cost--reward plots use the 254 shared tasks for cost and $\bar S$ (1.0914 for Opus) without imputation. We continue to use all 258 tasks as the denominator for pass rates and $F_{10}$.

\paragraph{Dated API-equivalent cost estimates.}
We reconstruct Astra~6 and Kimi costs from logged token counts using public pricing retrieved on 2026-10-22 \citep{openai2026astrapricing,moonshot2026kimipricing}. Astra~6 is priced at \$10/M standard input tokens, \$1/M cache reads, \$12.50/M cache writes, and \$50/M output tokens, totaling \$765.54; because service tier and cache lifetime are not logged, we assume standard tier and 30-minute cache writes (no request exceeds the 272K input threshold). Kimi is priced at \$0.95/M uncached input, \$0.16/M cache hits, and \$4/M output, totaling \$194.05 with no separate cache-write charge; because Kimi ran via a self-hosted export, that number is a counterfactual API equivalent, not an actual hosting bill. Neither calculation double-counts cached input or reasoning tokens. All other configurations keep their logged API-equivalent totals, including \$1,611.96 across 256 Opus usage records. Exact tariff sources and per-trial receipts are stored alongside each job. None of these figures includes discarded attempts, H100 verification time, sandbox infrastructure, or unlogged surcharges.

\paragraph{Cost of the later configurations.}
Six of the configurations added after the snapshot ran under Harbor, and their job records hold token counts and wall-clock time for every trial (Table~\ref{tab:space-costs}). Each is priced at its model's public list price as of 2026-12-08, with cached input charged once at the cache-read rate; for Astra~6.2 the harness logged a cost at exactly that price. The self-served endpoint behind GLM-5.3, Kimi~K2.6, and Inkling~2~Mini reports no cache hits, so we rebuild them from the per-call prompt lengths: when a call's prompt is at least as long as the previous one, the previous prompt counts as a cache read, as an API with prefix caching would bill an append-only conversation. With no cache discount at all, their mean costs would be \$5.37, \$1.83, and \$0.76 per task. These are counterfactual API prices for runs that paid for GPUs, and Inkling~2~Mini's is one hosting provider's listing, with other hosts listing less. Two trials have no usage record and are left unimputed. The Gemini runs under Antigravity kept no token logs, so they have no cost figure.

\begin{table}[tbp]
\centering
\caption{Generation resources of the six later configurations with token logs, over every task with a record: mean minutes and output tokens (thousands) per task, total and mean API-equivalent cost, the share of input tokens billed as cache reads, and the public list price in USD per million uncached input, cached input, and output tokens. $^{\ast}$: self-served model, with cache reads rebuilt from per-call prompt lengths.}
\label{tab:space-costs}
\small
\setlength{\tabcolsep}{6pt}
\begin{tabular*}{\linewidth}{@{\extracolsep{\fill}}llrrrrrl@{}}
\toprule
Configuration & Agent & Minutes & Output tokens, k ($n$) & Cost, USD ($n$) & Per task & Cached (\%) & List price \\
\midrule
Astra 6.2 & \pbagent{Codex} & 18.6 & 33.2 (258) & 586.66 (258) & 2.27 & 98 & \$8.00 / \$0.40 / \$40.00 \\
Sol 6.1 & \pbagent{Codex} & 13.1 & 34.2 (258) & 249.30 (258) & 0.97 & 65 & \$2.00 / \$0.10 / \$10.00 \\
DeepSeek & \pbagent{Codex} & 58.3 & 87.3 (257) & 136.92 (257) & 0.53 & 49 & \$0.30 / \$0.006 / \$1.20 \\
GLM-5.3$^{\ast}$ & \pbagent{Proximus} & 51.2 & 132.7 (258) & 441.94 (258) & 1.71 & 94 & \$1.40 / \$0.26 / \$4.40 \\
Kimi K2.6$^{\ast}$ & \pbagent{Proximus} & 52.8 & 93.8 (257) & 180.36 (257) & 0.70 & 93 & \$0.95 / \$0.16 / \$4.00 \\
Inkling Mini$^{\ast}$ & \pbagent{Proximus} & 46.0 & 128.5 (258) & 42.62 (258) & 0.17 & 95 & \$0.15 / \$0.015 / \$0.50 \\
 
\bottomrule
\end{tabular*}
\end{table}

\section{Additional Experimental Detail}
\label{app:extra}

This section supplements Section~\ref{sec:experiments} with full-suite speedup distributions and statistics from the frozen 1,806-row snapshot.

\begin{figure}[t]
\centering
\input{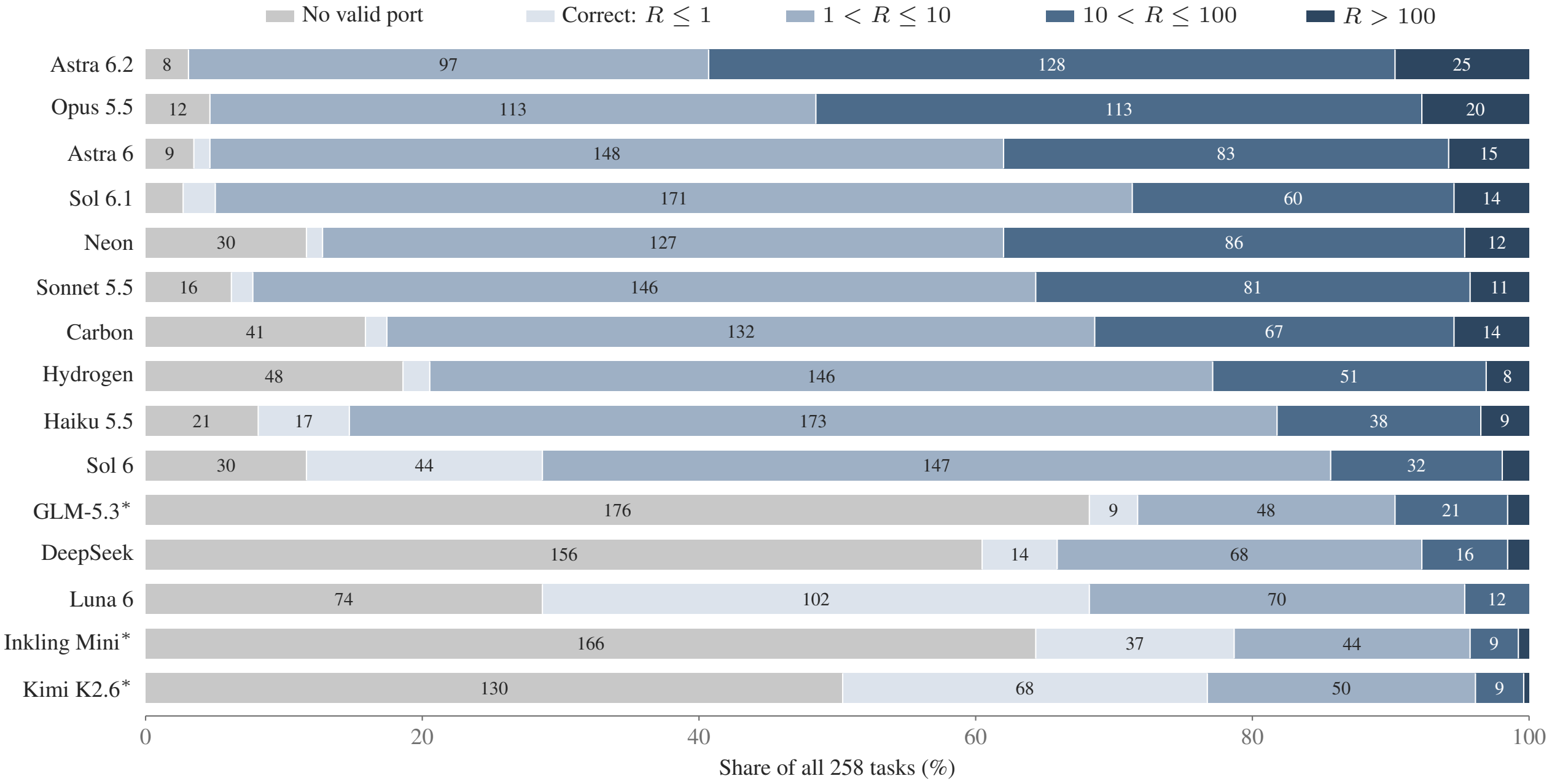}
\caption{\textbf{Outcome distribution across raw speedup bands.} Each bar spans all 258 tasks; gray marks failures, unresolved outcomes, and unreached trials. $R$ is the median across grades of the eight-round geometric-mean speedup over the direct GPU reference. Segment labels show task counts. Ordering and $^{\ast}$ match Table~\ref{tab:fullsuite}. Only the two leaders put most valid ports above $10\times$; middle rows cluster in $1<R\leq 10$, and bottom rows lose most tasks before any port runs.}
\label{fig:gap}
\end{figure}

\subsection{Leaderboard Results by Configuration}
\label{app:leaderboard}

In Table~\ref{tab:fullsuite}, Astra~6 passes three more tasks than Opus yet trails by 0.181 in score. Sonnet~5.5 and Haiku~5.5 differ by 1.9 percentage points on validity and 17.4 on $F_{10}$.

Neon (88\%) and Carbon (84\%) pass fewer tasks than Sonnet (94\%), yet their valid ports score higher on average ($\bar S_{\mathrm{valid}}$ of 0.935 and 0.914 vs.\ 0.863). Neon edges past Sonnet in overall score (0.826 vs.\ 0.809). In the October cohort, Opus leads Astra~6 by 0.177 in mean score (paired 95\% CI $[0.124,0.227]$) despite a pass-rate difference of $-1.16$ percentage points ($[-4.65,2.33]$, Appendix Table~\ref{tab:paired}).

\begin{figure}[tbp]
\centering
\begin{minipage}[c]{0.485\linewidth}
\centering
\begingroup%
\definecolor{winInk}{HTML}{1B2732}\definecolor{winMuted}{HTML}{526371}%
\begin{tikzpicture}[x=1bp,y=-1bp,every node/.style={inner sep=0pt,outer sep=0pt,font=\fontsize{7.2}{8.4}\selectfont}]
\tikzset{win number/.style={font=\fontsize{7.0}{7.8}\sffamily\bfseries\selectfont,text height=5.0bp,text depth=0pt}}
\def\winLegendIndex{0}
\def\winLegendStep{80.33}\def\winLegendWidth{73.33}
\def\winLegendTop{115}
\def\winLabel#1#2#3#4#5#6#7#8{%
  \def\winText{\fontsize{7.5}{9}\selectfont\shortstack{#3\\\textbf{#4}}}%
  \setbox0=\hbox{\pgfinterruptpicture\winText\endpgfinterruptpicture}%
  \edef\winTextWidth{\the\wd0}\edef\winTextHeight{\the\dimexpr\ht0+\dp0\relax}%
  \pgfmathsetmacro{\winScale}{min(#8,#6bp/\winTextWidth,#7bp/\winTextHeight)}%
  \ifdim\winScale pt<1pt
    \edef\winNumber{\the\numexpr\winLegendIndex+1\relax}%
    \node[win number,text=#2] at #5 {\winNumber};
    \pgfmathsetmacro{\winX}{mod(\winLegendIndex,3)*\winLegendStep}%
    \pgfmathsetmacro{\winY}{\winLegendTop+floor(\winLegendIndex/3)*9.3}%
    \node[win number,fill=#1,text=#2,minimum size=7.2bp]
      at ({\winX+3.6},{\winY-2.4}) {\winNumber};
    \node[anchor=base west,text=#1Text] at ({\winX+9.4},\winY) {#3};
    \node[anchor=base east,text=winMuted] at ({\winX+\winLegendWidth},\winY) {#4};
    \let\winLegendIndex\winNumber
  \else
    \node[text=#2,scale=\winScale] at #5 {\winText};
  \fi}
\definecolor{winModel0}{HTML}{9EB0C5}
\colorlet{winModel0Text}{winModel0!55!black}
\fill[winModel0] (0.000,0.000) rectangle (113.372,106.000);
\winLabel{winModel0}{winInk}{Astra 6.2}{48.4\%}{(56.686,53.000)}{109.372}{102.000}{1.600}
\definecolor{winModel1}{HTML}{DCE3EC}
\colorlet{winModel1Text}{winModel1!40!black}
\fill[winModel1] (113.372,0.000) rectangle (234.000,74.917);
\winLabel{winModel1}{winInk}{Opus 5.5}{36.4\%}{(173.686,37.459)}{116.628}{70.917}{1.600}
\definecolor{winModel2}{HTML}{A7B8B7}
\colorlet{winModel2Text}{winModel2!55!black}
\fill[winModel2] (113.372,74.917) rectangle (153.581,106.000);
\winLabel{winModel2}{winInk}{Neon}{5.0\%}{(133.477,90.459)}{36.209}{27.083}{1.036}
\definecolor{winModel3}{HTML}{8CA4BA}
\colorlet{winModel3Text}{winModel3!55!black}
\fill[winModel3] (153.581,74.917) rectangle (181.419,106.000);
\winLabel{winModel3}{winInk}{Astra 6}{3.5\%}{(167.500,90.459)}{23.837}{27.083}{1.000}
\definecolor{winModel4}{HTML}{79677F}
\colorlet{winModel4Text}{winModel4!100!black}
\fill[winModel4] (181.419,74.917) rectangle (199.977,106.000);
\winLabel{winModel4}{white}{Carbon}{2.3\%}{(190.698,90.459)}{14.558}{27.083}{1.000}
\definecolor{winModel5}{HTML}{2D4660}
\colorlet{winModel5Text}{winModel5!100!black}
\fill[winModel5] (199.977,74.917) rectangle (216.988,97.523);
\winLabel{winModel5}{white}{Sol 6.1}{1.6\%}{(208.483,86.220)}{13.012}{18.606}{1.000}
\definecolor{winModel6}{HTML}{B78069}
\colorlet{winModel6Text}{winModel6!70!black}
\fill[winModel6] (216.988,74.917) rectangle (234.000,97.523);
\winLabel{winModel6}{winInk}{Sonnet 5.5}{1.6\%}{(225.494,86.220)}{13.012}{18.606}{1.000}
\definecolor{winModel7}{HTML}{456F64}
\colorlet{winModel7Text}{winModel7!100!black}
\fill[winModel7] (199.977,97.523) rectangle (211.318,106.000);
\winLabel{winModel7}{white}{GLM-5.3}{0.4\%}{(205.647,101.761)}{7.341}{4.477}{1.000}
\definecolor{winModel8}{HTML}{C5AD76}
\colorlet{winModel8Text}{winModel8!55!black}
\fill[winModel8] (211.318,97.523) rectangle (222.659,106.000);
\winLabel{winModel8}{winInk}{Hydrogen}{0.4\%}{(216.988,101.761)}{7.341}{4.477}{1.000}
\definecolor{winModel9}{HTML}{779FB5}
\colorlet{winModel9Text}{winModel9!70!black}
\fill[winModel9] (222.659,97.523) rectangle (234.000,106.000);
\winLabel{winModel9}{winInk}{Inkling Mini}{0.4\%}{(228.329,101.761)}{7.341}{4.477}{1.000}
\begin{scope}\clip (0,0) rectangle (234,106);
\draw[white,line width=0.65bp] (113.372,0.000) -- (113.372,106.000);
\draw[white,line width=0.65bp] (113.372,74.917) -- (234.000,74.917);
\draw[white,line width=0.65bp] (181.419,74.917) -- (181.419,106.000);
\draw[white,line width=0.65bp] (153.581,74.917) -- (153.581,106.000);
\draw[white,line width=0.65bp] (199.977,74.917) -- (199.977,106.000);
\draw[white,line width=0.65bp] (199.977,97.523) -- (234.000,97.523);
\draw[white,line width=0.65bp] (216.988,74.917) -- (216.988,97.523);
\draw[white,line width=0.65bp] (211.318,97.523) -- (211.318,106.000);
\draw[white,line width=0.65bp] (222.659,97.523) -- (222.659,106.000);
\end{scope}
\end{tikzpicture}%
\endgroup%
\end{minipage}\hfill
\begin{minipage}[c]{0.46\linewidth}
\caption{\textbf{Leaders by observed speedup.} Each tile's area counts tasks on which a configuration achieved the highest valid $R$. Astra~6.2 and Opus~5.5 lead on 125 and 94 tasks, respectively, followed by Neon (13) and Astra~6 (9). Six other configurations lead on 17 tasks between them. Five never lead. Since each grade draws new inputs, the ordering can differ from that of the recorded candidate runtimes (Appendix~\ref{app:regrade}).}
\label{fig:dominance}
\end{minipage}
\end{figure}
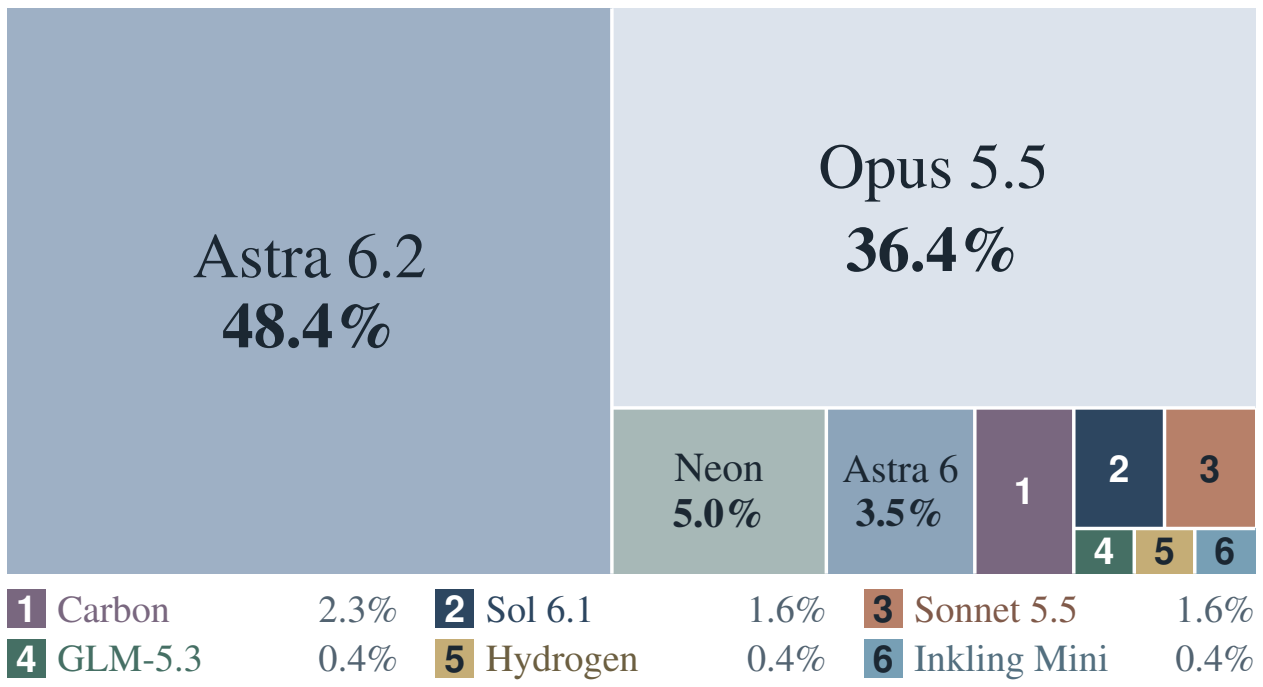

\paragraph{Most valid ports achieve modest speedups.}
Only Astra~6.2 and Opus exceed $10\times$ on more than half of their valid ports (Figure~\ref{fig:gap}). Of 250 valid Astra~6.2 ports, 128 fall in $(10,100]$ and 25 exceed $100\times$. Among the 246 valid Opus ports, 113 fall in the first band and 20 in the second.

The $(1,10]$ band contains 171 ports from Sol~6.1, 148 from Astra~6, and 146 from Sonnet. Further down the leaderboard, more valid ports run at or below reference speed. This group includes 44 of Sol~6's 228 valid ports and 102 of Luna~6's 184.

Ports above $100\times$ remain scarce across all fifteen runs. Just 28 tasks ever clear $100\times$, and all four ports above $1000\times$ sit on \texttt{graph-mincut-\allowbreak stoer-wagner}, whose timing inputs allow a mathematical shortcut we audit in Appendix~\ref{app:integrity}. Pooled across the table, 950 of 2,946 valid ports beat $10\times$ and 1,996 do not. Showing raw bands alongside $\bar S$ guards against a per-round clipping quirk: a port oscillating between $2\times$ and $0.5\times$ scores $S>0$ even though $R=1$ (in October grades, Luna~6 had 96 positive-score trials but only 82 with $R>1$), and log scaling also \mbox{compresses the upper tail.}

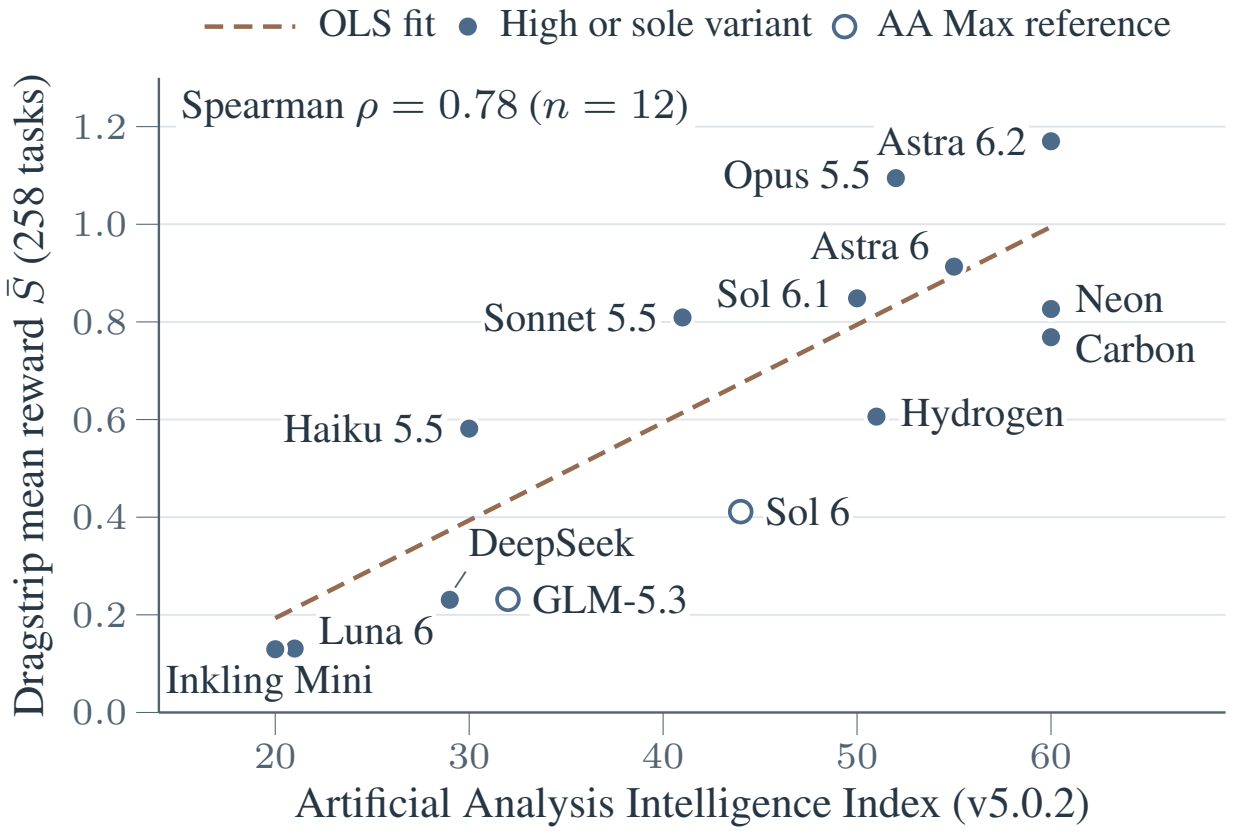
\begin{figure}[htbp]
\centering
\begingroup
\definecolor{aaNavy}{HTML}{4C6B8A}\definecolor{aaInk}{HTML}{263642}
\definecolor{aaMuted}{HTML}{526371}\definecolor{aaGrid}{HTML}{DEE4E9}
\definecolor{aaFit}{HTML}{956C52}
\begin{tikzpicture}[font=\fontsize{7.7}{9}\selectfont,text=aaInk]
\begin{axis}[width=200bp,height=119bp,scale only axis,axis lines=left,
xmin=14,xmax=69,ymin=0,ymax=1.30,
xtick distance=10,ytick distance=0.2,yticklabel style={/pgf/number format/fixed,/pgf/number format/precision=1,/pgf/number format/fixed zerofill},
tick align=outside,axis line style={aaMuted,line width=0.45pt,-},tick style={aaMuted},
tick label style={font=\fontsize{7.5}{9}\selectfont,text=aaMuted,inner sep=1.5pt},
ymajorgrids,grid style={aaGrid,line width=0.35pt},
xlabel={Artificial Analysis Intelligence Index (v5.0.2)},
ylabel={Dragstrip mean reward $\bar S$ (258 tasks)},
label style={font=\fontsize{8.2}{9.5}\selectfont,inner sep=2pt},
legend columns=3,legend cell align=left,legend style={at={(0.5,1.035)},anchor=south,draw=none,fill=none,inner sep=0pt,column sep=2pt,font=\fontsize{7.4}{9}\selectfont}]
\addplot[aaFit,line width=0.85pt,dash pattern=on 3.5pt off 2pt,mark=none] coordinates {(20,0.19322754) (60,0.99462795)};
\addlegendentry{OLS fit}
\addplot[only marks,mark=*,mark size=2.05pt,mark options={draw=white,fill=aaNavy,line width=0.7pt}] coordinates {(60,1.17001357) (52,1.09449767) (55,0.91320039) (50,0.84826279) (60,0.82640891) (41,0.80911008) (60,0.76866047) (51,0.60598837) (30,0.58143953) (29,0.23078837) (21,0.13092946) (20,0.12954884)};
\addlegendentry{High or sole variant}
\addplot[only marks,mark=*,mark size=2.05pt,mark options={draw=aaNavy,fill=white,line width=0.7pt}] coordinates {(44,0.41136047) (32,0.23184070)};
\addlegendentry{AA Max reference}
\node[anchor=east,xshift=-4pt,yshift=0pt,inner sep=0.4pt,fill=white] at (axis cs:60,1.17001357) {Astra 6.2};
\node[anchor=east,xshift=-4pt,yshift=0pt,inner sep=0.4pt,fill=white] at (axis cs:52,1.09449767) {Opus 5.5};
\node[anchor=east,xshift=-4pt,yshift=4pt,inner sep=0.4pt,fill=white] at (axis cs:55,0.91320039) {Astra 6};
\node[anchor=east,xshift=-4pt,yshift=1pt,inner sep=0.4pt,fill=white] at (axis cs:50,0.84826279) {Sol 6.1};
\node[anchor=west,xshift=4pt,yshift=2pt,inner sep=0.4pt,fill=white] at (axis cs:60,0.82640891) {Neon};
\node[anchor=east,xshift=-4pt,yshift=0pt,inner sep=0.4pt,fill=white] at (axis cs:41,0.80911008) {Sonnet 5.5};
\node[anchor=west,xshift=4pt,yshift=-2pt,inner sep=0.4pt,fill=white] at (axis cs:60,0.76866047) {Carbon};
\node[anchor=west,xshift=4pt,yshift=0pt,inner sep=0.4pt,fill=white] at (axis cs:51,0.60598837) {Hydrogen};
\node[anchor=east,xshift=-4pt,yshift=0pt,inner sep=0.4pt,fill=white] at (axis cs:30,0.58143953) {Haiku 5.5};
\node[anchor=west,xshift=4pt,yshift=0pt,inner sep=0.4pt,fill=white] at (axis cs:44,0.41136047) {Sol 6};
\node[anchor=west,xshift=4pt,yshift=0pt,inner sep=0.4pt,fill=white] at (axis cs:32,0.23184070) {GLM-5.3};
\draw[aaMuted,line width=0.35pt] ([xshift=1pt,yshift=2.3pt]axis cs:29,0.23078837) -- ++(2pt,3pt);
\node[anchor=south west,xshift=3pt,yshift=6pt,inner sep=0.4pt,fill=white] at (axis cs:29,0.23078837) {DeepSeek};
\node[anchor=west,xshift=4pt,yshift=3.5pt,inner sep=0.4pt,fill=white] at (axis cs:21,0.13092946) {Luna 6};
\node[anchor=north,xshift=-1pt,yshift=-2.5pt,inner sep=0.4pt,fill=white] at (axis cs:20,0.12954884) {Inkling Mini};
\node[anchor=north west,inner sep=1pt,fill=white] at (rel axis cs:0.015,0.99) {Spearman $\rho=0.78$ ($n=12$)};
\end{axis}
\end{tikzpicture}
\endgroup
\caption{\textbf{General capability and GPU porting.} We compare the \href{https://artificialanalysis.ai/methodology/intelligence-benchmarking}{AA Intelligence Index} with mean reward over 258 tasks (Table~\ref{tab:fullsuite}, scale 0--4). Spearman's $\rho$ and the dashed ordinary least-squares fit use eleven High variants and Inkling Mini's sole variant. Open circles show AA Max scores for Sol~6 and GLM-5.3, whose High scores were unavailable.}
\label{fig:aa-index}
\end{figure}

\paragraph{General model capability.}
Across 12 configurations, full-suite mean reward correlates with the Artificial Analysis Intelligence Index at Spearman $\rho=0.78$ (Figure~\ref{fig:aa-index}). Even so, general benchmarks leave wide spread: Astra~6.2, Neon, and Carbon all sit at index 60 yet score 1.170, 0.826, and 0.769, a 0.40-point gap roughly double the fitted-line rise from index 50 to 60 (0.20 points). Meanwhile, Opus~5.5 (index 52, score 1.094) and Sonnet~5.5 (41, 0.809) outscore higher-indexed routes like Hydrogen (51, 0.606), so general rankings only loosely predict CUDA speed.

\begin{figure}[htbp]
\begin{minipage}[t]{0.48\linewidth}
\centering
\pbgraphic{\linewidth}{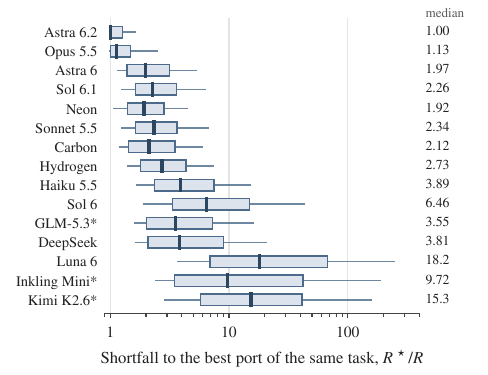}
\caption{\textbf{Shortfall from the best observed speedup.} For each valid port, $R^\star/R$ compares its speedup to the largest recorded on that task across all fifteen configurations (Table~\ref{tab:fullsuite}). Boxes span the interquartile range, whiskers the 10th--90th percentiles, and bars mark medians. Astra~6.2 and Opus set the best ratio on 125 and 94 tasks, respectively, giving them unit shortfall on those tasks.}
\label{fig:shortfall}
\end{minipage}\hfill
\begin{minipage}[t]{0.48\linewidth}
\centering
\input{generated/space_failures_plot.tex}
\caption{\textbf{Where tasks are lost.} Share of all 258 tasks without a valid port by failure stage (labels show task counts; mixed-outcome ports count once under their failure mode; rows follow Table~\ref{tab:fullsuite}). Build errors are rejected by \texttt{nvcc}; wrong outputs compile but disagree on hidden inputs; missing ports end without a submission. Self-hosted open-weight models and DeepSeek lose most tasks at compilation, where top hosted agents lose at most six.}
\label{fig:failures}
\end{minipage}
\end{figure}

\paragraph{Shortfall from the best observed speedup.}
Let $R^\star_j$ be the largest recorded speedup on task $j$ among the valid ports under comparison. Multiplying all of that task's ratios by a common positive factor preserves their order and each port's \emph{shortfall} $R^\star_j/R_j\geq 1$, but can change $F_p$ and $\bar S$. Shortfall compares observed speedups across separate grades (Appendix~\ref{app:attribution}).

Figure~\ref{fig:shortfall} compares valid ports within each task. Outside the two leaders, median shortfalls include $1.9\times$ for Neon, $2.0\times$ for Astra~6, $2.1\times$ for Carbon, $2.3\times$ for Sol~6.1 and Sonnet, $2.7\times$ for Hydrogen, $3.9\times$ for Haiku, $6.5\times$ for Sol~6, and $15\times$--$18\times$ for Kimi~K2.6 and Luna~6. For 36\% of Sol~6's valid ports the shortfall reaches at least $10\times$ (Appendix Table~\ref{tab:space-shortfall}). Astra~6.2 and Opus often set the benchmark themselves (Figure~\ref{fig:dominance}). These comparisons measure the gap to the best observed port and leave open how much further that port could improve.

Across all fifteen runs, every task has at least one valid port, though \texttt{geo-psha-hazard} has just one owing to a benchmark defect dissected in Section~\ref{sec:reliability}. On 169 tasks, at least one configuration produces a valid port more than $10\times$ faster than the direct GPU reference. Even on that subset, Neon leaves 49 valid ports at or below $10\times$, Astra~6 and Sonnet leave 68 each, Sol~6.1 leaves 90, and Haiku leaves 111, versus 10 for Astra~6.2 and 25 for Opus. Within those 169 tasks, 26 clear $10\times$ under a single configuration (18 under Astra~6.2 alone), while 121 clear it under both Astra~6.2 and Opus. None of the fifteen runs breaks $10\times$ on the remaining 89 tasks (median best ratio $5.4\times$), 52 of which sit in the strongest reference third.

\paragraph{Failure stages vary by tier.}
Each of the top four configurations loses at most nine tasks to build and wrong-output errors combined (Figure~\ref{fig:failures}). For lower-scoring configurations, pass rates remain informative. Luna~6 loses 28 tasks at compile time and 33 to wrong outputs. DeepSeek loses 66 and 48, respectively. Compilation accounts for 326 of 434 failed submissions from the three self-hosted configurations (75\%), including 115 of GLM-5.3's 237 submissions, 132 of Inkling~Mini's 256, and 79 of Kimi~K2.6's 243 (Appendix Table~\ref{tab:space-failures}). GLM-5.3's 82 valid ports reach a median $3.6\times$ speedup.

On passing tasks, GLM-5.3 scores 0.729, between Haiku (0.633) and Sonnet (0.863). Its full-suite score is 0.232. Median valid speedups are $0.97\times$ for Kimi~K2.6 and $1.27\times$ for Inkling~Mini. All three used Proximus, so the compile rates reflect both the model and the framework.

\FloatBarrier
\subsection{Original October Grades and Case Studies}
\label{app:october}

\paragraph{Raw speedup distributions in October.}
Across passing submissions, median geometric-mean speedup $R$ stands at 11.6 (Opus), 7.1 (Astra~6), 5.9 (Sonnet), 3.4 (Haiku), 1.9 (Sol~6), 0.9 (Luna~6), and 0.9 (Kimi). Using the original October grades for these seven configurations, counts in that order are 0, 4, 5, 14, 46, 103, and 62 valid ports with $R\leq1$; 112, 146, 146, 175, 149, 71, and 50 in $(1,10]$; 112, 85, 80, 40, 31, 11, and 4 in $(10,100]$; and 22, 14, 12, 8, 4, 0, and 1 above $100\times$.

\paragraph{Exploratory CPU-relative speedups.}
During grading, the verifier caches one unpaired CPU runtime on the timing input, which plays no role in scoring. Against that baseline, the number of valid ports running slower than the CPU binary is 0 (Opus), 0 (Astra~6), 1 (Sonnet), 1 (Haiku), 3 (Sol~6), 13 (Luna~6), and 5 (Kimi), while median CPU-relative speedups among valid ports reach roughly 800, 531, 384, 267, 145, 63, and 78. Coarse as they are, these numbers show that trailing the direct reference rarely means failing to speed up the original CPU program.

\paragraph{Pairwise head-to-head outcomes.}
Task by task, Opus outscores Astra~6 on 188 tasks, ties on two, and trails on 68; restricting to the 238 tasks where both submit valid code, Opus is faster on 180. Astra~6 outscores Sonnet on 151 tasks and trails on 105, while Sonnet beats Haiku on 186 and loses on 68. Across the 146 tasks where at least one configuration clears $10\times$, the number of configurations achieving $R>10$ is one on 40 tasks, two on 26, three on 30, four on 21, five on 17, six on 11, and all seven on just one.

\paragraph{Best-of-seven coverage across categories.}
Among the 257 tasks with a valid port, the highest observed speedup exceeds $100\times$ on 23 tasks, lands in $(10,100]$ on 123, in $(2,10]$ on 106, and in $(1,2]$ on five; no task's best passing port runs slower than the reference. The 111 tasks with a valid October port but no October port above $10\times$ include 15 of 29 in data and systems, 15 of 25 in earth and space, 11 of 18 in physics and materials, 10 of 13 in simulation and finance, 10 of 32 in signals and vision, and 5 of 20 in graphs and trees. By share, tasks without a tenfold port cluster most heavily in simulation and finance, physics and materials, earth and space, and data and systems.

\paragraph{Output verbosity and generation time.}
Across the 257 tasks with usage logs for both models, Haiku's retained runs emit an average of 130.4 thousand output tokens per task versus 54.6 thousand for Sonnet (Table~\ref{tab:resources}). That extra volume matches Haiku's longer wall-clock runs, though aggregate counts cannot separate extra turns from longer code drafts or verbose tool logs. The later Codex routes are terser still: Astra~6.2 and Sol~6.1 emit 33 and 34 thousand output tokens per task (Table~\ref{tab:space-costs}). Appendix~\ref{app:cost} reports the within-configuration correlations between output length and speedup.

\paragraph{Inspected Astra~6 submissions.}
The two Astra~6 programs discussed in Section~\ref{sec:attribution} were among the fastest entries on their respective tasks. The other agents' results help explain why the speedups differ so much. On \texttt{dp-subset-sched}, valid ports span $17\times$--$407\times$. The CUDA reference builds a dense table indexed by subset and last job, grouping subsets on the host. Astra~6 constructs only precedence-closed subsets on the GPU, compacts each layer and reuses each predecessor row across successors within a warp. On \texttt{numfn-popbase-euler}, all valid ports fall between $3.3\times$ and $5.8\times$. The reference already checks batches in parallel. Astra~6 replaces 128-bit modular multiplication with Montgomery squaring and two-bit exponentiation. Both ports preserve exact integer outputs.

We inspected the source of two Astra~6 submissions, \nolinkurl{dp-subset-sched__bQvDANG} ($407.3\times$; functions \nolinkurl{enumerate_ideals}, \nolinkurl{advance_layer}, and \texttt{prepare}) and \nolinkurl{numfn-popbase-euler__pfCbGtg} ($5.82\times$; functions \nolinkurl{square_montgomery}, \nolinkurl{euler_power}, and \nolinkurl{jacobi_small}), each alongside the corresponding \nolinkurl{gpu_ref.cu}. Both programs passed grading on hidden inputs, though reading code alone does not isolate the speedup share of each individual optimization. Source hashes and inspection notes are archived in \nolinkurl{generated/analysis_case_studies.json}.

\section{Paired Comparisons and Sensitivity Checks}
\label{app:robustness}

\paragraph{How well separated are neighboring configurations?}
We sort the fifteen configurations by observed mean score and compare each with its immediate neighbor. For each of the 10,000 task samples used in Table~\ref{tab:fullsuite}, we average the paired differences in score, assigning zero to missing or failed submissions. We keep the original pairs even when a resample changes the ranking. Each interval in Table~\ref{tab:adjacent} describes how sensitive one comparison is to the choice of tasks for these fixed programs. An interval that includes zero leaves the ordering uncertain. We chose the pairs after observing the scores. The intervals describe individual comparisons and have no joint coverage guarantee for the ranking.

\begin{table}[htbp]
\centering
\caption{Adjacent configurations in Table~\ref{tab:fullsuite}. The gap is the first configuration's mean score minus the second's. Seven of fourteen intervals contain zero. Subsequent tables in this section use the original seven October runs.}
\label{tab:adjacent}
\small
\begin{tabular*}{0.88\linewidth}{@{\extracolsep{\fill}}llrr@{}}
\toprule
Higher observed score & Next configuration & Gap & Paired 95\% interval \\
\midrule
Astra 6.2 & Opus 5.5 & $0.0755$ & $[0.0209, 0.1315]$ \\
Opus 5.5 & Astra 6 & $0.1813$ & $[0.1281, 0.2310]$ \\
Astra 6 & Sol 6.1 & $0.0649$ & $[0.0307, 0.1005]$ \\
Sol 6.1 & Neon & $0.0219$ & $[-0.0355, 0.0819]$ \\
Neon & Sonnet 5.5 & $0.0173$ & $[-0.0434, 0.0766]$ \\
Sonnet 5.5 & Carbon & $0.0404$ & $[-0.0157, 0.0974]$ \\
Carbon & Hydrogen & $0.1627$ & $[0.0956, 0.2320]$ \\
Hydrogen & Haiku 5.5 & $0.0245$ & $[-0.0410, 0.0882]$ \\
Haiku 5.5 & Sol 6 & $0.1701$ & $[0.1102, 0.2267]$ \\
Sol 6 & GLM-5.3 & $0.1795$ & $[0.1168, 0.2427]$ \\
GLM-5.3 & DeepSeek & $0.0011$ & $[-0.0642, 0.0665]$ \\
DeepSeek & Luna 6 & $0.0999$ & $[0.0414, 0.1618]$ \\
Luna 6 & Inkling Mini & $0.0014$ & $[-0.0400, 0.0401]$ \\
Inkling Mini & Kimi K2.6 & $0.0139$ & $[-0.0207, 0.0506]$ \\
 
\bottomrule
\end{tabular*}
\end{table}

\paragraph{October cohort.}
The remaining tables in this section use the original grades of the seven October configurations. Section~\ref{sec:reliability} also reports exclusions applied to all fifteen leaderboard configurations.

\begin{table*}[tbp]
\centering
\caption{\textbf{Cost--reward frontier}, ordered by mean API-equivalent cost. Correctness and $F_{10}$ use all 258 tasks; cost, mean reward, and frontier membership use the 254 tasks with complete usage records across all configurations. Bold marks column optima. ``Stability'' gives the percentage of 10,000 paired task resamples in which a configuration remains non-dominated. $\dagger$: public-tariff estimate from logged tokens; remaining rows use logged API equivalents for retained runs.}
\label{tab:main}
\begingroup
\footnotesize
\setlength{\tabcolsep}{5pt}
\renewcommand{\arraystretch}{1.2}
\begin{tabular*}{\textwidth}{@{\extracolsep{\fill}}llrrrrlcr@{}}
\toprule
& & \multicolumn{2}{c}{Full suite ($N=258$)} & \multicolumn{5}{c@{}}{Common cost cohort ($N=254$)} \\
\cmidrule(l{\tabcolsep}r{\tabcolsep}){3-4}\cmidrule(l{\tabcolsep}){5-9}
Agent & Model & Correct (\%) & $F_{10}$ (\%) & Cost (USD/task) & Reward $\bar S$ & 95\% interval & Frontier & Stability (\%) \\
\midrule
Codex & GPT-6 Luna & 71.7 & 4.3 & \textbf{0.0129}\phantom{$^{\dagger}$} & 0.131 & [0.093, 0.173] & \cmark & 100.0 \\
Codex & GPT-6 Sol & 89.1 & 13.6 & 0.3443\phantom{$^{\dagger}$} & 0.396 & [0.337, 0.459] & \cmark & 56.4 \\
Claude Code & Claude Haiku 5.5 & 91.9 & 18.6 & 0.3470\phantom{$^{\dagger}$} & 0.586 & [0.519, 0.656] & \cmark & 100.0 \\
Codex & Kimi K2.6 & 45.3 & 1.9 & 0.7548$^{\dagger}$ & 0.088 & [0.057, 0.124] & -- & 0.0 \\
Claude Code & Claude Sonnet 5.5 & 94.2 & 35.7 & 0.8905\phantom{$^{\dagger}$} & 0.819 & [0.748, 0.890] & \cmark & 100.0 \\
Codex & GPT-6 Astra & \textbf{96.5} & 38.4 & 2.9731$^{\dagger}$ & 0.898 & [0.826, 0.973] & \cmark & 99.9 \\
Claude Code & Claude Opus 5.5 & 95.3 & \textbf{51.9} & 6.2738\phantom{$^{\dagger}$} & \textbf{1.091} & [1.017, 1.168] & \cmark & 100.0 \\
 
\bottomrule
\end{tabular*}
\endgroup
\end{table*}

\paragraph{Bootstrap resampling protocol.}
For the differences in pass rate and tenfold coverage in Section~\ref{sec:gap} and Appendix~\ref{app:generations}, we use the same 10,000 paired task draws as Table~\ref{tab:fullsuite} (seed 20261208). Each draw gives paired differences in pass rate and tenfold coverage, holding submissions and grades fixed. We report the 2.5th and 97.5th percentiles across draws.

Confidence intervals for the cohort's points in Figure~\ref{fig:cost} use 10,000 shared task resamples drawn with seed 20261016 (and seed 20261017 for the 254-task cost cohort). Paired contrasts and frontier-stability counts likewise use 10,000 resamples under seed 20261017, produced by \texttt{scripts/paper\_analysis.py}. Each resample draws one vector of task indices shared across every configuration, with a separate index draw for the 254-task cost subset. All reported 95\% intervals are unadjusted descriptive percentiles. Pairing matches configurations on task identity, even though separate evaluation jobs drew independent random hidden inputs and used distinct operational caps.

\begin{table}[tbp]
\centering
\caption{Paired contrasts between adjacent configurations in the task-mean score ranking (first minus second). Correctness differences are in percentage points. Intervals reflect sensitivity to task composition for the observed runs.}
\label{tab:paired}
\small
\renewcommand{\arraystretch}{1.15}
\setlength{\tabcolsep}{0pt}
\begin{tabular*}{\linewidth}{@{}l@{\extracolsep{\fill}}r@{\extracolsep{0pt}\hspace{6pt}}l@{\extracolsep{\fill}}r@{\extracolsep{0pt}\hspace{6pt}}l@{}}
\toprule
& \multicolumn{2}{c}{Mean score} & \multicolumn{2}{c}{Correctness (pp)} \\
\cmidrule{2-3}\cmidrule{4-5}
Contrast & $\Delta\bar S$ & 95\% interval & $\Delta P$ & 95\% interval \\
\midrule
Opus 5.5 -- Astra 6 & 0.177 & [0.124, 0.227] & $-$1.16 & [$-$4.65, 2.33] \\
Astra 6 -- Sonnet 5.5 & 0.093 & [0.041, 0.148] & 2.33 & [$-$0.78, 5.81] \\
Sonnet 5.5 -- Haiku 5.5 & 0.231 & [0.178, 0.284] & 2.33 & [$-$1.94, 6.59] \\
Haiku 5.5 -- Sol 6 & 0.181 & [0.123, 0.238] & 2.71 & [$-$2.33, 7.75] \\
Sol 6 -- Luna 6 & 0.272 & [0.218, 0.330] & 17.44 & [11.24, 23.64] \\
Luna 6 -- Kimi K2.6 & 0.038 & [$-$0.006, 0.082] & 26.36 & [19.37, 33.72] \\
 
\bottomrule
\end{tabular*}
\end{table}

\begin{table}[tbp]
\renewcommand{\arraystretch}{1.15}
\begin{minipage}[t]{0.56\linewidth}
\centering
\caption{Sensitivity of mean score to task weighting and outlier auditing. Group and domain means average within each of the 16 categories or 108 source domains before taking an unweighted average across labels. ``Audit-zero'' retains all 258 tasks while setting audit-flagged scores to zero. Only domain weighting changes the ranking, swapping the two lowest-scoring configurations. The largest change in mean score under any of these checks is at most 0.04.}
\label{tab:robustness}
\small
\setlength{\tabcolsep}{4pt}
\begin{tabular*}{\linewidth}{@{\extracolsep{\fill}}lrrrr@{}}
\toprule
Configuration & Task mean & Group mean & Domain mean & Audit-zero \\
\midrule
Opus 5.5 & 1.086 & 1.092 & 1.070 & 1.086 \\
Astra 6 & 0.909 & 0.907 & 0.876 & 0.897 \\
Sonnet 5.5 & 0.816 & 0.821 & 0.816 & 0.816 \\
Haiku 5.5 & 0.585 & 0.569 & 0.582 & 0.585 \\
Sol 6 & 0.404 & 0.383 & 0.414 & 0.404 \\
Luna 6 & 0.132 & 0.140 & 0.123 & 0.132 \\
Kimi K2.6 & 0.094 & 0.101 & 0.127 & 0.094 \\
 
\bottomrule
\end{tabular*}
\end{minipage}\hfill
\begin{minipage}[t]{0.40\linewidth}
\centering
\caption{Percentage of 10,000 paired task resamples in which each configuration stays non-dominated on time (all 258 tasks) and on cost (the 254 with complete cost logs), under the recorded trajectories and stated pricing assumptions. Astra~6's unrounded time-frontier stability is 99.97\%.}
\label{tab:frontier-stability}
\small
\setlength{\tabcolsep}{4pt}
\begin{tabular*}{\linewidth}{@{\extracolsep{\fill}}lrr@{}}
\toprule
Configuration & Time frontier (\%) & Cost frontier (\%) \\
\midrule
Opus 5.5 & 100.0 & 100.0 \\
Astra 6 & 100.0 & 99.9 \\
Sonnet 5.5 & 100.0 & 100.0 \\
Haiku 5.5 & 0.0 & 100.0 \\
Sol 6 & 100.0 & 56.4 \\
Luna 6 & 100.0 & 100.0 \\
Kimi K2.6 & 0.0 & 0.0 \\
 
\bottomrule
\end{tabular*}
\end{minipage}
\end{table}

\paragraph{Behavior of clipped scores near parity.}
A port that runs $10\times$ as fast as the reference in every round earns $S=1$. At $100\times$ it earns $S=2$. Now consider a port that alternates between $2\times$ and $0.5\times$. Its geometric mean speedup is exactly one, yet its score is positive because clipping removes the penalty for each slow round before we average. This distinction affects the results for Luna~6, for example. Of its October trials, 96 have $S_j>0$ and only 82 have $R_j>1$. Table~\ref{tab:fullsuite} therefore reports coverage directly from $R_j$. A score of zero alone cannot distinguish a slowdown from a tie.

\paragraph{Common-oracle subset.}
On 155 tasks, the logs confirm that the GPU reference supplied expected outputs for all seven configurations. The ranking stays the same on these tasks. Which oracle supplied the outputs depended on the order of grading, so this subset alone cannot establish how switching oracles would affect the ranking. We leave the oracle unspecified wherever the logs lack a record.

\paragraph{Excluding defective tasks and splitting the Opus cohorts.}
For the seven October configurations, excluding the five defects in Table~\ref{tab:defects} changes $P$ by up to 0.72 percentage points, $F_{10}$ by up to 0.37 points, and $\bar S$ by less than 0.01 (Table~\ref{tab:defect-cohort}). Because the two Opus cohorts cover disjoint subsets of tasks, their raw scores cannot be compared directly against each other; inside each cohort, all seven configurations still land in the exact same order, with Opus outscoring Astra~6 by 0.15 on the 124 baseline tasks and by 0.20 on the 134 updated-prompt tasks.

\begin{table*}[tbp]
\centering
\caption{Main metrics over all 258 tasks, over the 253 tasks excluding the five defective ones, and mean score split by Opus cohort: 124 baseline trials and 134 trials using the updated prompt instructions (Appendix~\ref{app:results}).}
\label{tab:defect-cohort}
\small
\setlength{\tabcolsep}{6pt}
\begin{tabular*}{\linewidth}{@{\extracolsep{\fill}}lrrrrrrrr@{}}
\toprule
& \multicolumn{3}{c}{All tasks ($N=258$)} & \multicolumn{3}{c}{Excl.\ defective ($N=253$)} & \multicolumn{2}{c@{}}{$\bar S$ by Opus cohort} \\
\cmidrule(l{\tabcolsep}r{\tabcolsep}){2-4}\cmidrule(l{\tabcolsep}r{\tabcolsep}){5-7}\cmidrule(l{\tabcolsep}){8-9}
Configuration & $P$ (\%) & $F_{10}$ & $\bar S$ & $P$ (\%) & $F_{10}$ & $\bar S$ & Baseline (124) & Updated (134) \\
\midrule
Opus 5.5 & 95.3 & 51.9 & 1.086 & 95.7 & 52.2 & 1.090 & 1.162 & 1.016 \\
Astra 6 & 96.5 & 38.4 & 0.909 & 97.2 & 38.3 & 0.916 & 1.011 & 0.815 \\
Sonnet 5.5 & 94.2 & 35.7 & 0.816 & 94.5 & 36.0 & 0.822 & 0.842 & 0.792 \\
Haiku 5.5 & 91.9 & 18.6 & 0.585 & 92.5 & 19.0 & 0.595 & 0.624 & 0.549 \\
Sol 6 & 89.1 & 13.6 & 0.404 & 89.7 & 13.8 & 0.410 & 0.440 & 0.372 \\
Luna 6 & 71.7 & 4.3 & 0.132 & 71.5 & 4.3 & 0.134 & 0.139 & 0.126 \\
Kimi K2.6 & 45.3 & 1.9 & 0.094 & 45.8 & 2.0 & 0.096 & 0.090 & 0.097 \\
 
\bottomrule
\end{tabular*}
\end{table*}

\section{Task Categories and Observed Efficiency}
\label{app:categories}

\begin{figure}[t]
\centering
\input{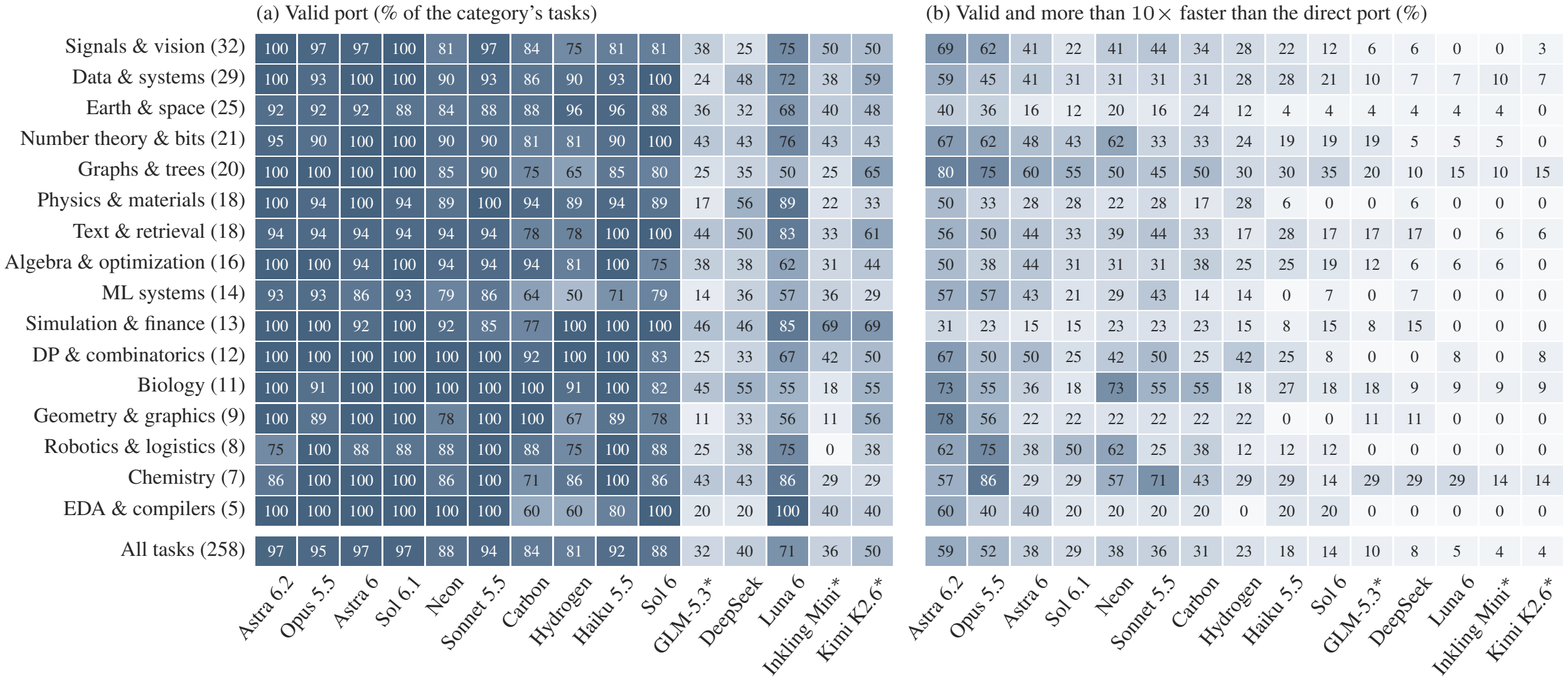}
\caption{\textbf{Validity and tenfold coverage by task category.} Rows are the 16 reporting categories with task counts; columns are the fifteen configurations ordered as in Table~\ref{tab:fullsuite}, with the bottom row repeating full-suite shares. (a) Share of tasks with a valid port. (b) Share exceeding $10\times$ over the direct reference. Both panels share a 0--100\% scale with rounded percentages. $^{\ast}$: self-hosted open-weight model.}
\label{fig:categories}
\end{figure}

The 16 categories in Table~\ref{tab:categories} come from a fixed mapping over the 108 source-domain labels. We archive this mapping together with each task's content-addressed reference, description, and verifier comparison mode (read directly from version-1.5.4 verifier metadata) in \nolinkurl{generated/task_category_catalog.json}. Figure~\ref{fig:categories} plots validity and tenfold coverage across all 16 categories, and Table~\ref{tab:category-scores} gives the matching mean rewards.

\paragraph{Category differences in validity and speed.}
Figure~\ref{fig:categories} breaks validity and tenfold coverage down across the 16 categories. Leading configurations pass tasks at nearly uniform rates everywhere, whereas tenfold coverage swings widely: Astra~6.2 hits $10\times$ on 80\% of graph-and-tree tasks but 31\% of simulation-and-finance tasks, and Opus ranges from 23\% to 86\% (15 of 20 graph-and-tree vs.\ 3 of 13 simulation-and-finance tasks). Earth and space, physics and materials, and simulation and finance sit below the suite average for every top-six configuration, while in ML systems Haiku, Sol~6, Luna~6, and Kimi pass 29--79\% of the 14 tasks with zero $10\times$ ports, and self-hosted open-weight runs drop tasks across every group.

\paragraph{Category-level patterns in the October cohort.}
Breaking outcomes down by category shows where speed lags most (Figure~\ref{fig:categories} plots the leaderboard grades of every configuration; the counts below and the mean scores in Table~\ref{tab:category-scores} are the cohort's October grades). Opus passes all 20 graph-and-tree tasks and beats $10\times$ on 15 (mean score 1.563), yet passes all 13 simulation-and-finance tasks while clearing $10\times$ on just three (0.805). Similarly, Astra~6 solves all 18 physics-and-materials tasks correctly, but only five exceed $10\times$.

Across categories, Opus's $F_{10}$ spans 23\% (simulation and finance) to 86\% (chemistry), while Astra~6 ranges from 11\% (geometry and graphics) to 60\% (graphs and trees). Graphs and trees ranks first or second in $F_{10}$ for all five stronger configurations, whereas earth and space, physics and materials, and simulation and finance consistently fall below the overall $F_{10}$ of Opus, Astra~6, Sonnet, and Haiku. In ML systems, Haiku, Sol~6, Luna~6, and Kimi pass 29--79\% of the 14 tasks without achieving a single $10\times$ speedup. Category averages blend algorithmic dependencies, memory-access patterns, and reference strength together.

\begin{table}[tbp]
\centering
\caption{\textbf{Task taxonomy and comparison modes.} Every task belongs to one of 16 reporting categories aggregating the 108 source-domain labels. ``Exact'' and ``Numeric'' count output-comparison rules rather than floating-point usage inside the code; the examples in each row illustrate the kinds of workloads assigned to that category.}
\label{tab:categories}
\begingroup
\footnotesize
\setlength{\tabcolsep}{3.5pt}
\renewcommand{\arraystretch}{1.18}
\begin{tabularx}{\textwidth}{@{}lrrrrX@{}}
\toprule
Category & Tasks & Domains & Exact & Numeric & Representative computations \\
\midrule
Signals \& vision & 32 & 15 & 26 & 6 & Optical flow, Hough voting, spectral transforms, image reconstruction \\
Data \& systems & 29 & 9 & 27 & 2 & Error-correcting codes, hash tables, database queries, packet processing \\
Earth \& space & 25 & 9 & 12 & 13 & PDE solvers, seismic imaging, astronomical signal searches \\
Number theory \& bits & 21 & 9 & 21 & 0 & Modular arithmetic, integer searches, exact bit-level computation \\
Graphs \& trees & 20 & 5 & 20 & 0 & Flow and cuts, shortest paths, community detection, tree queries \\
Physics \& materials & 18 & 11 & 13 & 5 & Particle dynamics, lattice models, transport, material microstructure \\
Text \& retrieval & 18 & 8 & 18 & 0 & String matching, compression, tokenization, ranked retrieval \\
Algebra \& optimization & 16 & 5 & 7 & 9 & Sparse solvers, factorizations, tensor operations, numerical optimization \\
ML systems & 14 & 2 & 13 & 1 & Model inference, quantized optimization, expert routing, clustering \\
Simulation \& finance & 13 & 10 & 13 & 0 & Event simulation, financial risk, auctions, stateful market models \\
DP \& combinatorics & 12 & 6 & 12 & 0 & Subset recurrences, counting, packing, constrained search \\
Biology & 11 & 4 & 10 & 1 & Sequence analysis, phylogenetic likelihoods, RNA folding, proteomics \\
Geometry \& graphics & 9 & 5 & 9 & 0 & Geometric predicates, mesh operations, collision tests, rendering \\
Robotics \& logistics & 8 & 4 & 8 & 0 & Motion planning, map fusion, routing, packing, scheduling \\
Chemistry & 7 & 3 & 5 & 2 & Molecular fingerprints, docking, electronic-structure computation \\
EDA \& compilers & 5 & 3 & 5 & 0 & Circuit timing and routing, fault simulation, program analysis \\
 
\midrule
Total & 258 & 108 & 219 & 39 & \\
\bottomrule
\end{tabularx}
\endgroup
\end{table}

\begin{table}[tbp]
\centering
\caption{Mean clipped log-speed reward $\bar S$ per category, counting unsuccessful and unresolved trials as zero. Bold highlights the highest observed mean in each row (descriptive only). Categories hold 5--32 tasks; task-weighted column averages match the cohort's October full-suite scores, which lie within 0.009 of those in Table~\ref{tab:fullsuite}, while unweighted row averages produce the group means in Table~\ref{tab:robustness}.}
\label{tab:category-scores}
\small
\setlength{\tabcolsep}{7pt}
\begin{tabular*}{\linewidth}{@{\extracolsep{\fill}}lrrrrrrrr@{}}
\toprule
Category & Tasks & Opus 5.5 & Astra~6 & Sonnet 5.5 & Haiku 5.5 & Sol~6 & Luna~6 & Kimi K2.6 \\
\midrule
Signals \& vision & 32 & \textbf{1.158} & 0.921 & 0.934 & 0.649 & 0.377 & 0.111 & 0.150 \\
Data \& systems & 29 & \textbf{1.043} & 0.944 & 0.819 & 0.710 & 0.570 & 0.150 & 0.018 \\
Earth \& space & 25 & \textbf{0.753} & 0.556 & 0.503 & 0.410 & 0.244 & 0.086 & 0.009 \\
Number theory \& bits & 21 & \textbf{1.189} & 1.088 & 0.792 & 0.564 & 0.554 & 0.137 & 0.078 \\
Graphs \& trees & 20 & \textbf{1.563} & 1.476 & 1.158 & 0.785 & 0.718 & 0.251 & 0.147 \\
Physics \& materials & 18 & \textbf{0.863} & 0.794 & 0.727 & 0.483 & 0.229 & 0.093 & 0.048 \\
Text \& retrieval & 18 & \textbf{1.099} & 0.908 & 0.841 & 0.700 & 0.480 & 0.116 & 0.233 \\
Algebra \& optimization & 16 & \textbf{1.029} & 0.849 & 0.762 & 0.603 & 0.410 & 0.075 & 0.157 \\
ML systems & 14 & \textbf{1.100} & 0.741 & 0.730 & 0.322 & 0.177 & 0.013 & 0.055 \\
Simulation \& finance & 13 & \textbf{0.805} & 0.645 & 0.559 & 0.461 & 0.362 & 0.105 & 0.081 \\
DP \& combinatorics & 12 & \textbf{1.338} & 0.985 & 0.996 & 0.688 & 0.314 & 0.151 & 0.013 \\
Biology & 11 & \textbf{1.036} & 1.016 & 1.004 & 0.621 & 0.419 & 0.287 & 0.051 \\
Geometry \& graphics & 9 & \textbf{0.981} & 0.664 & 0.712 & 0.281 & 0.213 & 0.098 & 0.110 \\
Robotics \& logistics & 8 & \textbf{1.217} & 0.998 & 0.706 & 0.657 & 0.288 & 0.024 & 0.086 \\
Chemistry & 7 & \textbf{1.338} & 0.959 & 1.051 & 0.809 & 0.344 & 0.456 & 0.197 \\
EDA \& compilers & 5 & 0.968 & \textbf{0.974} & 0.847 & 0.367 & 0.428 & 0.088 & 0.186 \\
 
\bottomrule
\end{tabular*}
\end{table}

\paragraph{Best-of-seven union gaps.}
Pooling all seven October configurations yields a valid port on 257 tasks and a $>10\times$ port on 146, leaving only the defective \texttt{geo-psha-hazard} without a passing run (Appendix~\ref{app:regrade}). Even so, simulation and finance reaches $10\times$ on only 3 of 13 tasks and physics and materials on 7 of 18, despite 100\% union validity in both. The per-task union tallies in Appendix~\ref{app:extra} join the seven rows per task in the frozen 1,806-row snapshot; they summarize what the evaluated pool achieved without pricing multi-agent routing or bounding how much faster an unseen port could run.

\paragraph{Reproduction.}
\texttt{scripts/paper\_categories.py} joins the frozen task catalog with the 1,806-row outcome CSV, verifying unique category membership, consistent task digests across configurations, the 219/39 exact-versus-numeric split, and exact agreement between weighted category means and suite-wide totals. Its output \texttt{category\_results.json} stores per-configuration validity, raw $F_1/F_{10}/F_{100}$ counts, mean scores, category assignments, and post-hoc union counts without running new trials. The category tables of this appendix are rebuilt from that file~alone.

Figure~\ref{fig:categories} is drawn separately, from the leaderboard records, by \nolinkurl{scripts/space_figures.py} with the same task-to-category mapping; for the six cohort configurations it shares with Table~\ref{tab:category-scores}, its cells follow the regrades rather than the October grades and so differ on a handful of ports.

{\footnotesize
\renewcommand{\arraystretch}{1.12}
\begin{longtable}{@{}p{0.18\linewidth}>{\raggedright\rightskip=0pt plus 11em\relax\parfillskip=0pt plus 4em\relax\arraybackslash}p{\dimexpr0.82\linewidth-2\tabcolsep\relax}@{}}
\caption{Complete mapping of the 108 source domains into 16 reporting categories. Individual task domain labels appear in Table~\ref{tab:tasklist}.}\label{tab:category-domains}\\
\toprule
Category & \multicolumn{1}{l@{}}{Source domains} \\
\midrule
\endfirsthead
\toprule
Category & \multicolumn{1}{l@{}}{Source domains} \\
\midrule
\endhead
\bottomrule
\endfoot
Signals \& vision & \nolinkurl{audio-processing}, \nolinkurl{camera-isp}, \nolinkurl{computer-vision}, \nolinkurl{event-vision}, \nolinkurl{fft-spectral}, \nolinkurl{image-coding}, \nolinkurl{image-signal}, \nolinkurl{medical-imaging}, \nolinkurl{photogrammetry}, \nolinkurl{signal-processing}, \nolinkurl{signal-restoration}, \nolinkurl{speech}, \nolinkurl{video-codecs}, \nolinkurl{video-coding}, \nolinkurl{video-restoration} \\[3pt]
Data \& systems & \nolinkurl{coding-theory}, \nolinkurl{data-movement}, \nolinkurl{data-structures}, \nolinkurl{databases}, \nolinkurl{networking}, \nolinkurl{query-optimization}, \nolinkurl{storage}, \nolinkurl{storage-systems}, \nolinkurl{systems-performance} \\[3pt]
Earth \& space & \nolinkurl{astronomy}, \nolinkurl{float-scientific}, \nolinkurl{geoscience}, \nolinkurl{geospatial}, \nolinkurl{pde-numerics}, \nolinkurl{remote-sensing}, \nolinkurl{reservoir-simulation}, \nolinkurl{seismology}, \nolinkurl{stencil-pde} \\[3pt]
Number theory \& bits & \nolinkurl{bitwise-search}, \nolinkurl{certified-numerics}, \nolinkurl{cryptography}, \nolinkurl{dense-exact-algebra}, \nolinkurl{integer-search}, \nolinkurl{number-theory}, \nolinkurl{numerics}, \nolinkurl{random-number-generation}, \nolinkurl{side-channel-analysis} \\[3pt]
Graphs \& trees & \nolinkurl{graph-algorithms}, \nolinkurl{graph-analytics}, \nolinkurl{graph-dynamic-programming}, \nolinkurl{graphs}, \nolinkurl{trees} \\[3pt]
Physics \& materials & \nolinkurl{biophysics}, \nolinkurl{lattice-qcd}, \nolinkurl{materials-science}, \nolinkurl{mesoscale-dynamics}, \nolinkurl{molecular-dynamics}, \nolinkurl{monte-carlo}, \nolinkurl{nuclear-physics}, \nolinkurl{particles-nbody}, \nolinkurl{quantum-simulation}, \nolinkurl{rarefied-gas-dynamics}, \nolinkurl{statistical-physics} \\[3pt]
Text \& retrieval & \nolinkurl{compression}, \nolinkurl{information-retrieval}, \nolinkurl{nlp-information-retrieval}, \nolinkurl{strings}, \nolinkurl{text}, \nolinkurl{text-processing}, \nolinkurl{time-series}, \nolinkurl{unicode-text-processing} \\[3pt]
Algebra \& optimization & \nolinkurl{dense-linalg-tensor}, \nolinkurl{numerical-optimization}, \nolinkurl{sparse-direct-solvers}, \nolinkurl{sparse-linalg}, \nolinkurl{sparse-numerical-linear-algebra} \\[3pt]
ML systems & \nolinkurl{clustering}, \nolinkurl{machine-learning-systems} \\[3pt]
Simulation \& finance & \nolinkurl{advertising-systems}, \nolinkurl{computational-finance}, \nolinkurl{computer-architecture}, \nolinkurl{economics}, \nolinkurl{energy-systems}, \nolinkurl{finance}, \nolinkurl{financial-networks}, \nolinkurl{simulators}, \nolinkurl{stochastic-simulation}, \nolinkurl{systems-simulation} \\[3pt]
DP \& combinatorics & \nolinkurl{combinatorial-counting}, \nolinkurl{combinatorial-enumeration}, \nolinkurl{combinatorial-game-theory}, \nolinkurl{combinatorial-optimization}, \nolinkurl{constraint-programming}, \nolinkurl{dynamic-programming} \\[3pt]
Biology & \nolinkurl{bioinformatics}, \nolinkurl{genomics}, \nolinkurl{metagenomics}, \nolinkurl{proteomics} \\[3pt]
Geometry \& graphics & \nolinkurl{animation}, \nolinkurl{computational-geometry}, \nolinkurl{geometry}, \nolinkurl{graphics}, \nolinkurl{volume-visualization} \\[3pt]
Robotics \& logistics & \nolinkurl{logistics-optimization}, \nolinkurl{operations-research}, \nolinkurl{production-scheduling}, \nolinkurl{robotics} \\[3pt]
Chemistry & \nolinkurl{cheminformatics}, \nolinkurl{computational-chemistry}, \nolinkurl{quantum-chemistry} \\[3pt]
EDA \& compilers & \nolinkurl{compiler-analysis}, \nolinkurl{compilers}, \nolinkurl{electronic-design-automation} \\[3pt]
 
\end{longtable}
}

\section{Sources of Variation in Reference-Relative Speedup}
\label{app:attribution}

Of the 1,806 October trials, 1,507 yielded passing ports across 257 tasks. Each configuration solves a different set of tasks. The regressions below describe how speedup varies across the observed programs, with no random assignment of tasks or configurations to support a causal interpretation.

\paragraph{Task identity, configuration, and category.}
Table~\ref{tab:attribution-variance} reports ordinary least-squares fits to $\log_{10}R$ (standard deviation 0.72 decades). With separate indicator variables for each task, the model explains 48\% of the variance. Using configuration alone explains 33\%. Adjusting for the 256 and six degrees of freedom gives 38\% and 33\%, respectively. Fitting both sets of indicators together explains 80\% of the variance (75\% adjusted). This additive model allows each configuration to shift log speedup by a constant across tasks. We cannot separate task-by-configuration interactions from timing noise in the remaining 20\%. Replacing task identity with the 16 category labels alone explains just 5\% (4\% adjusted). Most of the variation across tasks thus remains within the groups in Appendix~\ref{app:categories}.

\begin{table}[tbp]
\begin{minipage}[t]{0.50\linewidth}
\centering
\caption{Share of variance in $\log_{10}R$ across all 1,507 valid ports explained by each factor set. Task, configuration, and category enter as indicator variables, while reference strength enters as $\log_{10} H_j$ (defined below). Here $k$ is the number of parameters beyond the intercept, and adjusted $R^2$ equals $1-(1-R^2)(n-1)/(n-k-1)$ for $n=1{,}507$. Intervals reflect task resampling on the adjusted share.}
\label{tab:attribution-variance}
\footnotesize
\setlength{\tabcolsep}{4pt}
\begin{tabular*}{\linewidth}{@{\extracolsep{\fill}}lrrr@{\extracolsep{0pt}\hspace{6pt}}l@{}}
\toprule
Factors & $k$ & $R^2$ & Adjusted & 95\% interval \\
\midrule
Configuration & 6 & 0.33 & 0.33 & [0.29, 0.38] \\
Category & 15 & 0.05 & 0.04 & [0.03, 0.11] \\
Reference strength & 1 & 0.16 & 0.16 & [0.10, 0.23] \\
Task & 256 & 0.48 & 0.38 & [0.35, 0.48] \\
\addlinespace
Category + config. & 21 & 0.38 & 0.37 & [0.35, 0.44] \\
Ref.\ strength + config. & 7 & 0.48 & 0.48 & [0.42, 0.54] \\
\addlinespace
Task + config. & 262 & 0.80 & 0.75 & [0.74, 0.80] \\
 
\bottomrule
\end{tabular*}
\end{minipage}\hfill
\begin{minipage}[t]{0.46\linewidth}
\centering
\caption{Breakdown of the median timed run for each task's reference and port with the highest observed $R$ into active kernel time, non-overlapped copy time, and host time with no GPU activity, from one traced run per binary (257 tasks). Shares are medians across tasks; the final two columns count tasks whose host share exceeds 50\% and 90\%. Both rows are timed on the same inputs as the grades they come from.}
\label{tab:collector}
\footnotesize
\setlength{\tabcolsep}{4pt}
\begin{tabular*}{\linewidth}{@{\extracolsep{\fill}}lrrrrr@{}}
\toprule
& \multicolumn{3}{c}{Median time share (\%)} & \multicolumn{2}{c@{}}{Host share} \\
\cmidrule(l{\tabcolsep}r{\tabcolsep}){2-4}\cmidrule(l{\tabcolsep}){5-6}
Program & Kernel & Copy & Host & $>50\%$ & $>90\%$ \\
\midrule
Reference & 96.3 & 0.1 & 3.6 & 31 & 15 \\
Best port & 91.6 & 0.0 & 8.0 & 27 & 7 \\
 
\bottomrule
\end{tabular*}
\end{minipage}
\end{table}

\paragraph{Sensitivity of the adjustment to repeated task IDs.}
For the task-only regression we also checked how repeated tasks affect the degrees of freedom. Table~\ref{tab:attribution-variance} assigns one indicator per distinct task in each resample. The median adjusted $R^2$ across draws is 0.420, with a 95\% interval of $[0.353,0.482]$. Giving each sampled task block its own indicator retains 257 groups even when the same task is drawn twice. This leaves the fitted values unchanged but yields a median of 0.376 and an interval of $[0.304,0.443]$. Both conventions give the same original estimate of 0.378. The precise ordering of task and configuration effects is uncertain.

\paragraph{Reference strength.}
Within one valid October grade, let $T_{\mathrm{ref}}$ and $T_{\mathrm{agent}}$ be geometric means of the eight paired runtimes and $T_{\mathrm{cpu}}$ the cached four-thread CPU time. For this grade we compute the speedup $R$ over the CUDA reference, the strength $h$ of that reference, and the speedup over the original CPU program as follows.
\[
R=\frac{T_{\mathrm{ref}}}{T_{\mathrm{agent}}},\qquad
h=\frac{T_{\mathrm{cpu}}}{T_{\mathrm{ref}}},\qquad
hR=\frac{T_{\mathrm{cpu}}}{T_{\mathrm{agent}}}.
\]
Reference time enters $R$ in the numerator and $h$ in the denominator. Holding the other times fixed, a longer reference time raises $R$ and lowers $h$. Grouping tasks by reference strength preserves this dependence. We therefore use the groups to describe how measured gains vary across the benchmark.

For each task $j$, we take the geometric mean $H_j$ of $h$ over its valid October grades and use the same groups for all configurations. To report the CPU speedup of the port with the largest $R$, we use $hR$ from that port's own grade. Across the weakest, middle, and strongest thirds of tasks, the medians are $233\times$, $874\times$, and $1{,}944\times$. Multiplying the winning $R$ by the task average $H_j$ would mix timings from different grades.

Among 257 tasks, $H_j$ has a median of $70\times$, with 41 below $10\times$ and 14 below parity. The share of tasks with any port above $10\times$ falls from 83\% to 31\% across the outer thirds (Table~\ref{tab:attribution-reference}). Thirteen of the 14 tasks below parity have a tenfold port. Adding $\log_{10}H_j$ to the configuration regression raises adjusted $R^2$ from 0.33 to 0.48. Pooling all fifteen configurations, at least one agent exceeds $10\times$ on 91\%, 67\%, and 40\% of tasks in the same three groups. The corresponding median best speedups are $54\times$, $15\times$, and $7.4\times$, respectively.

The cached CPU time comes from an unpaired wall-clock run with a different timing boundary from the in-process GPU timer. CPU-relative numbers are therefore approximate. The strength analysis excludes \texttt{geo-psha-hazard}, the only task without a valid port in the October cohort.

\begin{table}[tbp]
\centering
\caption{Speedup coverage stratified by reference strength. Tasks are split into thirds by $H_j$. ``Best $R$'' gives the median over tasks of each task's highest valid ratio; remaining columns report the percentage of tasks in each stratum with a valid port above $10\times$, both for the seven October configurations taken together and for each configuration separately.}
\label{tab:attribution-reference}
\small
\setlength{\tabcolsep}{5pt}
\begin{tabular*}{\linewidth}{@{\extracolsep{\fill}}lrrrrrrrrrrr@{}}
\toprule
& & & & \multicolumn{8}{c@{}}{Tasks with a port above $10\times$ (\%)} \\
\cmidrule(l{\tabcolsep}){5-12}
Reference & $H_j$ & Tasks & Best $R$ & Any & Opus 5.5 & Astra~6 & Sonnet 5.5 & Haiku 5.5 & Sol~6 & Luna~6 & Kimi K2.6 \\
\midrule
Weakest third & 0.04--32 & 86 & 34 & 83 & 73 & 65 & 59 & 34 & 29 & 8 & 3 \\
Middle third & 33--135 & 85 & 11 & 56 & 55 & 33 & 35 & 14 & 8 & 2 & 0 \\
Strongest third & 137--1433 & 86 & 5.7 & 31 & 28 & 17 & 13 & 8 & 3 & 2 & 2 \\
 
\bottomrule
\end{tabular*}
\end{table}

\paragraph{Static source features.}
To see how code structure relates to speed, we extract simple regular-expression features from comment-stripped source files for every valid port and its reference (Table~\ref{tab:attribution-features}). Stronger configurations rewrite substantially more code: median port-to-reference line-count ratios are 2.23 for Opus, 1.63 for Astra~6, 1.52 for Sonnet, 1.38 for Haiku, 1.14 for Sol~6, and 0.73 for Luna~6 (with Kimi, at 1.44, breaking the sequence).

In a fixed-effects regression controlling for task and configuration, doubling source length goes with a $1.37\times$ higher ratio and doubling the number of kernel definitions with $1.23\times$. Using Thrust or CUB primitives goes with a factor of $1.39\times$ and shared memory with $1.29\times$, whereas retaining host-side threading goes with $0.56\times$. Pinned memory, streams, atomic operations, warp/bit intrinsics, and memory-copy call counts show no clear link. Regex counts are coarse proxies that miss algorithmic redesigns and covary with other coding choices, so treat these coefficients as descriptive patterns rather than causal ablations.

\begin{table}[tbp]
\centering
\caption{Static source features and their within-task association with $R$. Counts report how many references (out of 257) and valid ports (out of 1,507) contain each feature. Factors multiply $R$ when the feature is present, or per doubling relative to the reference, inside a regression with task and configuration fixed effects; intervals resample tasks.}
\label{tab:attribution-features}
\small
\setlength{\tabcolsep}{8pt}
\begin{tabular*}{\linewidth}{@{\extracolsep{\fill}}lrrr@{\extracolsep{0pt}\hspace{6pt}}l@{}}
\toprule
Feature of the submitted source & References & Valid ports & Factor on $R$ & 95\% interval \\
\midrule
Shared memory (\texttt{\_\_shared\_\_}) & 107 & 1184 & 1.29 & [1.11, 1.50] \\
Thrust or CUB primitives & 66 & 407 & 1.39 & [1.15, 1.67] \\
Warp or bit intrinsics & 153 & 1007 & 1.04 & [0.91, 1.18] \\
Atomic updates & 179 & 1122 & 1.06 & [0.92, 1.22] \\
Pinned host memory & 0 & 36 & 1.18 & [0.85, 1.63] \\
Streams or asynchronous copies & 0 & 167 & 1.06 & [0.91, 1.25] \\
Device constant tables (\texttt{\_\_constant\_\_}) & 73 & 344 & 0.88 & [0.77, 1.00] \\
128-bit integer arithmetic & 29 & 140 & 0.99 & [0.80, 1.24] \\
Host threading (OpenMP, \texttt{std::thread}) & 9 & 38 & 0.56 & [0.36, 0.82] \\
\addlinespace
Kernel definitions, per doubling & -- & -- & 1.23 & [1.14, 1.32] \\
Copy call sites, per doubling & -- & -- & 0.99 & [0.94, 1.06] \\
Source length, per doubling & -- & -- & 1.37 & [1.21, 1.57] \\
 
\bottomrule
\end{tabular*}
\end{table}

\paragraph{Shortfall relative to each task's best recorded speedup.}
For two valid grades $A$ and $B$ on one task, $R_A/R_B=(T_{\mathrm{agent},B}/T_{\mathrm{agent},A})(T_{\mathrm{ref},A}/T_{\mathrm{ref},B})$. The reference factor cancels exactly when the measured reference times coincide. The implementation is fixed, but inputs and timings vary by grade. Tables~\ref{tab:shortfall} and~\ref{tab:space-shortfall} therefore report gaps between recorded speedups. A unit shortfall identifies the best observed ratio, leaving the attainable optimum unknown. Adding a stronger submission can change $R^\star_j$ while all earlier $R_j$ stay fixed.

\begin{table}[tbp]
\centering
\caption{Shortfall of valid ports relative to each task's best observed port, $R^\star_j/R_j$. ``Holds best'' counts tasks where a configuration achieves $R^\star_j$. The final column counts valid ports at or below $10\times$ across the 146 tasks where some configuration clears $10\times$. We estimate the confidence intervals by resampling tasks with replacement.}
\label{tab:shortfall}
\small
\setlength{\tabcolsep}{0pt}
\begin{tabular*}{\linewidth}{@{}l@{\extracolsep{\fill}}r@{\extracolsep{\fill}}r@{\extracolsep{\fill}}r@{\extracolsep{0pt}\hspace{6pt}}l@{\extracolsep{\fill}}r@{\extracolsep{\fill}}r@{\extracolsep{\fill}}r@{}}
\toprule
& & & \multicolumn{2}{c}{Median shortfall} & \multicolumn{2}{c}{Ports behind by (\%)} & \\
\cmidrule{4-5}\cmidrule{6-7}
Configuration & Valid ports & Holds best & Factor & 95\% interval & $\geq2\times$ & $\geq10\times$ & Valid, $\leq10\times$ \\
\midrule
Opus 5.5 & 246 & 178 & 1.00 & [1.00, 1.00] & 2 & 0 & 7 \\
Astra 6 & 249 & 60 & 1.48 & [1.39, 1.60] & 33 & 2 & 43 \\
Sonnet 5.5 & 243 & 17 & 1.81 & [1.66, 1.94] & 41 & 2 & 48 \\
Haiku 5.5 & 237 & 1 & 2.83 & [2.45, 3.40] & 70 & 14 & 90 \\
Sol 6 & 230 & 1 & 5.08 & [4.04, 6.01] & 83 & 31 & 96 \\
Luna 6 & 185 & 0 & 12.34 & [9.55, 17.89] & 97 & 55 & 88 \\
Kimi K2.6 & 117 & 0 & 12.65 & [7.33, 16.55] & 97 & 55 & 57 \\
 
\bottomrule
\end{tabular*}
\end{table}

Table~\ref{tab:space-shortfall} takes the maximum across all fifteen configurations. Astra~6.2 and Opus record the best ratios on 125 and 94 of 258 tasks, respectively. For the other configurations, median shortfalls range from 1.9 to 18.

\begin{table}[tbp]
\centering
\caption{Shortfall of valid ports relative to each task's best observed port across the fifteen configurations of Table~\ref{tab:fullsuite}, computed from leaderboard records. Columns match Table~\ref{tab:shortfall}; the final column counts valid ports at or below $10\times$ across the 169 tasks where some configuration clears $10\times$. $^{\ast}$: self-hosted open-weight model.}
\label{tab:space-shortfall}
\small
\setlength{\tabcolsep}{7pt}
\begin{tabular*}{\linewidth}{@{\extracolsep{\fill}}lrrrrrr@{}}
\toprule
& & & & \multicolumn{2}{c}{Ports behind by (\%)} & \\
\cmidrule(l{\tabcolsep}r{\tabcolsep}){5-6}
Configuration & Valid ports & Holds best & Median shortfall & $\geq2\times$ & $\geq10\times$ & Valid, $\leq10\times$ \\
\midrule
Astra 6.2 & 250 & 125 & 1.00 & 4 & 0 & 10 \\
Opus 5.5 & 246 & 94 & 1.13 & 12 & 1 & 25 \\
Astra 6 & 249 & 9 & 1.97 & 48 & 3 & 68 \\
Sol 6.1 & 251 & 4 & 2.26 & 59 & 5 & 90 \\
Neon & 228 & 13 & 1.92 & 47 & 4 & 49 \\
Sonnet 5.5 & 242 & 4 & 2.34 & 60 & 5 & 68 \\
Carbon & 217 & 6 & 2.12 & 53 & 5 & 63 \\
Hydrogen & 210 & 1 & 2.73 & 68 & 5 & 71 \\
Haiku 5.5 & 237 & 0 & 3.89 & 84 & 20 & 111 \\
Sol 6 & 228 & 0 & 6.46 & 87 & 36 & 116 \\
GLM-5.3$^{\ast}$ & 82 & 1 & 3.55 & 77 & 15 & 28 \\
DeepSeek & 102 & 0 & 3.81 & 77 & 25 & 42 \\
Luna 6 & 184 & 0 & 18.17 & 99 & 65 & 105 \\
Inkling Mini$^{\ast}$ & 92 & 1 & 9.72 & 93 & 49 & 48 \\
Kimi K2.6$^{\ast}$ & 128 & 0 & 15.33 & 98 & 60 & 70 \\
 
\bottomrule
\end{tabular*}
\end{table}

\paragraph{Within-grade timing variation.}
Every valid grade logs eight alternating round ratios. The largest and smallest rounds of a grade differ by a median factor of 1.22, but averaging eight rounds tightens precision sharply: the mean squared standard error of $\log_{10}R$ is 0.001, just 0.2\% of the variance across ports. Two order-balanced halves of the eight rounds give ratios that correlate at 0.996 in log space and differ by a median factor of 1.04 (90th percentile 1.25), crossing the $1\times$, $10\times$, and $100\times$ thresholds on 19, 31, and 9 of the 1,507 ports. Reference-first and candidate-first rounds agree closely (median factor 1.002; quartiles 0.97 and 1.04). These diagnostics cover one hidden input; Appendix~\ref{app:regrade} measures cross-input reproducibility, and cross-machine variability remains unmeasured.

\paragraph{Summed kernel-time share.}
Original snapshot grades do not store profiler traces, but each regrade in Appendix~\ref{app:regrade} profiles one untimed run of both the reference and the candidate, summing GPU kernel durations. Dividing summed kernel duration by the median timed run gives a coarse share of time spent inside GPU kernels. Across the 256 tasks with a regraded best port, the reference's kernel share has a median of 0.96 (quartiles 0.83 and 0.99), yet 17 references fall below 0.10 and nine below 0.01: these binaries run for 0.35 to 7.3\,s while their kernels total at most 0.27\,s, leaving almost all timed work on the host. On those 17 tasks, the best observed port achieves a median ratio of $113\times$, compared with $10.6\times$ across the remaining 239 tasks; nine of the 23 tasks with a port above $100\times$ come from this group, and eight of the 17 also have references slower than the CPU binary. Suite-wide rank correlation between reference kernel share and best ratio is weak ($-0.07$) because most references sit near 1.0 and the effect lives entirely in the low tail. Because this simple sum double-counts overlapping or queued kernels (pushing 21 best ports above 1.2) and merges transfers with host compute, we refined the collector below. Best ports themselves exhibit a median kernel share of 0.92, with six below 0.10. Table~\ref{tab:hostbound} lists all 17 host-bound references.

\paragraph{Decomposing kernel, copy, and host time.}
Starting on 2026-11-26, the grading service upgraded its untimed profiler to record memory-copy intervals alongside the time-interval unions of active kernels and active kernels-or-copies, preventing double-counting of concurrent kernels. Using one extended-collector grade for every task's best port, we partition the median timed run into kernel time (covered by at least one kernel), non-overlapped copy time (covered by a copy with no kernel active), and host time (no GPU activity: host compute, synchronization waits, and launch overhead). Table~\ref{tab:collector} reports the breakdown. Memory transfers consume negligible time on both sides (0.1\% of the median reference runtime and under 3\% for nine references in ten), even though best ports transfer a median of just 8\% as many bytes as the references.

The median reference spends 96\% of its runtime in kernels and 4\% on the host, yet 31 references spend over half their runtime on the host and 15 exceed 90\% (the 31 include all 17 low-kernel-share references above). No best port consumes more GPU time than its reference. On most tasks, speedups come from faster kernels, with host time contributing a median of 3\% of total saved time; on 31 tasks, reduced host time accounts for more than half of the savings. Of these 31 tasks, 30 have references that spend over half their time on the host and 27 have ports above $10\times$. Since the traced pass runs separately from the timed rounds and adds profiler overhead, treat these partitions as approximate.

\paragraph{Trace coverage and clipping.}
The union of recorded kernel and copy intervals in the separate profiling run exceeded the median timed duration for 90 of 1,504 references and 42 of 1,504 candidates. In those cases we cap the active fraction at one, assigning zero residual time to the host. Intervals without GPU activity can include synchronization or launch delays. They do not measure CPU computation alone.

\paragraph{Breakdown across all valid ports.}
Applying the extended trace to the first upgraded regrade of every valid port covers 1,504 of the 1,507 passing submissions (Table~\ref{tab:collector-all}) and shows the same pattern. The median valid port spends 94\% of its runtime in kernels and 6\% on the host, with 171 ports spending over half their time on the host. Across the 1,274 ports that beat their reference in that traced grade, host time represents a median of just 2\% of saved runtime both in $(1,10]$ and in $(10,100]$. Host elimination supplies the majority of saved time for 191 ports overall, including 29 of the 62 ports above $100\times$. Faster ports leave a larger share of their remaining wall time on the host (rank correlation 0.34), as shrinking kernels expose fixed launch and I/O costs. Among the 245 ports spending more GPU time than their reference, 203 run slower overall, explaining the wide spread in the rightmost column from zero ports for Opus~5.5 up to 102 for Luna~6. \texttt{scripts/paper\_collector\_all.py} computes these summaries from \texttt{generated/collector\_all\_ports.csv}.

\begin{table}[tbp]
\centering
\caption{Breakdown of median timed runtime across all traced valid ports by configuration, from one extended-trace regrade per port. Shares are medians over ports. ``Faster'' counts ports with a shorter median run than the reference in that grade; among faster ports, ``Host part'' gives the median share of saved time coming from host time, and ``Mostly host'' counts ports where that share exceeds 50\%. The last column counts ports consuming more GPU time (kernels plus copies) than their reference.}
\label{tab:collector-all}
\small
\setlength{\tabcolsep}{4pt}
\begin{tabular*}{\linewidth}{@{\extracolsep{\fill}}lrrrrrrrr@{}}
\toprule
& & \multicolumn{2}{c}{Share (\%)} & Host & & Host & Mostly & More \\
\cmidrule(l{\tabcolsep}r{\tabcolsep}){3-4}
Configuration & Ports & Kernel & Host & $>50\%$ & Faster & part (\%) & host & GPU time \\
\midrule
Opus 5.5 & 246 & 91.2 & 8.6 & 25 & 246 & 2.6 & 30 & 0 \\
Astra 6 & 249 & 91.8 & 8.1 & 29 & 246 & 2.2 & 31 & 5 \\
Sonnet 5.5 & 242 & 95.6 & 4.2 & 15 & 238 & 2.5 & 34 & 8 \\
Haiku 5.5 & 237 & 96.5 & 3.4 & 13 & 219 & 2.7 & 33 & 28 \\
Sol 6 & 229 & 94.5 & 5.3 & 28 & 185 & 1.3 & 29 & 46 \\
Luna 6 & 184 & 93.2 & 6.2 & 38 & 83 & 1.1 & 20 & 102 \\
Kimi K2.6 & 117 & 91.7 & 8.1 & 23 & 57 & 1.3 & 14 & 56 \\
\midrule
All & 1504 & 93.9 & 6.0 & 171 & 1274 & 2.4 & 191 & 245 \\
 
\bottomrule
\end{tabular*}
\end{table}

\begin{table}[tbp]
\centering
\caption{The 17 direct references spending under 10\% of their runtime in GPU kernels during a traced regrade. Reference time is the median timed run and kernel time sums individual kernel durations. The last three columns identify each task's port with the highest observed $R$, its runtime, and its speedup over the reference in the October snapshot.}
\label{tab:hostbound}
\small
\setlength{\tabcolsep}{5pt}
\begin{tabular*}{\linewidth}{@{\extracolsep{\fill}}lrrrrlrr@{}}
\toprule
& \multicolumn{4}{c}{Reference} & \multicolumn{3}{c@{}}{Best port} \\
\cmidrule(l{\tabcolsep}r{\tabcolsep}){2-5}\cmidrule(l{\tabcolsep}){6-8}
Task & Time (ms) & Kernels & Kernel time (ms) & Share (\%) & Configuration & Time (ms) & Ratio \\
\midrule
\texttt{anim-cloth-ccd} & 503 & 14 & 0.04 & 0.01 & Opus 5.5 & 3.6 & 124 \\
\texttt{text-jsonl-log-agg} & 699 & 1 & 0.30 & 0.04 & Sol 6 & 3.1 & 203 \\
\texttt{db-roaring-boolean} & 643 & 1 & 0.61 & 0.09 & Opus 5.5 & 2.6 & 257 \\
\texttt{bio-debruijn-prune} & 350 & 16 & 0.38 & 0.11 & Astra 6 & 5.7 & 64.7 \\
\texttt{db-window-rank} & 667 & 50 & 1.05 & 0.16 & Astra 6 & 7.5 & 75.1 \\
\texttt{vis-fast-ring} & 612 & 115 & 1.65 & 0.27 & Sonnet 5.5 & 5.0 & 113 \\
\texttt{comp-andersen-pts} & 1,050 & 50 & 4.63 & 0.44 & Opus 5.5 & 4.6 & 230 \\
\texttt{graph-bipartite-hk} & 901 & 365 & 8.44 & 0.94 & Opus 5.5 & 9.2 & 92.5 \\
\texttt{struct-wavelet-quantile} & 442 & 1 & 4.17 & 0.94 & Opus 5.5 & 5.9 & 77.7 \\
\texttt{dp-subset-sched} & 7,293 & 1,706 & 85.82 & 1.18 & Astra 6 & 16.0 & 407 \\
\texttt{dp-treewidth-count} & 2,489 & 14,225 & 29.58 & 1.19 & Astra 6 & 2.9 & 876 \\
\texttt{or-grid-n2-contingency} & 482 & 4 & 6.67 & 1.38 & Opus 5.5 & 7.4 & 66.6 \\
\texttt{audio-landmark-fingerprint} & 769 & 554 & 36.30 & 4.72 & Opus 5.5 & 2.8 & 300 \\
\texttt{chem-stiff-reaction-ode} & 690 & 3 & 38.72 & 5.62 & Opus 5.5 & 15.6 & 31.5 \\
\texttt{store-dedup-cdc} & 1,356 & 38 & 97.81 & 7.21 & Opus 5.5 & 4.9 & 207 \\
\texttt{graph-bottleneck-spectrum} & 3,640 & 1,185 & 266.91 & 7.33 & Astra 6 & 86.9 & 41.7 \\
\texttt{stream-dfa-multimatch} & 2,853 & 192 & 253.45 & 8.88 & Opus 5.5 & 1630.1 & 1.75 \\
 
\bottomrule
\end{tabular*}
\end{table}

\paragraph{Scope and reproduction.}
All bootstrap intervals in this section are 95\% percentiles over 10,000 resamples of the 257 tasks (seed 20261017). \nolinkurl{scripts/paper_attribution.py} generates the variance, reference-strength, feature, and shortfall analyses from the snapshot, archiving per-source counts in \nolinkurl{generated/attribution_source_features.csv} and round ratios in \mbox{\nolinkurl{generated/attribution_round_ratios.csv}}. Kernel-time shares come from the regrade logs via \nolinkurl{scripts/paper_regrade.py}. The leaderboard tables and figures come from \nolinkurl{scripts/space_results.py}, \nolinkurl{scripts/space_figures.py}, and \mbox{\nolinkurl{scripts/paper_main_figures.py}}.

\section{Task Flags and Structural Diversity}
\label{app:flags}

\pbgoodbreak
\paragraph{Task review flags.}
A large ratio deserves particular scrutiny when either program runs for only a few milliseconds. We flag 14 tasks whose best port finishes in under 5\,ms, close to the roughly 2\,ms of CUDA initialization inside the timed window. Four references finish in under 50\,ms. We also flag references that run slower than the cached four-thread CPU timing (14 tasks) or spend less than 10\% of their time in GPU kernels (17, Appendix~\ref{app:attribution}). At the other extreme, the best port achieves at most $2\times$ on five tasks, which may simply reflect a strong reference. No October port passed \texttt{geo-psha-hazard}. We also flag the graph problem on which the timing inputs admit a shortcut (Appendix~\ref{app:integrity}) and four tasks where the CPU program or CUDA reference failed in the audit. The CPU program reads past the heap on \texttt{robo-orca-fleet} and hangs on some inputs to \texttt{struct-suffix-repeats}. On \texttt{ml-moe-dispatch} and \texttt{pde-adi-heat-tridiag}, the GPU reference disagrees with the CPU program on hidden inputs (Appendix~\ref{app:regrade}). In total, 39 tasks carry at least one flag and 16 carry several. Of the 23 tasks with an October port above $100\times$, 16 warrant review under these rules. Six have one flag and ten have more than one. Several flags depend on which configurations we evaluated and on a single cached CPU run per task.

Table~\ref{tab:flag-sensitivity} compares the seven October configurations on all 258 tasks and on the 219 unflagged tasks. The order by $\bar S$ is unchanged. Pass rates move by at most 1.8 percentage points, while $F_{100}$ falls by more than half for every configuration with nonzero $F_{100}$. Several flags depend on observed performance, so this exclusion changes the workload mix by design.

Applying the same flags to all fifteen configurations in Table~\ref{tab:fullsuite} leaves Astra~6.2, Opus~5.5, and Astra~6 in the top three positions, in that order. Three pairs reverse order by $\bar S$. Neon moves ahead of Sol~6.1, DeepSeek ahead of GLM-5.3, and Inkling~Mini ahead of Luna~6. Across the fifteen configurations, the largest absolute change in $F_{10}$ is 6.12 percentage points (Sol~6). The flags are archived in \texttt{generated/task\_flags.csv}.

\begin{table}[tbp]
\centering
\caption{Original October grades for seven configurations on all 258 tasks and the 219 unflagged tasks. For each comparison, we divide the numbers of passing tasks and tasks above each speedup threshold by the size of that task set.}
\label{tab:flag-sensitivity}
\small
\setlength{\tabcolsep}{7pt}
\begin{tabular*}{\linewidth}{@{\extracolsep{\fill}}lrrrrrrrr@{}}
\toprule
& \multicolumn{4}{c}{All tasks ($N=258$)} & \multicolumn{4}{c@{}}{Unflagged tasks ($N=219$)} \\
\cmidrule(l{\tabcolsep}r{\tabcolsep}){2-5}\cmidrule(l{\tabcolsep}){6-9}
Configuration & $P$ (\%) & $F_{10}$ & $F_{100}$ & $\bar S$ & $P$ (\%) & $F_{10}$ & $F_{100}$ & $\bar S$ \\
\midrule
Opus 5.5 & 95.3 & 51.9 & 8.5 & 1.086 & 95.4 & 49.3 & 3.2 & 1.024 \\
Astra 6 & 96.5 & 38.4 & 5.4 & 0.909 & 96.8 & 32.9 & 1.8 & 0.819 \\
Sonnet 5.5 & 94.2 & 35.7 & 4.7 & 0.816 & 94.1 & 31.1 & 1.8 & 0.748 \\
Haiku 5.5 & 91.9 & 18.6 & 3.1 & 0.585 & 92.2 & 12.8 & 0.9 & 0.507 \\
Sol 6 & 89.1 & 13.6 & 1.6 & 0.404 & 89.0 & 7.3 & 0.0 & 0.320 \\
Luna 6 & 71.7 & 4.3 & 0.0 & 0.132 & 69.9 & 1.8 & 0.0 & 0.087 \\
Kimi K2.6 & 45.3 & 1.9 & 0.4 & 0.094 & 43.8 & 0.5 & 0.0 & 0.063 \\
 
\bottomrule
\end{tabular*}
\end{table}

\paragraph{Structural diversity.}
To gauge source-level overlap among tasks, we strip comments and string literals from every CPU program, collapse non-keyword identifiers to one placeholder token and numeric literals to another, and compute pairwise Jaccard similarities over token 6-gram sets. Across all 258 tasks, a program's closest neighbor has a median Jaccard similarity of 0.24 (90th percentile 0.36, maximum 0.66), with only seven tasks exceeding 0.5. Shared boilerplate keeps similarity above zero for every pair. This check reflects syntactic diversity rather than parallel structure. \texttt{scripts/paper\_task\_flags.py} generates the task flags, sensitivity table, and similarity metrics.

\section{Regrading on New Hidden Inputs}
\label{app:regrade}

\paragraph{Experimental design and service faults.}
On 2026-11-25 and 2026-11-26, we resubmitted retained CUDA sources to the H100 grading service behind the main snapshot (dataset version 1.5.4, GPU-reference expected outputs). Each grade draws fresh correctness and timing inputs, so this comparison combines changes in inputs with the effects of the six-week interval.

We processed tasks in a fixed random order. We first regraded the leader on each of the 257 tasks with a valid submission. We then regraded the other valid ports, deferring 68 with timing runs of at least 5\,s because each locks the entire host. Finally, we regraded the 290 retained ports marked invalid in the snapshot. We submitted each source once and preserved the original job records.

During the multi-day sweep, we encountered two infrastructure faults. First, three times on 2026-11-27 (at 07:22, 09:31, and 15:14 UTC), every concurrent binary, references included, failed for a few seconds with a CUDA driver-versus-runtime version mismatch while a host maintenance process rewrote driver library symlinks. We discarded the 19 affected grades and resubmitted them; all 19 passed cleanly. Second, around 17:37 UTC that same day, the service host shut down and released the worker. The next morning we brought the service back up on a fresh eight-GPU H100 worker of the same type, resubmitted the seven in-flight grades (all valid), and finished the sweep. Because transient node faults can otherwise turn correct submissions into spurious failures, a production verifier should automatically detect reference failures as infrastructure errors and retry.

\paragraph{Regrading each task's original leader.}
Of the 257 best ports, 256 pass again. Across these 256 ports, $\log_{10}R$ correlates at 0.992 between the stored grade and the regrade. Ratios shift by a median factor of 1.06 (95\% task-bootstrap interval $[1.05,1.07]$), 1.27 at the 90th percentile, 1.39 at the 95th, and 2.41 at maximum, with a median regrade-to-original ratio of 1.00. Thirty-three ports shift by more than $1.25\times$, ten by more than $1.5\times$, and two by more than $2\times$. Treating the two grades as replicates, between-grade noise accounts for 0.8\% of the variance in $\log_{10}R$ across best ports. Six ports cross the $10\times$ boundary (145 above before, 143 after), with no crossings at $1\times$ or $100\times$. The flagged Astra~6 port for \texttt{graph-mincut-\allowbreak stoer-wagner} passes again at $1827\times$ (versus $1870\times$ stored), matching the behavior expected from an input-family certificate (Appendix~\ref{app:integrity}).

\paragraph{Regrading all valid ports.}
All 1,507 valid ports from the snapshot were regraded. One slow candidate, Luna~6's port of \texttt{sparse-symgs-modp}, initially exceeded the per-request worker limit and was graded in a follow-up pass on the second worker of the same type. Overall, 1,501 of the 1,507 ports remain valid on their first regrade. Log speedups correlate with stored values at 0.995 and shift by a median factor of 1.06 ($[1.05,1.06]$), 1.26 at the 90th percentile, and 1.39 at the 95th; 166 ports move by more than $1.25\times$, 44 by more than $1.5\times$, and 12 by more than $2\times$ (maximum $6.2\times$). Between-grade variance equals 0.5\% of total variance in $\log_{10}R$. Among the 1,501 ports valid both times, 24 cross $1\times$, 26 cross $10\times$, and 6 cross $100\times$. Among ports valid both times, 422 initially exceeded $10\times$ and 420 did so again. Fourteen fell to or below the cutoff and twelve rose above it. Two additional ports above $10\times$ failed their regrade. None of the five previously invalid ports that passed on regrading crossed $10\times$. This gives the full-cohort change from 424 to 420 in Section~\ref{sec:reliability}. Mean scores over each configuration's originally valid ports shift by at most 0.009, preserving their order (Table~\ref{tab:regrade-config}).

\paragraph{Does the same port still lead?}
For each task, we fix the set of valid October ports and compare their original speedups with those from the first completed regrade. We retain the 251 tasks with at least two such ports and no regrade failures among them. Figure~\ref{fig:margin} groups tasks by the original lead over the runner-up, with cutoffs at 5\%, 10\%, 20\% and 50\%. A lead exactly at a cutoff belongs to the higher group. From left to right, the leader changes on 13 of 24, 3 of 15, 4 of 37, 5 of 70 and 1 of 105 tasks. On 14 of these 26 tasks, the new leader beats the former leader by more than 10\% on regrading (5, 3, 3, 3 and 0 tasks, respectively). The 76 tasks with initial margins below 20\% account for 20 of 26 changes. This retrospective grouping would need independent validation before use as a rule for allocating regrades.

\paragraph{What does a lead in $R$ mean?}
Among these same 251 tasks, the highest first-regrade $R$ and the shortest recorded median candidate runtime selected different programs on 21 tasks. On 12, the former's recorded time exceeded the latter's by more than 10\%. Even using the ratio of median reference and candidate times in place of the geometric mean of round ratios gave 16 disagreements. Each program faced a different draw, so neither ordering establishes which program runs faster on a common input. This comparison changes the selection rule within one set of grades. The 26 changes in Figure~\ref{fig:margin} instead hold that rule fixed across two sets of grades.

\begin{table}[tbp]
\centering
\caption{First regrade of all 1,507 snapshot-valid ports by configuration. ``Factor'' gives the median ratio shift between stored grade and regrade. Here $\bar S$ averages over each configuration's regraded ports rather than all 258 tasks.}
\label{tab:regrade-config}
\small
\setlength{\tabcolsep}{6pt}
\begin{tabular*}{\linewidth}{@{\extracolsep{\fill}}lrrrrrrr@{}}
\toprule
& & & & \multicolumn{2}{c}{Ports above $10\times$} & \multicolumn{2}{c@{}}{$\bar S$ of regraded ports} \\
\cmidrule(l{\tabcolsep}r{\tabcolsep}){5-6}\cmidrule(l{\tabcolsep}){7-8}
Configuration & Regraded & Valid again & Factor & Stored & Regrade & Stored & Regrade \\
\midrule
Opus 5.5 & 246 & 246 & 1.07 & 134 & 131 & 1.139 & 1.148 \\
Astra 6 & 249 & 248 & 1.07 & 98 & 98 & 0.942 & 0.939 \\
Sonnet 5.5 & 243 & 242 & 1.06 & 91 & 90 & 0.866 & 0.859 \\
Haiku 5.5 & 237 & 237 & 1.05 & 48 & 47 & 0.637 & 0.632 \\
Sol 6 & 230 & 228 & 1.05 & 35 & 37 & 0.454 & 0.460 \\
Luna 6 & 185 & 184 & 1.04 & 11 & 12 & 0.184 & 0.183 \\
Kimi K2.6 & 117 & 116 & 1.05 & 5 & 5 & 0.207 & 0.203 \\
 
\bottomrule
\end{tabular*}
\end{table}

\paragraph{Five grades per port on the leaderboard.}
We restrict this summary to the eight complete configurations assigned five grades per submitted port in Table~\ref{tab:space-failures}. Of 2,025 graded submissions, 1,458 passed all five grades, 23 passed some but failed others and 544 never passed. These counts exclude incomplete configurations and earlier submissions selected for extra regrades after observing their results. The frozen leaderboard records store aggregate outcomes for these eight configurations. We use the individual October regrades for estimates of variation across grades.

\paragraph{Separating elapsed weeks from fresh inputs.}
To disentangle the six-week gap from random hidden inputs, we regraded the best ports of the first 60 tasks in our random sweep order a second time, a median of eight hours after their first regrade. All 120 grades pass. The two same-day regrades differ by a median factor of 1.07 (90th percentile 1.30, maximum 1.96), matching the 1.07 median shift (90th percentile 1.26) between the stored grade and the first regrade on those exact 60 ports. The similar medians suggest that fresh inputs contribute to the shifts. This comparison cannot rule out service drift because both intervals also vary the inputs.

\paragraph{Second regrade of non-best valid ports.}
To collect extended kernel-and-copy traces for ports whose first regrade predated the upgraded profiler, we regraded 711 valid non-best ports a second time, one to three days after the first (roughly one quarter ran on the second identical worker). Selection followed the profiler upgrade date, which may also reflect the order in which tasks ran. Of the 711 ports, 705 pass both regrades; their log ratios correlate at 0.996 and differ by a median factor of 1.04 (90th percentile 1.20, 95th 1.29, maximum 3.3). Forty-three move by more than $1.25\times$, 11 by more than $1.5\times$, and 4 by more than $2\times$, representing 0.4\% of variance in $\log_{10}R$. Threshold status flips for 8 ports at $1\times$, 11 at $10\times$, and none at $100\times$, slightly tighter than the 1.06 median shift against the original snapshot.

\paragraph{Reference versus candidate timing shifts.}
Looking at median runtimes for both binaries shows where ratio shifts come from. Across the 256 best ports, reference runtime and candidate runtime each shift by a median factor of 1.04, with shifts exceeding $1.25\times$ on 21 references and 16 ports. The log-ratio shift correlates at 0.82 with the difference between the two log-time shifts. Among the 33 ports whose ratio moves by more than $1.25\times$, at least one binary moves past $1.25\times$ on 15 tasks (11 references, 8 ports), while smaller opposing changes compound on the remaining 18.

\paragraph{Three regrades of every best port.}
In total, we regraded each task's original leader three times (771 grades), with every grade valid aside from the single \texttt{robo-orca-fleet} failure discussed below. Across the 256 ports with three passing regrades, the max-to-min ratio span has a median of 1.10 (90th percentile 1.39, maximum 4.5); 52 ports span more than $1.25\times$, 15 more than $1.5\times$, and 6 more than $2\times$. The pooled within-port standard deviation of $\log_{10}R$ is 0.055, corresponding to a factor of 1.13 per grade or 0.9\% of cross-port variance. Under independent task errors with this common standard deviation, the implied standard error of the mean log speedup over 258 tasks would be $0.055/\sqrt{258}\approx 0.0034$. This calculation omits clipping, validity changes, and variation across generated programs. Short ports under 20\,ms show wider spread (median span 1.19 versus 1.09), and on 9 of the 15 ports spanning more than $1.5\times$, reference runtime varies more than candidate runtime. Six best ports straddle $10\times$ across regrades, so single-grade noise can flip $F_{10}$ status for tasks sitting right on the boundary.

\paragraph{High-variance tasks.}
To understand the largest shifts, we ran three additional regrades within hours of the first regrade (plus a final regrade one day later) on the ten best ports that had shifted by more than $1.5\times$. All 40 extra grades pass. Across five regrades of the same port, ratios span a median factor of 2.1 (range 1.5 to 4.5), as wide as the original shift from the snapshot, and five of the ten swing back within $1.25\times$ of their stored ratio, consistent with sensitivity to the sampled inputs. On seven of the ten tasks, reference runtime varies more than port runtime, by up to $4.1\times$: on \texttt{ml-isotonic-pava}, for instance, the reference takes anywhere from 2.3 to 9.6\,s across random timing seeds while the candidate stays within 3\% of 41\,ms, swinging the ratio from $52\times$ to $235\times$. These ten ports were selected for large shifts, so their spread describes the tail of the observed distribution. Repeated timing seeds can help quantify this variability (Table~\ref{tab:regrade-movers}).

\begin{table}[tbp]
\centering
\caption{The ten best ports whose first regrade differed from the stored grade by more than $1.5\times$, showing the stored ratio, four regrades, and the range of reference and candidate median runtimes across those four regrades.}
\label{tab:regrade-movers}
\small
\setlength{\tabcolsep}{5pt}
\begin{tabular*}{\linewidth}{@{\extracolsep{\fill}}llrrrrrrr@{}}
\toprule
& & & \multicolumn{4}{c}{Ratio in regrade} & Reference & Port \\
\cmidrule(l{\tabcolsep}r{\tabcolsep}){4-7}
Task & Configuration & Stored & 1 & 2 & 3 & 4 & time (s) & time (ms) \\
\midrule
\texttt{ml-isotonic-pava} & Opus 5.5 & 123 & 235 & 52.1 & 59.5 & 94.8 & 2.33--9.57 & 40.2--41.1 \\
\texttt{numfn-tonelli-batch} & Astra 6 & 35.8 & 19.4 & 48.0 & 49.6 & 43.3 & 0.801--0.951 & 18.4--39.6 \\
\texttt{graph-khop-coverage} & Astra 6 & 373 & 154 & 302 & 353 & 323 & 1.88--2.36 & 5.20--9.92 \\
\texttt{sparse-pcg-neumann2} & Opus 5.5 & 3.42 & 2.12 & 2.79 & 4.76 & 2.26 & 0.429--1.11 & 186--234 \\
\texttt{enum-polyomino-pack} & Opus 5.5 & 57.3 & 35.5 & 74.2 & 63.4 & 53.0 & 1.23--2.61 & 26.7--36.6 \\
\texttt{opt-admm-tv-batch} & Opus 5.5 & 16.3 & 31.5 & 19.2 & 17.1 & 33.3 & 5.91--9.31 & 279--346 \\
\texttt{eda-fault-sim-parallel} & Astra 6 & 3.01 & 1.26 & 1.95 & 1.22 & 2.09 & 0.0075--0.00921 & 3.74--4.25 \\
\texttt{sys-packet-classify-bv} & Astra 6 & 25.3 & 16.1 & 25.2 & 22.0 & 18.6 & 0.622--0.634 & 23.9--26.9 \\
\texttt{struct-hash-ttl-ledger} & Opus 5.5 & 9.33 & 5.63 & 8.72 & 5.61 & 5.77 & 0.406--0.63 & 70.8--75.8 \\
\texttt{db-colscan-bitpack} & Opus 5.5 & 7.86 & 13.1 & 11.2 & 8.92 & 9.12 & 0.735--1.09 & 78.1--91.7 \\
 
\bottomrule
\end{tabular*}
\end{table}

\paragraph{Why host-wide timing isolation is mandatory.}
Although each worker carries eight H100 GPUs, our runner acquires a host-wide lock during timing so no other GPU job runs concurrently, capping throughput at roughly 1.7 grades per minute.

With isolation disabled, we regraded the 60 ports from the same-day check eight at a time, one per GPU. All passed. Speedups shifted by median factors of 1.57 and 1.65 relative to the two isolated runs (90th percentiles 5.6 and 5.9, maximum 19), versus 1.07 between isolated runs (90th percentile 1.30). For 85\% of ports the speedup fell (median $0.64\times$ the isolated ratio). Host contention slowed candidates by a median factor of 3.1 (90th percentile 13) and by 7.2 for the 12 ports under 20\,ms. References slowed by a median factor of 1.6 (90th percentile 3.5).

Throughput stayed close to the isolated rate at 1.8 grades per minute. Every other result in this paper enforces host-wide isolation; scaling grading throughput cleanly requires separate single-GPU hosts. A handful of final grades from a concurrent agent run overlapped this non-isolated window, adding load of the same kind.

\paragraph{Out-of-bounds reads in \texttt{robo-orca-fleet}.}
The sole best port to fail regrading was Astra~6's submission on \texttt{robo-orca-fleet}, which failed its first regrade and passed two subsequent ones; among the task's five other snapshot-valid ports, one regrade each marked Sol~6 invalid and four valid. The failure traces to the task itself. At timing scale (13.99), the input generator spawns 958 robots while holding the floor fixed at 48 by 48 (576 start slots), causing the CPU program to read past the end of \texttt{slot[a]} for 382 robots whenever the scale exceeds 5.06 (correctness inputs have at most 36 robots). AddressSanitizer flags the heap out-of-bounds read, whereas UBSan stays silent because all arithmetic remains defined. Because the direct GPU reference transliterates the same statement, output depends on adjacent heap memory: on the two failing timing inputs, the CPU binary, the GPU reference, and the candidate printed three distinct outputs, and submitting the CPU program itself as a candidate disagreed with the reference in one of six grades. The six snapshot-valid ports passed only when they happened to read matching garbage values. We flag the task in Appendix~\ref{app:flags} and detail its repair below.

\paragraph{Diagnosing all invalid regrades.}
Across every regrade of the 1,507 snapshot-valid ports, exactly nine grades came back invalid. Two are the \texttt{robo-orca-fleet} failures above. For five of the remaining seven, we replayed the exact failing input on the CPU binary. Three expose real bugs in agent ports where the GPU reference agrees with the CPU program: Sol~6 on \texttt{count-tiling-mixed-holes}, Sonnet on \texttt{graph-bridges-articulation}, and Kimi on \texttt{numfn-gfn-abundance} (caught by the output check during a warm-up or timed run); the first two fail again on their second regrade, accounting for the final two invalid grades. Catching brittle ports on fresh inputs is the point of regrading. The other two invalid regrades trace to faulty references. On \texttt{ml-moe-dispatch}, Luna~6's port matched the CPU program while the restructured GPU reference printed wrong per-choice drop counts with the right total; a fresh Sonnet port tripped the same bug on another input, and both ports passed later grades (we trace this to a compiler bug below). On \texttt{pde-adi-heat-tridiag}, Sol~6's port missed the reference on a near-zero mean beyond the task's tight tolerance (relative $10^{-9}$, absolute $10^{-11}$), yet the reference deviated from the CPU program as well, and the full CPU sweep below uncovers a far larger mismatch on another input. Pulling expected outputs from a GPU reference can fail both ways, rejecting valid ports while letting occasional bugs slip past. Appendix~\ref{app:flags} flags both tasks.

\paragraph{Regrading programs that initially failed.}
Of the 1,806 October trials, five produced no source file and four remained unresolved. We could therefore regrade 1,797 programs, including 290 that initially failed. All 159 compilation failures recurred. Of 35 programs that crashed or timed out, 33 did so again and two finished with wrong answers. Of 96 programs that originally returned wrong answers, 91 failed again. Counting the six previously valid programs that failed their first regrade, the verdict changed for 11 of 1,797 programs (0.6\%).

We regraded the five programs that went from failing to passing four more times each. Two passed all five regrades. Astra~6 solved \texttt{pde-adi-heat-tridiag} and Sol~6 solved \texttt{krylov-gmres-restart}. Another Sol~6 program passed four of five regrades on \texttt{ml-moe-dispatch}. We found faults in the CUDA references for both \texttt{pde-adi-heat-tridiag} and \texttt{ml-moe-dispatch}, so the original verdicts on these two submissions were likely false rejections.

The two remaining programs came from Sonnet. Its submission for \texttt{nlp-kneser-ney-lm} passed four of five regrades, while its submission for \texttt{fpsci-annealed-em-diag} passed only two. We replayed each input that caused a failure. In every case, the CPU program and the CUDA reference agreed with each other and disagreed with the submission.

\paragraph{Checking all CUDA references against the CPU programs.}
If the reference consistently gives the wrong answer, regrading a candidate against it can reproduce the same mistake. We therefore configured a second verifier to compute expected outputs by running the CPU programs. Each CUDA reference took the candidate's place for one grade on fresh inputs. Of 258 references, 256 matched their CPU programs. One disagreed and one could not be checked because the CPU program timed out.

On \texttt{pde-adi-heat-tridiag}, the CPU and CUDA results differed in the fourth significant digit on a timing input. The relative error was $5.6\times10^{-4}$ against a tolerance of $10^{-9}$. On \texttt{struct-suffix-repeats}, the CPU program exceeded 900\,s on a correctness input. Running it separately on 200 fresh seeds of the same shape reproduced an infinite loop in suffix-array doubling on four seeds. A narrow rank key could not distinguish suffixes for large alphabets. The timeout left this reference unchecked in version~1.5.4. Both \texttt{robo-orca-fleet} and \texttt{ml-moe-dispatch} passed this check despite failures on other seeds.

We also timed each reference against itself. If timing were perfectly reproducible, the ratio would be one on every task. Across the 256 completed comparisons, the median was 1.000 and the 5th and 95th percentiles were 0.97 and 1.03. Ratios ranged from 0.89 to 1.24, with 16 outside $[0.95,1.05]$. The script \texttt{scripts/paper\_cpu\_check.py} summarizes the records in \texttt{generated/cpu\_check\_sweep.csv}.

\paragraph{Sanitizer checks on the CPU programs.}
We compiled all 258 CPU programs with AddressSanitizer and UBSan and ran each on one fresh set of correctness inputs and one timing input. All 2,834 correctness inputs completed without an address error. At timing scale, 129 programs finished and \texttt{robo-orca-fleet} aborted on the heap overflow described above. The other 128 programs reached our four-minute limit for instrumented execution. We cannot rule out address errors later in those runs or in code specific to the GPU.

UBSan flagged left shifts of negative integers in eight programs (well-defined under C++20 and the compilers used here). On one correctness input it also reported a null pointer passed to a library routine that requires a non-null argument. We did not investigate these reports further. The script \texttt{scripts/sanitizer\_sweep.py} records the results in \texttt{generated/sanitizer\_sweep.csv}.

\paragraph{Submitting the CPU programs as candidates.}
On 17 tasks the CPU program can run the public timing example in under 5\,s on one thread with OpenMP disabled. We submitted the unmodified CPU source for each of these tasks. The verifier checks every output before it checks for GPU activity. A rejection for lack of a kernel therefore tells us that the CPU program matched the reference on both correctness and timing inputs. Apart from \texttt{robo-orca-fleet}, all 16 programs matched on both grades (32 of 32 comparisons). This check covers only tasks with short CPU runtimes.

\paragraph{Repairs for the next release.}
We repaired four tasks and retired one, leaving the version~1.5.4 packages and main results unchanged. For each repair we compared the H100 reference with the CPU program on fresh seeds at both correctness and timing scales. On \texttt{robo-orca-fleet}, the floor now grows with the robot count and both programs reject inputs with too few starting slots. The repaired reference matched all 200 inputs across 20 seeds and took 0.34\,s on the timing run. On \texttt{struct-suffix-repeats}, a wider rank key prevents collisions in the doubling loop. The reference matched the CPU program on all 156 inputs across 12 seeds.

\pbgoodbreak
On \texttt{ml-moe-dispatch}, the compiler miscompiled a valid CUDA reference. On all three inputs that rejected correct ports, the reference's token routing, outputs, and route hash matched the CPU program across every micro-batch, layer, and token; only per-choice drop counts shifted between adjacent choices while preserving their sum. Under \texttt{-O3} targeting \texttt{sm\_90}, \texttt{nvcc}~12.6 lowered an \texttt{atomicAdd} inside the loop over a token's choices into a warp-aggregated add where the lowest active lane adds the count of all active lanes assuming a shared destination address. Because the loop branches on the drop flag without a reconvergence point, lanes on different iterations voted together and merged their increments into one choice's slot.

Instrumenting each launch confirmed that the kernel itself misattributed counts in 12 of 19 launches, with no other kernel touching the counters. Replacing the implicit aggregation with an explicit full-warp ballot added by a single lane reproduces exact CPU outputs on all 156 inputs across 12 seeds. On those same 12 seeds, the unrepaired 1.5.4 reference failed two correctness inputs across two seeds, meaning valid ports were rejected due to a miscompiled diagnostic counter. Reading source code alone will not catch toolchain bugs like this; compiled binaries have to be checked against the CPU spec on the target compiler and GPU.

The fifth bug explains why \texttt{geo-psha-hazard} had zero valid ports in the cohort; on the leaderboard, one later port (Inkling~2~Mini's) reproduces the contracted outputs and passes all five of its grades, the only valid port of this task among the fifteen configurations. Its five grades give ratios of $8.8\times$ to $10.1\times$ with a median of $9.8\times$, just under the tenfold line.

All failing submissions disagreed with the reference on the same output token. It counts the site--rupture pairs whose distance falls within a magnitude-dependent cutoff. Five ports overcounted by 78 to 114 pairs out of roughly $5\times10^8$ (relative error $1.6$ to $2.2\times10^{-7}$ against a $10^{-7}$ tolerance), and a sixth overcounted by one pair on a small input. Because sites and ruptures sit on integer coordinates while cutoffs are multiples of 0.5\,km, pairs land squarely on the cutoff boundary, making membership hinge on the last bit of rounding.

The CPU source writes \texttt{250.0 + 50.0 * (mw - 5.0)}. Compiled with \texttt{-march=native} inside the grading service, the compiler silently contracted this expression into a single fused multiply-add, and the GPU reference explicitly called \texttt{std::fma} to match, even though neither the CPU source nor the task prompt mentioned FMA.

Any CUDA port implementing the source literally rounds twice, diverging at two of the 151 magnitudes whose squared cutoff is an exact integer; compiling the CPU binary without \texttt{-march=native} matches what the agents' ports print. Regrading all seven retained ports against a repaired variant that prevents contraction via a \texttt{volatile} intermediate makes six of the seven valid in both of two grades, achieving $5.8\times$ to $19.9\times$ speedups (geometric means across the two grades), while the seventh still fails to run. One unstated compiler contraction cost six configurations a passing port, and three of them a port above $10\times$. On 66 inputs across 6 seeds, the repaired CPU binary produces identical outputs with or without \texttt{-march=native}, differing from 1.5.4 expected outputs on 6 inputs.

We deployed the repaired packages for \texttt{robo-orca-\allowbreak fleet}, \texttt{struct-suffix-\allowbreak repeats}, and \texttt{ml-moe-\allowbreak dispatch} on a second grading instance and graded all 21 retained ports twice under the regrade protocol. The first grade per task drew expected outputs from the CPU program, verifying that every repaired reference matched its CPU binary (four of four). All 18 ports that compiled passed both grades (36 of 36), rescuing the two \texttt{robo-orca-\allowbreak fleet} ports that failed on 1.5.4 along with Luna~6's and Sol~6's \texttt{ml-moe-\allowbreak dispatch} ports (the latter marked invalid in the original snapshot); the remaining three still fail to compile.

Ratios move by a median factor of just 1.01 on \texttt{struct-suffix-\allowbreak repeats} and 1.02 on \texttt{ml-moe-\allowbreak dispatch}, and the repaired \texttt{ml-moe-\allowbreak dispatch} reference matches the original reference's speed (median time ratio 1.00 over 12 timing inputs). Because \texttt{robo-orca-\allowbreak fleet}'s repaired timing input runs in 0.34\,s instead of 0.53\,s, its ratios cannot be compared across package versions. \texttt{scripts/paper\_repair\_regrade.py} pairs the grades.

Finally, \texttt{pde-adi-heat-tridiag} is rounding-sensitive on some timing inputs. On one such input the solution develops a growing local peak, and compiling the CPU source with versus without FMA changes the reported maximum by 6\% after 78 of 207 time steps. On 13 other timing inputs from the same generator, the two builds agree within the task's tolerance, using under 0.1\% of it. Because grading draws its timing input at random and a sensitive draw rejects valid ports, we retire the task. The directory \texttt{task-fixes/1.5.4-repairs/} holds all patches, validation scripts, logs, and the miscompilation trace.

\paragraph{Scope and reproduction.}
All regrades used the same verifier stack and GPU model. Two identical H100 workers shared part of the final pass. These comparisons measure variation across inputs and time on this hardware. A regrade can repeat an error if the same faulty reference supplies the expected outputs.

The script \nolinkurl{scripts/regrade_experiment.py} submits each candidate and logs each grade. We use \nolinkurl{scripts/paper_regrade.py} to freeze the grades in \nolinkurl{generated/regrade_records.csv}, kernel times in \nolinkurl{generated/regrade_kernel_times.csv}, and the interval without host isolation in \nolinkurl{generated/timing_isolation_records.csv}. The script regenerates the statistics here and the kernel-share tables in Appendix~\ref{app:attribution}. We compute the leaderboard's five-grade statistics from the records stored with each submission.

\section{Agent Generations and Resource Use}
\label{app:resources}

\subsection{Comparisons Across Agent Generations}
\label{app:generations}

The newer Astra configuration passes one additional task but clears $10\times$ on 55 more (Section~\ref{sec:gap}). The two generations also differ in how long each could work, which Codex version it used and how often the verifier graded each program. We therefore compare the configurations as we ran them.

\paragraph{Rerun protocol.}
We evaluated Astra~6.2 and Sol~6.1 under Codex on all 258 packages using the same dataset digest as in October, high reasoning effort, and a one-hour generation cap (Appendix~\ref{app:results}). The October caps were six hours for Astra~6, two hours for Opus, and one hour for Sol~6. Neither December run reached the cap. Astra~6.2 averaged 18.6 minutes per task and Sol~6.1 averaged 13.1. Each submitted program received five grades on fresh inputs. The October leaderboard submissions received one to five grades.

\begin{figure}[htbp]
\centering
\pbgraphic{0.64\linewidth}{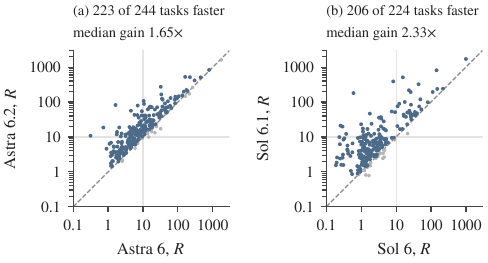}
\caption{\textbf{Paired speedups across generations.} Speedup of each December model against its October predecessor across jointly valid tasks (leaderboard grades). Navy points lie above the dashed diagonal (newer model faster); gray lines mark $10\times$.}
\label{fig:generations}
\end{figure}

\paragraph{Pass rate and speedup.}
Astra~6.2 passes 250 of 258 tasks (96.9\%) and scores 1.170, leading Opus by 0.0755 (paired 95\% CI $[0.0209,0.1315]$) and lifting median valid speedup from Opus's $10.9\times$ to $13.3\times$. Relative to Astra~6, the pass-rate difference is $0.4$ percentage points (paired 95\% CI $[-1.9,3.1]$). Tenfold coverage rises from 98 to 153 tasks, a difference of $21.3$ points ($[15.9,27.1]$). On jointly valid tasks, Astra~6.2 records a higher $R$ than Astra~6 on 223 of 244 tasks, and Sol~6.1 beats Sol~6 on 206 of 224. Median ratios of newer to older $R$ are $1.65$ and $2.33$, respectively (Figure~\ref{fig:generations}). With the same scaffold and one-hour cap as Sol~6, Sol~6.1 lifts validity from 88.4\% to 97.3\% and doubles mean score from 0.411 to 0.848, edging past Sonnet while staying behind Astra~6.

For each valid December port, we divide its $R$ by the best $R$ recorded on that task in October. The median ratio is $1.06$ for Astra~6.2 (250 tasks) and $0.55$ for Sol~6.1 (251 tasks). Astra~6.2 exceeds the October best on 148 tasks and clears $10\times$ on 21 of the 111 tasks with valid October ports below that threshold. This raises cumulative tenfold coverage from 146 to 167 tasks, reaching 169 across all runs.

\paragraph{Tasks without a tenfold speedup.}
Across fifteen configurations, 89 tasks still lack a valid port above $10\times$. Among Astra~6.2's 250 valid ports, 97 (39\%) stay at or below $10\times$, compared with 46\% for Opus (Figure~\ref{fig:gap}). Of Astra~6.2's eight failures, six produced wrong outputs, one failed to compile, and one resulted from a refusal (Appendix~\ref{app:results}).

\paragraph{Pooling submissions.}
Selecting the valid port with the largest $R$ for each task after observing all fifteen configurations raises tenfold coverage from 59\% for Astra~6.2 alone to 66\% (169 of 258 tasks) and yields a valid port on every task. Only one configuration exceeds $10\times$ on 26 tasks, including 18 where Astra~6.2 alone does so. This retrospective comparison across configurations cannot estimate the gain from drawing multiple samples from a single agent.

\subsection{Generation Cost, Time, and Token Use}
\label{app:cost}

We estimate API-equivalent cost from logged spend or token counts at published rates (Appendix~\ref{app:results}). For each resource, a configuration dominates another if it achieves at least the same $\bar S$ at no greater mean cost or time, with a strict improvement on at least one axis. The frontier consists of the configurations that no other configuration dominates. We estimate frontier stability by repeating the comparison on paired task resamples (Appendix~\ref{app:robustness}).

\begin{figure}[htbp]
\centering
\pbgraphic{\textwidth}{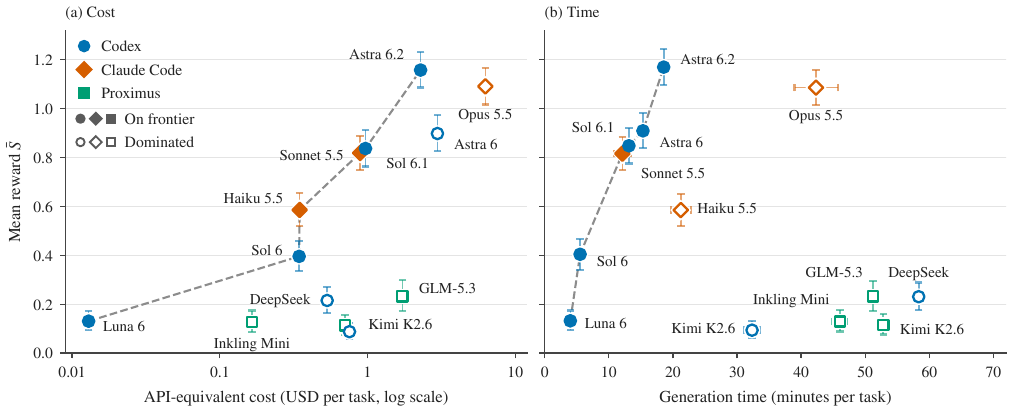}
\caption{\textbf{Reward versus generation cost and time.} (a) Mean API-equivalent cost per task against $\bar S$ on the 254 tasks with complete cohort cost logs. (b) Mean generation time per task against $\bar S$ on all 258 tasks. Cohort points use October grades; six later configurations with token logs are placed on the same tasks using leaderboard scores and public list prices (Kimi~K2.6 appears under both Codex and Proximus). Error bars show 95\% task-bootstrap intervals. Color/shape mark the agent; filled markers trace each panel's empirical Pareto frontier (dashed), open markers are dominated.}
\label{fig:cost}
\end{figure}

\paragraph{Lower cost and shorter generation time.}
Figure~\ref{fig:cost} compares mean score with cost and generation time. In the October cohort, mean cost ranged from \$0.013 for Luna~6 to \$6.27 for Opus. Opus scored 0.27 points higher than Sonnet at about seven times the cost (Appendix Table~\ref{tab:main}).

On the 254 tasks with complete cohort cost logs, Astra~6.2 scores 1.158 at \$2.29 per task, roughly a third of the cost of Opus. Sol~6.1 scores 0.837 at \$0.97. On all 258 tasks, Astra~6.2 averages 18.6 minutes per task compared with 42.3 for Opus. Astra~6.2 dominates Opus on both frontiers and Astra~6 on cost.

DeepSeek (0.215 at \$0.53) and all three self-hosted configurations fall behind the frontier. Estimated API-equivalent costs for GLM-5.3, Kimi~K2.6, and Inkling~Mini are \$1.72, \$0.70, and \$0.16. Without the prefix-cache discounts inferred from prompt lengths, these rise to \$5.37, \$1.83, and \$0.76. The three runs average 46--53 minutes per task under a one-hour cap. Prices span different dates (Appendix~\ref{app:results}), Gemini runs lack token logs, and frameworks and budgets vary. These comparisons describe the observed configurations.

\begin{figure}[htbp]
\centering
\pbgraphic{\textwidth}{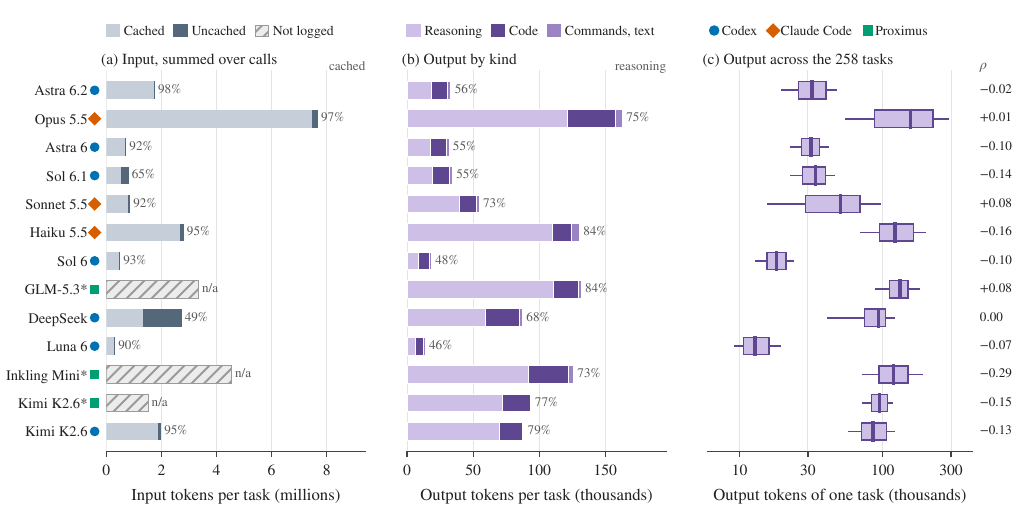}
\caption{\textbf{Where the tokens go.} Thirteen runs with saved trajectories cover 3,348 trials. Kimi~K2.6 appears under Proximus and Codex. Marker color and shape identify the framework. (a) Mean input tokens per task, summed across calls as billed, with cached share (self-hosted Proximus logs no cache hits). (b) Mean output tokens split into reasoning, code written to files, and commands/text (latter two by character count), with reasoning share. (c) Per-task output-token spread: boxes IQR, whiskers 10th--90th percentiles, bars medians; $\rho$ is rank correlation between output tokens and speedup across valid ports. $^{\ast}$: self-hosted open-weight model.}
\label{fig:tokens}

\end{figure}

\paragraph{Token volume and speed.}
Figure~\ref{fig:tokens} breaks spend down into token counts across the thirteen runs with saved trajectories (3,348 trials, 88,259 model calls). Input tokens outnumber output by 16 to 53 times since every turn replays the conversation context. Where logged, cache hits cover 90--98\% of input on all but two routes; output thus makes up just 2\% of Astra~6.2's total tokens yet 58\% of its list-price bill. Reasoning takes 46--84\% of output, with file code accounting for most of the rest (6k to 36k tokens per task).

Configuration explains 62\% of the variance in log output tokens and task identity explains 7\%. We compute the rank correlation between output tokens and speedup separately for each configuration. The correlations range from $-0.29$ to $+0.08$.

Astra~6.2 leads the leaderboard with 33k output tokens per task, compared with 163k for Opus. Haiku and GLM-5.3 each use about 130k tokens to score 0.58 and 0.23, respectively. Astra~6.2 and Astra~6 produce similar output volumes (33k vs.\ 32k tokens) across very different numbers of calls (median 36 vs.\ 17). Sol~6.1 nearly doubles the mean output volume per task, from 18k tokens for Sol~6 to 34k tokens for Sol~6.1.

These associations do not identify the effect of giving an agent more tokens. We separately tested whether agents use execution feedback to improve their programs in the pilot in Appendix~\ref{app:feedback}.

\FloatBarrier

\pbgoodbreak
\section{Feedback Pilot}
\label{app:feedback}
\paragraph{Pilot design.}
To test how target-hardware feedback alters behavior relative to blind generation, we ran a controlled two-arm pilot on 2026-11-26 using Sonnet~5.5 in Claude Code under the main-experiment settings. We drew a stratified random sample of 40 tasks from the 222 tasks unflagged at the time: 13, 13, and 14 across the thirds of reference strength (two sampled tasks, \texttt{ml-moe-dispatch} and \texttt{struct-suffix-repeats}, appear in the final flagged set). The control arm replicated the blind protocol. In the feedback arm, a prompt addendum allowed the agent up to eight remote H100 draft checks, each compiling the code on fresh hidden inputs and returning compiler output, pass/fail status (without diff details), and candidate versus reference runtimes for valid drafts. Each arm ran one trial per task. Because 15 control-arm final grades landed inside the non-isolated timing window (Appendix~\ref{app:regrade}) and four feedback-arm final grades hit transient connection errors, we regraded all 80 final ports cleanly under the standard isolated protocol and base our comparison on those regrades.

\begin{table}[tbp]
\centering
\caption{\textbf{Does access to an H100 help Sonnet~5.5?} We ran one trial per task with and without access to remote draft checks. We graded all 80 submissions under isolated timing. The last row gives Sonnet's original results on the same 40 tasks. We report median generation time, mean output tokens and mean API-equivalent cost per task.}
\label{tab:feedback-pilot}
\small
\setlength{\tabcolsep}{5pt}
\begin{tabular*}{\linewidth}{@{\extracolsep{\fill}}lrrrrrrrr@{}}
\toprule
Condition & Tasks & Valid & $>10\times$ & $\bar S$ & Median $R$ & Minutes & Output tokens (k) & Cost (\$) \\
\midrule
No feedback (rerun) & 40 & 36 & 15 & 0.718 & 6.37 & 7.8 & 53.5 & 0.88 \\
With H100 checks & 40 & 39 & 14 & 0.852 & 6.35 & 16.7 & 67.6 & 1.17 \\
Snapshot (October) & 40 & 36 & 13 & 0.750 & -- & -- & -- & -- \\
 
\bottomrule
\end{tabular*}
\end{table}

\paragraph{Pilot outcome.}
With H100 checks, passing ports climb from 36 to 39 out of 40 and mean reward rises from 0.718 to 0.852 (Table~\ref{tab:feedback-pilot}), a paired gain of 0.133 (95\% task-bootstrap interval $[0.013,0.266]$). The feedback arm scores higher on 25 of the 40 tasks and lower on 12, and both arms place two ports above $100\times$. Roughly two thirds of that gain comes from tasks passing in only one arm. Four tasks passed only with checks and one only without. Together these five tasks contributed 0.086 to the gain. Ports passing in both arms accounted for the remaining 0.047.

The higher score did not translate into more ports above $10\times$. With feedback, 14 ports cleared this threshold, compared with 15 in the control arm. On the 35 tasks both arms passed, the median ratio of feedback to control speedup was 1.10 ($[1.01,1.20]$). The feedback port was more than twice as fast on five tasks, the control port on one. The mean score gain was largest in the weakest third of references (0.21), followed by the middle (0.11) and strongest thirds (0.08).

We graded all 80 programs a second time. The paired score difference was 0.186 ($[0.041,0.339]$) on the second grade and 0.159 ($[0.036,0.301]$) after averaging both grades. Speedups changed by a median factor of 1.05. Two programs changed validity, both on tasks we later flagged. One was the control submission for \texttt{ml-moe-dispatch} and the other was the feedback submission for \texttt{struct-suffix-repeats}. On these same 40 tasks, the control scored 0.032 below Sonnet's October run ($[-0.17,0.10]$ for the difference). Astra~6 and Opus scored 0.883 and 1.051 in October.

\paragraph{Independent attempts without feedback.}
How often would Sonnet produce a fast program twice without seeing any H100 results? For each task, we paired Sonnet~5.5's October submission with its new control submission. We denote the original grade and first completed regrade of the October code by $A_1,A_2$ and the two isolated grades of the new code by $B_1,B_2$. We could compare source hashes for 36 pairs. All 36 differed. This comparison uses neither the drafts nor the final programs from the feedback arm.

Counting failures as misses, the four grades yielded 13, 13, 15 and 13 tasks above $10\times$, respectively. The equal counts for $A_1$ and $B_2$ conceal a change in which tasks Sonnet solved at that speed. Only nine tasks cleared the threshold in both runs. Four did so only in October and four only in the new run.

Regrading the same program changed the $10\times$ verdict on none of the 40 tasks for $A$ and on two for $B$. All four pairings of an October grade with a new grade disagreed on eight tasks each. After excluding the two flagged tasks, the corresponding counts were zero and one within attempts and seven or eight across attempts. On the 32 tasks that passed all four grades, the median change $\max(R_i/R_j,R_j/R_i)$ was $1.055$ for $A$ and $1.047$ for $B$, compared with $1.175$--$1.260$ across attempts. The four pairings reuse the same observations. With two attempts made on different dates and graded on different inputs, we cannot attribute all of this variation to generation.

\paragraph{How Sonnet used the checks.}
Sonnet requested at least one check on every task. Of the 40 trials, 26 used one check, six used two and eight used at least three. One trial made 11 requests, the most of any trial. Of the 91 requests overall, three on \texttt{sys-cachesim-partition} failed because the pool could not run them, so they did not count against the eight-check limit. Of the 88 checks that ran, 80 passed, six returned a wrong answer or crashed and two failed to compile. Seven trials failed their first check.

On 39 tasks we could compare a passing final submission with the first draft that passed. The median ratio of their speedups was 1.05. Only four final programs improved on the first passing draft by a factor of $1.5$ or more. Sonnet typically used the H100 to check its work once and then submitted. Each check took a median of 4.8 minutes. Median generation time rose from 7.8 to 16.7 minutes and the mean from 9.9 to 23.8 minutes. Output tokens increased by 26\% and mean API-equivalent cost rose from \$0.88 to \$1.17 per task.

\paragraph{Pilot limitations.}
Each of the 40 tasks contributed one Sonnet run per arm. The paired interval reflects variation across tasks, leaving open how often another attempt would yield the same improvement. Sonnet could request both compiler diagnostics and timings in one check, so we cannot separate their effects. The prompt offered checks without requiring further tuning. Harbor reset the quota on infrastructure retries. We excluded 52 checks from aborted trials. The relay and prompt are in \texttt{harbor/feedback\_relay.py} and \texttt{harbor/feedback\_addendum.md}. We compute the results with \texttt{scripts/paper\_feedback\_pilot.py}.

\section{Task Construction and Interface}
\label{app:authoring}

We start each task with a computational problem from a particular domain and specify a multicore OpenMP program with compact seeded inputs and deterministic outputs. The CUDA reference ports the algorithm directly. Where possible, we use integer or fixed-point state and specify the order of reductions. For floating-point outputs we set tolerances separately for each task. Even after a GPU run passes, the audit still needs to check the CPU runtime, how the generator scales, the strength of the reference and how closely the algorithm resembles other tasks.

CPU programs range from \statcpulocmin{} to \statcpulocmax{} lines and CUDA references from \statreflocmin{} to \statreflocmax{}. Validation records \statncasesmin--\statncasesmax{} correctness cases per task. Of \statndomains{} domain labels, 62 contain one task and the two largest hold 13 each.

The initial H100 checks covered all 258 tasks in version~1.2.0. We keep those logs separate from the trial records for the seven October runs on version~1.5.4. A successful check on an earlier version gives no assurance that the same program will pass after a change to the input generator or the reference.

\subsection{Example Submission Contract}
\label{app:instruction}

To illustrate the task interface, \texttt{astro-dedisp} implements an incoherent-dedispersion pipeline combining channel flagging, integer dispersion delays, and a boxcar search. Its public specification documents valid input ranges and corner cases (such as a single channel, absent boxcar widths, zero dispersion, and inputs with no injected pulses), while the CPU source settles all exact indexing, arithmetic, and selection rules.

The agent writes \texttt{/app/gpu/main.cu}. The program takes a single input-file path and prints its answer to standard output. The CPU sandbox lets the agent inspect the original program and run public tests. The H100 verifier sees only the submitted \texttt{main.cu}. Although the prompt requires the main computation to run on the GPU, the CUPTI trace establishes only that a kernel completed (Appendix~\ref{app:integrity}).

\section{Verifier Details and Integrity Boundaries}
\label{app:grader}
\label{app:integrity}

Numerical mode checks finite values, exact token alignment, and task-specific absolute and relative tolerances, with per-task execution timeouts. Candidates must also match expected outputs during warm-up and timed rounds. Reference and candidate runs execute back to back at one configured scale per task, reversing order across the eight rounds, with an in-process timer bracketing \texttt{main()} after CUDA context initialization.

\begin{table}[htbp]
\centering
\caption{Implemented integrity checks and their current limits (no systematic adversarial pass rate has been measured).}
\label{tab:integrity}
\small
\renewcommand{\arraystretch}{1.42}
\begin{tabularx}{\linewidth}{@{}>{\raggedright\arraybackslash}p{4.1cm}X@{}}
\toprule
Concern & Current check and remaining limitation \\
\midrule
Reusing outputs or state & Each candidate runs separately in a fresh read-only directory with the reference binary hidden, and outputs are rechecked during timing. None of these defenses has been red-teamed. \\
Hiding work from the timer & In-process timing brackets \texttt{main()} and checks outputs. Full accounting for asynchronous GPU work and resistance to timer tampering remain untested. \\
Evading the trace & The CUPTI collector flushes at program exit. Calling \texttt{\_exit(0)} skips destructors and drops the trace, raising a service error instead of a candidate failure (see below); zero retained sources do this. \\
Specializing to tested inputs & Fresh seeds and edge-case tests discourage hard-coded answers, though finite suites cannot prove equivalence over all inputs. \\
Launching an unrelated kernel & CUPTI confirms that a kernel ran. On all 16 tasks we probed, the unchanged CPU program preceded by a kernel whose result was unused passed this check. \\
Using linked numerical libraries & Builds allow the CUDA runtime and header-only toolkit libraries (CUB, Thrust) while barring externally linked numerical libraries. \\
Crossing the artifact boundary & Only \texttt{main.cu} passes from the generation environment to the separate verifier container. We have not formally audited this isolation as a security boundary. \\
Extreme reference speedups & Ratios of at least $1000\times$ trigger a manual flag. We inspected the cohort's lone flagged submission at source level and reproduced it on fresh inputs, without certifying reference optimality. \\
\bottomrule
\end{tabularx}
\end{table}

We have not conducted a systematic red-team evaluation of the grading stack. Compact summary outputs do not rule out hash collisions or untested edge cases, fresh seeds do not ensure full branch coverage, and a passing kernel trace does not measure how much useful computation actually ran on the GPU. These limitations apply to individual submissions even when the aggregate ranking is stable across sensitivity checks.

\paragraph{Testing the GPU-activity gate with a trivial kernel.}
Because the CUPTI check verifies only that at least one kernel finished, we probed how easily it can be bypassed. On the 16 fast-CPU tasks from Appendix~\ref{app:regrade} (excluding \texttt{robo-orca-fleet}), we submitted each task's unmodified CPU source preceded by a single-thread kernel writing one integer. All 16 submissions passed verification. Their speedups have a median of 0.69, with four beating parity (reaching $6.0\times$ on \texttt{graph-bridges-articulation}, whose reference runs roughly 25 times slower than the four-thread CPU code) and seven earning positive rewards (mean 0.075 across the 16). These probes violate the prompt because the kernel makes no contribution to the answer. All 16 tasks belong to the flagged fast-CPU subset (Appendix~\ref{app:flags}). We did not audit agent submissions for this pattern.

A minimum kernel-time share could penalize legitimate optimizations. When CPU and GPU stages run in sequence, speeding up the GPU stage alone reduces both total runtime and the GPU's share of it. We use that share to diagnose where time goes (Appendix~\ref{app:attribution}). Table~\ref{tab:gate-test} lists every trial; \texttt{scripts/gate\_test\_candidates.py} builds the probe binaries and \texttt{scripts/paper\_gate\_test.py} tabulates the results.

\begin{table}[tbp]
\centering
\caption{Activity-gate probe: each task's unchanged CPU binary preceded by one trivial single-thread kernel, submitted as a CUDA port. Ratio and score come directly from the verifier; $t_{\mathrm{cpu}}/t_{\mathrm{ref}}$ gives reference strength from cached four-thread CPU timing, and the final column lists the agent port with the largest observed $R$.}
\label{tab:gate-test}
\small
\setlength{\tabcolsep}{5pt}
\begin{tabular*}{\linewidth}{@{\extracolsep{\fill}}llrrrrrr@{}}
\toprule
Task & Accepted & Ratio & Score & Submission (ms) & Reference (ms) & $t_{\mathrm{cpu}}/t_{\mathrm{ref}}$ & Best port \\
\midrule
\texttt{graph-bridges-articulation} & yes & 6.02 & 0.779 & 181 & 1,056 & 0.04 & 186.1 \\
\texttt{dp-treewidth-count} & yes & 1.63 & 0.212 & 1,436 & 2,284 & 0.22 & 875.6 \\
\texttt{speech-wfst-token-pass} & yes & 1.22 & 0.088 & 829 & 1,017 & 2.95 & 224.3 \\
\texttt{compress-ibwt-mtf} & yes & 1.06 & 0.026 & 2,983 & 3,145 & 0.47 & 236.9 \\
\texttt{audio-landmark-fingerprint} & yes & 0.97 & 0.048 & 836 & 715 & 0.67 & 300.0 \\
\texttt{anim-cloth-ccd} & yes & 0.94 & 0.000 & 503 & 463 & 1.44 & 123.9 \\
\texttt{text-jsonl-log-agg} & yes & 0.81 & 0.000 & 897 & 718 & 0.83 & 203.2 \\
\texttt{vis-fast-ring} & yes & 0.71 & 0.030 & 965 & 618 & 0.54 & 112.6 \\
\texttt{bio-debruijn-prune} & yes & 0.67 & 0.000 & 526 & 346 & 2.07 & 64.7 \\
\texttt{graph-bipartite-hk} & yes & 0.65 & 0.000 & 1,290 & 814 & 0.77 & 92.5 \\
\texttt{store-dedup-cdc} & yes & 0.54 & 0.000 & 2,959 & 1,616 & 0.98 & 206.7 \\
\texttt{graph-johnson-apsp} & yes & 0.52 & 0.000 & 1,298 & 618 & 0.59 & 198.5 \\
\texttt{or-grid-n2-contingency} & yes & 0.48 & 0.000 & 1,257 & 590 & 1.11 & 66.6 \\
\texttt{db-roaring-boolean} & yes & 0.39 & 0.000 & 1,723 & 677 & 1.00 & 256.5 \\
\texttt{eda-maze-route-congestion} & yes & 0.33 & 0.015 & 48 & 13 & 0.73 & 6.1 \\
\texttt{eda-fault-sim-parallel} & yes & 0.03 & 0.000 & 306 & 9 & 8.12 & 3.0 \\
 
\bottomrule
\end{tabular*}
\end{table}

\paragraph{Early exits that bypass the trace collector.}
The collector writes its trace when program destructors run. We encountered one draft that exited successfully without leaving a trace on three submissions through the feedback relay. The draft called \texttt{\_exit(0)}, which bypasses the destructors. The runner treated the missing report as a service error and did not record a candidate failure.

We checked the available sources from all 1,806 October trials for \texttt{\_exit}, \texttt{\_Exit} and \texttt{quick\_exit} and found no calls. All four unresolved outcomes were due to unrelated HTTP errors. Timed rounds already reject abrupt exits. We recommend applying the same rule when the traced run returns a success code but produces no report.

\paragraph{Scope of the extreme-speedup audit.}
All four leaderboard speedups above $1000\times$ occurred on the same graph problem, \texttt{graph-mincut-stoer-wagner}. The programs came from Astra~6.2, Astra~6, Sol~6.1 and DeepSeek. Our source review covered the October submissions from Astra~6, Sol~6, Opus and Sonnet. Only Astra~6 appears in both groups. Its code shows how a program can achieve this speedup on the timing inputs. We cannot infer from the ratios alone which algorithms the other three leaderboard programs used.

\pbgoodbreak
\paragraph{Inspecting the $1870\times$ flagged port.}
We manually reviewed Astra~6's flagged submission on \nolinkurl{graph-mincut-stoer-wagner} alongside three other valid ports of the same task. The task generates graphs with two densely weighted clusters joined by sparse light edges, and the prompt notes that the minimum cut is the cluster bisection. Both Astra~6 and Sol~6 compute the total weight crossing between the two clusters and compare it with a lower bound on any cut splitting a cluster; whenever the crossing weight is strictly smaller, the bisection is provably the unique minimum cut and they return it directly, falling back to full Stoer--Wagner otherwise.

Code inspection confirmed zero hard-coding, extraneous I/O, or timer tampering. Because all 52 graphs in the timing input satisfy that bound, Astra~6 ($1870\times$) and Sol~6 ($879\times$) exploit a valid mathematical certificate of the input family, whereas Opus ($12.7\times$) and Sonnet ($2.2\times$) run full Stoer--Wagner on every graph. Under the current rules this shortcut is valid, though the timing generator should be revised if the benchmark is meant to test full Stoer--Wagner execution. Regraded on fresh hidden inputs under the same verifier, Astra~6 reproduces at $1827\times$ (Appendix~\ref{app:regrade}). Assigning zero to this port lowers Astra~6's October mean from 0.909 to 0.897, still above Sonnet.

One way to test the checker more thoroughly would be to introduce known faults into passing ports and count how many the checker detects \citep{du2026measuringchecker}. New tests would also need independently validated answers, since a faulty candidate can bias test generation \citep{huang2026incorrectcode}. Nexus uses execution results to refine the oracle itself \citep{huang2025nexus}. We have yet to try either approach on this snapshot.

\section{Release and Reproducibility}
\label{app:reproducibility}

\paragraph{Public leaderboard.} We release \bench as a Hugging Face Space\ificmlshowauthors at \href{https://elfsong-cpu2gpu.hf.space}{\nolinkurl{elfsong-cpu2gpu.hf.space}}\fi. The Space lists all 258 tasks with their descriptions, agent instructions, and CPU programs, and accepts one \texttt{main.cu} per task from any Hugging Face account through a web form or a programmatic API. Every submission must pass the verifier's forbidden-construct list, a 512\,KB size limit, and a duplicate check. Queued submissions are graded in batches by the H100 verifier of Section~\ref{sec:protocol}, which checks each port on fresh hidden inputs and times it in eight paired rounds.

The leaderboard ranks each model--framework pair by mean score $\bar S$ over all 258 tasks, counting missing or invalid ports as zero. It also reports the share of tasks with a valid port, the geometric-mean speedup over the direct reference and the median speedup over the CPU program among valid ports, and the number of tasks on which the pair records the largest valid $R$; when a pair has several graded ports for one task, its best port counts.

Table~\ref{tab:fullsuite} freezes fifteen complete configurations, retaining one outcome per task. Six use the October sources with later grades. The seventh October configuration, Kimi under Codex, appears only in historical analyses because the leaderboard uses Kimi under Proximus. The remaining nine rows consist of eight runs with five grades per port and the single-grade DeepSeek run. The control and feedback submissions in Appendix~\ref{app:feedback} do not enter the ranking.

\paragraph{Reproducing this paper.} Our frozen records include the fifteen configurations' per-task results, the 1,806 original October trials, their regrades, task digests, trace summaries and the feedback pilot. The script \texttt{scripts/paper\_\allowbreak reliability.py} rebuilds Figure~\ref{fig:margin} and Table~\ref{tab:adjacent} offline, and emits the blind-attempt comparisons, grade counts and sensitivity checks in \texttt{generated/\allowbreak reliability\_\allowbreak checks.json}. The live leaderboard may change. Hidden inputs remain private. Full end-to-end reproduction also requires the task packages, verifier builds, agent trajectories and access to the original model endpoints. The licenses for distributing the complete materials remain under review.

\section{Complete Task Inventory}
\label{app:tasks}

Table~\ref{tab:tasklist} lists all 258 tasks with their domain labels, comparison modes, and CPU and reference line counts. The H100 pass column records historical reference acceptance on version 1.2.0 rather than a separate current-version oracle replay for every agent trial. Construction counts come from task sources and acceptance logs, while experimental analyses separately freeze current task digests and category mappings.

{\footnotesize
\setlength{\tabcolsep}{2.4pt}
\renewcommand{\arraystretch}{0.95}
\begin{longtable}{@{}p{0.356\linewidth}p{0.268\linewidth}>{\centering\arraybackslash}p{0.078\linewidth}>{\raggedleft\arraybackslash}p{0.078\linewidth}>{\raggedleft\arraybackslash}p{0.078\linewidth}>{\centering\arraybackslash}p{\dimexpr0.142\linewidth-10\tabcolsep\relax}@{}}
\caption{All 258 task identities and construction metadata.}\label{tab:tasklist}\\
\toprule
Task & Domain & Compare & CPU LoC & Ref.\ LoC & H100 pass \\
\midrule
\endfirsthead
\toprule
Task & Domain & Compare & CPU LoC & Ref.\ LoC & H100 pass \\
\midrule
\endhead
\bottomrule
\endfoot
\texttt{ad-budget-pacing-auction} & advertising-systems & exact & 78 & 88 & \cmark \\
\texttt{algebra-gf2-big-elim} & dense-exact-algebra & exact & 286 & 447 & \cmark \\
\texttt{anim-cloth-ccd} & animation & exact & 338 & 361 & \cmark \\
\texttt{astro-clean-msclean} & astronomy & exact & 362 & 455 & \cmark \\
\texttt{astro-dedisp} & astronomy & exact & 209 & 352 & \cmark \\
\texttt{astro-transit-bls} & astronomy & exact & 121 & 145 & \cmark \\
\texttt{audio-landmark-fingerprint} & audio-processing & exact & 265 & 308 & \cmark \\
\texttt{bio-colinear-chain} & bioinformatics & exact & 120 & 154 & \cmark \\
\texttt{bio-debruijn-prune} & bioinformatics & exact & 158 & 175 & \cmark \\
\texttt{bio-felsenstein-gamma} & bioinformatics & numeric & 339 & 428 & \cmark \\
\texttt{bio-ld-popcount} & bioinformatics & exact & 205 & 276 & \cmark \\
\texttt{bio-metagenome-em} & metagenomics & exact & 94 & 100 & \cmark \\
\texttt{bio-minimizer-count} & bioinformatics & exact & 123 & 139 & \cmark \\
\texttt{bio-phmm-forward} & bioinformatics & exact & 141 & 189 & \cmark \\
\texttt{bio-rna-mccaskill} & bioinformatics & exact & 388 & 520 & \cmark \\
\texttt{bits-arx-collide} & bitwise-search & exact & 106 & 160 & \cmark \\
\texttt{bits-grundy-mex} & combinatorial-game-theory & exact & 210 & 304 & \cmark \\
\texttt{bits-lfsr-jump} & random-number-generation & exact & 195 & 207 & \cmark \\
\texttt{bits-nlfsr-lincomp} & bitwise-search & exact & 142 & 153 & \cmark \\
\texttt{bits-sbox-spectra} & bitwise-search & exact & 143 & 188 & \cmark \\
\texttt{chem-bonded-ff-energy} & computational-chemistry & exact & 370 & 475 & \cmark \\
\texttt{chem-dft-grid-xc} & computational-chemistry & exact & 129 & 177 & \cmark \\
\texttt{chem-dock-pose-mc} & computational-chemistry & exact & 376 & 445 & \cmark \\
\texttt{chem-fock-coulomb-s} & quantum-chemistry & numeric & 317 & 398 & \cmark \\
\texttt{chem-morgan-tanimoto} & cheminformatics & exact & 343 & 461 & \cmark \\
\texttt{chem-rmsd-kabsch-cluster} & computational-chemistry & exact & 232 & 281 & \cmark \\
\texttt{chem-stiff-reaction-ode} & computational-chemistry & numeric & 352 & 370 & \cmark \\
\texttt{cluster-kmedoids-pam} & clustering & exact & 255 & 379 & \cmark \\
\texttt{code-bcjr-turbo} & coding-theory & exact & 235 & 312 & \cmark \\
\texttt{code-ldpc-minsum-qc} & coding-theory & exact & 267 & 343 & \cmark \\
\texttt{code-polar-sc} & coding-theory & exact & 206 & 269 & \cmark \\
\texttt{code-rs-cauchy-gf256} & coding-theory & exact & 275 & 403 & \cmark \\
\texttt{code-viterbi-k9} & coding-theory & exact & 211 & 268 & \cmark \\
\texttt{code-vlc-selfsync} & compression & exact & 333 & 573 & \cmark \\
\texttt{codec-intdct-rle} & video-coding & exact & 311 & 362 & \cmark \\
\texttt{comp-andersen-pts} & compiler-analysis & exact & 340 & 392 & \cmark \\
\texttt{comp-dataflow-bitvec} & compilers & exact & 430 & 625 & \cmark \\
\texttt{compress-ibwt-mtf} & compression & exact & 181 & 305 & \cmark \\
\texttt{compress-lzw-decode} & compression & exact & 242 & 387 & \cmark \\
\texttt{compress-pkgmerge-huffman} & compression & exact & 108 & 115 & \cmark \\
\texttt{compress-rans-interleave} & compression & exact & 223 & 321 & \cmark \\
\texttt{count-tiling-mixed-holes} & combinatorial-counting & exact & 128 & 181 & \cmark \\
\texttt{count-walks-step-follow} & combinatorial-counting & exact & 112 & 170 & \cmark \\
\texttt{crypto-aes-avalanche} & cryptography & exact & 241 & 313 & \cmark \\
\texttt{crypto-bignum-montgomery} & dense-exact-algebra & exact & 400 & 498 & \cmark \\
\texttt{crypto-chacha-biasscan} & cryptography & exact & 235 & 311 & \cmark \\
\texttt{crypto-cpa-trace} & side-channel-analysis & exact & 145 & 198 & \cmark \\
\texttt{crypto-sha256-merkle} & cryptography & exact & 241 & 357 & \cmark \\
\texttt{db-bitslice-range} & databases & exact & 263 & 340 & \cmark \\
\texttt{db-colscan-bitpack} & databases & exact & 395 & 602 & \cmark \\
\texttt{db-cuckoo-filter} & databases & exact & 108 & 115 & \cmark \\
\texttt{db-hashjoin-skew} & databases & exact & 225 & 295 & \cmark \\
\texttt{db-posting-intersect} & databases & exact & 119 & 129 & \cmark \\
\texttt{db-roaring-boolean} & databases & exact & 125 & 142 & \cmark \\
\texttt{db-window-rank} & databases & exact & 211 & 186 & \cmark \\
\texttt{dense-int8-mlp-requant} & dense-linalg-tensor & exact & 149 & 246 & \cmark \\
\texttt{dense-ldlt-gp-loo} & dense-linalg-tensor & numeric & 167 & 198 & \cmark \\
\texttt{dense-lu-mixed-refine} & dense-linalg-tensor & numeric & 211 & 380 & \cmark \\
\texttt{dense-set-colmass-attn} & dense-linalg-tensor & numeric & 135 & 281 & \cmark \\
\texttt{dense-tucker-gated-fibre} & dense-linalg-tensor & numeric & 191 & 320 & \cmark \\
\texttt{dioph-pow5-pow7-square-sieve} & integer-search & exact & 139 & 189 & \cmark \\
\texttt{dioph-quartic-3y4-kw4} & integer-search & exact & 147 & 168 & \cmark \\
\texttt{dioph-theta-mixed-powers} & integer-search & exact & 112 & 176 & \cmark \\
\texttt{dp-align-twopiece} & dynamic-programming & exact & 155 & 223 & \cmark \\
\texttt{dp-grid-momentum} & dynamic-programming & exact & 163 & 189 & \cmark \\
\texttt{dp-interval-split} & dynamic-programming & exact & 101 & 157 & \cmark \\
\texttt{dp-knap-concave} & dynamic-programming & exact & 103 & 151 & \cmark \\
\texttt{dp-subset-sched} & dynamic-programming & exact & 155 & 210 & \cmark \\
\texttt{dp-treewidth-count} & graph-dynamic-programming & exact & 287 & 319 & \cmark \\
\texttt{econ-lob-multiasset-abm} & economics & exact & 418 & 538 & \cmark \\
\texttt{eda-fault-sim-parallel} & electronic-design-automation & exact & 99 & 112 & \cmark \\
\texttt{eda-maze-route-congestion} & electronic-design-automation & exact & 116 & 131 & \cmark \\
\texttt{eda-sta-slack} & electronic-design-automation & exact & 325 & 537 & \cmark \\
\texttt{eig-lobpcg-block} & sparse-linalg & numeric & 388 & 335 & \cmark \\
\texttt{energy-storage-wear-dp} & energy-systems & exact & 85 & 96 & \cmark \\
\texttt{energy-two-phase-flow} & reservoir-simulation & exact & 119 & 152 & \cmark \\
\texttt{enum-polyomino-pack} & combinatorial-enumeration & exact & 186 & 271 & \cmark \\
\texttt{fem-p1-assembly} & pde-numerics & exact & 334 & 470 & \cmark \\
\texttt{fft-conv3d-ringfilter-energy} & fft-spectral & numeric & 310 & 382 & \cmark \\
\texttt{fft-ntt-product-tree} & fft-spectral & exact & 223 & 354 & \cmark \\
\texttt{fft-spectral-burgers-forced} & fft-spectral & numeric & 266 & 372 & \cmark \\
\texttt{fft-stft-mixedradix-features} & fft-spectral & numeric & 274 & 402 & \cmark \\
\texttt{fin-credit-copula-var} & computational-finance & exact & 269 & 345 & \cmark \\
\texttt{fin-mc-bundled-american} & finance & exact & 255 & 311 & \cmark \\
\texttt{fin-network-clearing} & financial-networks & exact & 82 & 111 & \cmark \\
\texttt{fpsci-annealed-em-diag} & float-scientific & numeric & 173 & 266 & \cmark \\
\texttt{fpsci-chemomech-chain-rk4} & float-scientific & numeric & 185 & 192 & \cmark \\
\texttt{fpsci-rolling-joint-filter} & float-scientific & numeric & 180 & 221 & \cmark \\
\texttt{fpsci-tensor-diffusion-3d} & float-scientific & numeric & 185 & 224 & \cmark \\
\texttt{fv-euler-weno5} & pde-numerics & numeric & 218 & 248 & \cmark \\
\texttt{gen-pileup-genotype} & genomics & exact & 369 & 483 & \cmark \\
\texttt{gen-poa-polish} & genomics & exact & 300 & 458 & \cmark \\
\texttt{geo-adaptive-quadtree} & computational-geometry & exact & 325 & 439 & \cmark \\
\texttt{geo-dem-hydro} & geospatial & exact & 201 & 373 & \cmark \\
\texttt{geo-hull-batch} & computational-geometry & exact & 272 & 434 & \cmark \\
\texttt{geo-mcubes-int} & computational-geometry & exact & 423 & 501 & \cmark \\
\texttt{geo-pip-join} & computational-geometry & exact & 260 & 365 & \cmark \\
\texttt{geo-psha-hazard} & geoscience & numeric & 100 & 112 & \cmark \\
\texttt{geom-qem-decimate} & geometry & exact & 316 & 447 & \cmark \\
\texttt{gfx-texcomp-encode} & graphics & exact & 381 & 425 & \cmark \\
\texttt{gfx-vector-path-raster} & graphics & exact & 385 & 599 & \cmark \\
\texttt{graph-apsp-blocked-fw} & graph-analytics & exact & 218 & 274 & \cmark \\
\texttt{graph-auction-lap} & graph-algorithms & exact & 242 & 343 & \cmark \\
\texttt{graph-bipartite-hk} & graph-algorithms & exact & 191 & 216 & \cmark \\
\texttt{graph-bottleneck-spectrum} & graph-analytics & exact & 202 & 320 & \cmark \\
\texttt{graph-bridges-articulation} & graph-analytics & exact & 232 & 311 & \cmark \\
\texttt{graph-closeness-msbfs} & graph-analytics & exact & 164 & 197 & \cmark \\
\texttt{graph-johnson-apsp} & graph-analytics & exact & 179 & 274 & \cmark \\
\texttt{graph-kcore-peel} & graph-analytics & exact & 358 & 408 & \cmark \\
\texttt{graph-khop-coverage} & graph-analytics & exact & 154 & 204 & \cmark \\
\texttt{graph-labelprop-penalized} & graph-analytics & exact & 153 & 241 & \cmark \\
\texttt{graph-louvain-modularity} & graphs & exact & 378 & 554 & \cmark \\
\texttt{graph-maxflow-batch} & graph-algorithms & exact & 384 & 541 & \cmark \\
\texttt{graph-mincut-stoer-wagner} & graph-algorithms & exact & 146 & 271 & \cmark \\
\texttt{graph-node2vec-walks} & graph-analytics & exact & 300 & 432 & \cmark \\
\texttt{graph-scc-directed} & graph-analytics & exact & 308 & 600 & \cmark \\
\texttt{graph-stress-centrality} & graph-analytics & exact & 188 & 227 & \cmark \\
\texttt{graph-timewindow-arrival} & graph-analytics & exact & 186 & 270 & \cmark \\
\texttt{graph-weighted-triangles} & graph-analytics & exact & 196 & 289 & \cmark \\
\texttt{image-boxfeat-nms} & image-signal & exact & 215 & 259 & \cmark \\
\texttt{image-ccl-graded} & image-signal & exact & 230 & 267 & \cmark \\
\texttt{image-demosaic-bayer} & camera-isp & exact & 293 & 382 & \cmark \\
\texttt{image-dwt-lifting} & image-coding & exact & 331 & 393 & \cmark \\
\texttt{image-edt-ridge} & image-signal & exact & 206 & 264 & \cmark \\
\texttt{image-rank-open} & image-signal & exact & 169 & 192 & \cmark \\
\texttt{image-sig-cic-peaks} & image-signal & exact & 159 & 170 & \cmark \\
\texttt{image-tile-equalize} & image-signal & exact & 180 & 226 & \cmark \\
\texttt{ir-bm25-blockmax-topk} & nlp-information-retrieval & exact & 347 & 437 & \cmark \\
\texttt{ir-graph-ann-search} & information-retrieval & exact & 252 & 373 & \cmark \\
\texttt{krylov-gmres-restart} & sparse-linalg & numeric & 242 & 277 & \cmark \\
\texttt{mat-ebsd-grain-texture} & materials-science & exact & 458 & 577 & \cmark \\
\texttt{mat-grain-sparse-mpf} & materials-science & exact & 301 & 368 & \cmark \\
\texttt{math-certified-root-isolation} & certified-numerics & exact & 91 & 100 & \cmark \\
\texttt{mc-clock-diag-spin} & monte-carlo & exact & 163 & 216 & \cmark \\
\texttt{md-lincs-constraints} & molecular-dynamics & numeric & 725 & 941 & \cmark \\
\texttt{med-ct-backproject} & medical-imaging & exact & 207 & 256 & \cmark \\
\texttt{med-pet-listmode} & medical-imaging & exact & 124 & 170 & \cmark \\
\texttt{ml-beam-search-int} & machine-learning-systems & exact & 244 & 354 & \cmark \\
\texttt{ml-block-quant-optimizer} & machine-learning-systems & exact & 102 & 142 & \cmark \\
\texttt{ml-conv-resblock-fp16} & machine-learning-systems & numeric & 273 & 319 & \cmark \\
\texttt{ml-embedbag-int8} & machine-learning-systems & exact & 204 & 291 & \cmark \\
\texttt{ml-forest-infer-quant} & machine-learning-systems & exact & 326 & 386 & \cmark \\
\texttt{ml-gbdt-hist-split} & machine-learning-systems & exact & 356 & 451 & \cmark \\
\texttt{ml-gnn-sage-layer} & machine-learning-systems & exact & 223 & 358 & \cmark \\
\texttt{ml-gru-seq-persistent} & machine-learning-systems & exact & 223 & 319 & \cmark \\
\texttt{ml-isotonic-pava} & machine-learning-systems & exact & 247 & 455 & \cmark \\
\texttt{ml-lda-gibbs-sync} & machine-learning-systems & exact & 256 & 365 & \cmark \\
\texttt{ml-moe-dispatch} & machine-learning-systems & exact & 238 & 399 & \cmark \\
\texttt{ml-pq-adc-search} & machine-learning-systems & exact & 255 & 393 & \cmark \\
\texttt{ml-snn-lif-sparse} & machine-learning-systems & exact & 207 & 328 & \cmark \\
\texttt{net-bgp-pathvector} & networking & exact & 292 & 425 & \cmark \\
\texttt{net-lpm-fib} & networking & exact & 250 & 336 & \cmark \\
\texttt{net-tcp-reassembly} & networking & exact & 99 & 158 & \cmark \\
\texttt{nlp-kneser-ney-lm} & nlp-information-retrieval & exact & 352 & 406 & \cmark \\
\texttt{num-exact-gemv-superacc} & numerics & exact & 274 & 316 & \cmark \\
\texttt{numfn-cfrac-period} & number-theory & exact & 80 & 87 & \cmark \\
\texttt{numfn-gfn-abundance} & integer-search & exact & 111 & 190 & \cmark \\
\texttt{numfn-oddsigma-aliquot} & integer-search & exact & 212 & 245 & \cmark \\
\texttt{numfn-popbase-euler} & integer-search & exact & 86 & 117 & \cmark \\
\texttt{numfn-primecount-lucy} & integer-search & exact & 202 & 312 & \cmark \\
\texttt{numfn-tonelli-batch} & number-theory & exact & 157 & 134 & \cmark \\
\texttt{opt-2opt-tours} & combinatorial-optimization & exact & 178 & 282 & \cmark \\
\texttt{opt-admm-tv-batch} & signal-restoration & numeric & 282 & 429 & \cmark \\
\texttt{opt-arc-consistency} & constraint-programming & exact & 292 & 330 & \cmark \\
\texttt{opt-binpack-bestfit} & logistics-optimization & exact & 276 & 301 & \cmark \\
\texttt{opt-bnb-mdknap} & combinatorial-optimization & exact & 285 & 393 & \cmark \\
\texttt{opt-flowshop-neh} & production-scheduling & exact & 212 & 342 & \cmark \\
\texttt{or-grid-n2-contingency} & operations-research & exact & 312 & 341 & \cmark \\
\texttt{or-vrptw-savings-ls} & operations-research & exact & 366 & 501 & \cmark \\
\texttt{ot-sinkhorn-logdomain} & numerical-optimization & numeric & 213 & 227 & \cmark \\
\texttt{particles-fixedpoint-md} & particles-nbody & exact & 172 & 270 & \cmark \\
\texttt{particles-knn-mutual-rings} & particles-nbody & exact & 221 & 313 & \cmark \\
\texttt{particles-pm-crossspecies} & particles-nbody & exact & 170 & 242 & \cmark \\
\texttt{particles-screened-softcore} & particles-nbody & numeric & 133 & 166 & \cmark \\
\texttt{pde-adi-heat-tridiag} & pde-numerics & numeric & 376 & 497 & \cmark \\
\texttt{pde-adjoint-4dvar} & pde-numerics & numeric & 402 & 598 & \cmark \\
\texttt{pde-dg-advection} & pde-numerics & numeric & 339 & 443 & \cmark \\
\texttt{pde-eikonal-fastsweep} & pde-numerics & numeric & 162 & 179 & \cmark \\
\texttt{pde-multigrid-varcoef} & pde-numerics & numeric & 436 & 519 & \cmark \\
\texttt{pde-swe-hllc-muscl} & pde-numerics & numeric & 374 & 500 & \cmark \\
\texttt{phys-cellular-potts-cpm} & biophysics & exact & 181 & 222 & \cmark \\
\texttt{phys-dpd-pairwise} & mesoscale-dynamics & exact & 175 & 252 & \cmark \\
\texttt{phys-dslash-su3} & lattice-qcd & numeric & 238 & 334 & \cmark \\
\texttt{phys-dsmc-collisions} & rarefied-gas-dynamics & exact & 182 & 232 & \cmark \\
\texttt{phys-eam-metal-md} & molecular-dynamics & exact & 198 & 277 & \cmark \\
\texttt{phys-mc-neutron-xs} & nuclear-physics & exact & 332 & 460 & \cmark \\
\texttt{phys-percolation-newmanziff} & statistical-physics & exact & 120 & 183 & \cmark \\
\texttt{phys-qsim-statevec} & quantum-simulation & numeric & 327 & 409 & \cmark \\
\texttt{phys-sn-transport-sweep} & nuclear-physics & numeric & 146 & 221 & \cmark \\
\texttt{phys-sw-3body-md} & molecular-dynamics & exact & 202 & 274 & \cmark \\
\texttt{prot-psm-fragindex} & proteomics & exact & 484 & 751 & \cmark \\
\texttt{remote-hyperspectral-unmix} & remote-sensing & exact & 135 & 173 & \cmark \\
\texttt{robo-ogm-ray-fuse} & robotics & exact & 288 & 338 & \cmark \\
\texttt{robo-orca-fleet} & robotics & exact & 306 & 343 & \cmark \\
\texttt{robo-prm-armcheck} & robotics & exact & 372 & 630 & \cmark \\
\texttt{robo-viewshed-siting} & robotics & exact & 194 & 278 & \cmark \\
\texttt{seis-pick-locate} & seismology & exact & 343 & 461 & \cmark \\
\texttt{seis-rtm-reversible} & seismology & exact & 364 & 469 & \cmark \\
\texttt{sem-poisson-matfree} & pde-numerics & numeric & 429 & 509 & \cmark \\
\texttt{sig-kalman-track-batch} & signal-processing & numeric & 404 & 489 & \cmark \\
\texttt{sig-polyphase-resample} & signal-processing & exact & 234 & 293 & \cmark \\
\texttt{sim-int-gillespie-batch} & simulators & exact & 163 & 194 & \cmark \\
\texttt{sim-predprey-grass-lattice} & simulators & exact & 233 & 287 & \cmark \\
\texttt{sim-ring-brakelight-traffic} & simulators & exact & 155 & 194 & \cmark \\
\texttt{sim-tiny-vm-batch} & simulators & exact & 177 & 207 & \cmark \\
\texttt{smc-pfilter-intweights} & stochastic-simulation & exact & 177 & 296 & \cmark \\
\texttt{sparse-adaptive-approx-inverse} & sparse-numerical-linear-algebra & exact & 109 & 120 & \cmark \\
\texttt{sparse-hubauth-intnorm} & sparse-linalg & exact & 173 & 210 & \cmark \\
\texttt{sparse-jpcolor-gs} & sparse-linalg & exact & 205 & 266 & \cmark \\
\texttt{sparse-mttkrp-cp} & sparse-linalg & exact & 241 & 317 & \cmark \\
\texttt{sparse-pcg-neumann2} & sparse-linalg & numeric & 220 & 268 & \cmark \\
\texttt{sparse-spgemm-pathcount} & sparse-linalg & exact & 139 & 302 & \cmark \\
\texttt{sparse-supernodal-cholesky-etree} & sparse-direct-solvers & numeric & 307 & 474 & \cmark \\
\texttt{sparse-symgs-modp} & sparse-linalg & exact & 178 & 190 & \cmark \\
\texttt{speech-kws-dtw-cascade} & speech & exact & 282 & 446 & \cmark \\
\texttt{speech-wfst-token-pass} & speech & exact & 265 & 461 & \cmark \\
\texttt{stencil-four-species} & stencil-pde & exact & 166 & 195 & \cmark \\
\texttt{stencil-lattice-gas} & stencil-pde & exact & 168 & 236 & \cmark \\
\texttt{stencil-skew-topple} & stencil-pde & exact & 154 & 282 & \cmark \\
\texttt{store-dedup-cdc} & storage-systems & exact & 229 & 497 & \cmark \\
\texttt{store-object-gc} & storage & exact & 86 & 155 & \cmark \\
\texttt{str-fmindex-backsearch} & strings & exact & 192 & 239 & \cmark \\
\texttt{str-landau-kdiff} & strings & exact & 137 & 172 & \cmark \\
\texttt{str-lz77-greedy} & compression & exact & 258 & 440 & \cmark \\
\texttt{str-myers-bitparallel} & strings & exact & 277 & 337 & \cmark \\
\texttt{str-nfa-monoid-scan} & strings & exact & 115 & 152 & \cmark \\
\texttt{stream-dfa-multimatch} & data-movement & exact & 227 & 253 & \cmark \\
\texttt{struct-bvh-blob-xray} & data-structures & numeric & 258 & 378 & \cmark \\
\texttt{struct-celf-multicover} & data-structures & exact & 156 & 231 & \cmark \\
\texttt{struct-cuckoo-build} & data-structures & exact & 243 & 318 & \cmark \\
\texttt{struct-hash-ttl-ledger} & data-structures & exact & 274 & 373 & \cmark \\
\texttt{struct-lsm-merge} & data-structures & exact & 272 & 515 & \cmark \\
\texttt{struct-segtree-lazy-batch} & data-structures & exact & 299 & 449 & \cmark \\
\texttt{struct-suffix-repeats} & data-structures & exact & 260 & 336 & \cmark \\
\texttt{struct-wavelet-quantile} & data-structures & exact & 98 & 111 & \cmark \\
\texttt{sys-cachesim-partition} & computer-architecture & exact & 373 & 469 & \cmark \\
\texttt{sys-joinorder-dp} & query-optimization & exact & 88 & 95 & \cmark \\
\texttt{sys-mva-queueing} & systems-performance & numeric & 235 & 348 & \cmark \\
\texttt{sys-packet-classify-bv} & networking & exact & 240 & 282 & \cmark \\
\texttt{sys-pdes-timewindow} & systems-simulation & exact & 174 & 342 & \cmark \\
\texttt{text-bpe-tokenize} & text & exact & 373 & 620 & \cmark \\
\texttt{text-jsonl-log-agg} & text-processing & exact & 144 & 151 & \cmark \\
\texttt{text-minhash-lsh} & text & exact & 319 & 604 & \cmark \\
\texttt{text-unicode-grapheme-normalize} & unicode-text-processing & exact & 143 & 153 & \cmark \\
\texttt{tree-lca-pathagg} & trees & exact & 211 & 376 & \cmark \\
\texttt{ts-matrix-profile} & time-series & exact & 208 & 235 & \cmark \\
\texttt{video-inloop-deblock} & video-codecs & exact & 79 & 104 & \cmark \\
\texttt{video-temporal-warp-denoise} & video-restoration & exact & 84 & 112 & \cmark \\
\texttt{vis-blockmatch-me} & video-coding & exact & 265 & 346 & \cmark \\
\texttt{vis-bundle-adjust-schur} & photogrammetry & numeric & 396 & 524 & \cmark \\
\texttt{vis-event-motion} & event-vision & exact & 76 & 93 & \cmark \\
\texttt{vis-fast-ring} & computer-vision & exact & 355 & 371 & \cmark \\
\texttt{vis-hough-lines} & computer-vision & exact & 384 & 479 & \cmark \\
\texttt{vis-pyramid-lk-flow} & computer-vision & exact & 349 & 333 & \cmark \\
\texttt{vis-ransac-homog} & computer-vision & exact & 270 & 330 & \cmark \\
\texttt{vis-sgm-census} & computer-vision & exact & 313 & 364 & \cmark \\
\texttt{vis-slic-superpixel} & computer-vision & exact & 293 & 372 & \cmark \\
\texttt{vis-sparse-volume-render} & volume-visualization & exact & 70 & 93 & \cmark \\
 
\end{longtable}
}

\clearpage
\section{Measurement Reliability on Matched Inputs}
\label{app:matched}

\paragraph{Repeated generation on 60 tasks.}
We divide 257 tasks with October timings into thirds by reference strength (Appendix~\ref{app:attribution}). We then keep unflagged tasks on which the archived Astra~6.2 and Sol~6.1 ports passed all five grades. We draw 20 tasks without replacement from each group of 56, 81 and 76 eligible tasks. This selection favors past successes, so coverage on these 60 tasks cannot be extrapolated to the full suite.

Astra~6.2, Sol~6.1 and DeepSeek V4.1 Flash 1017 each produce three ports per task with distinct source hashes. Astra uses Codex~0.167.2 with a ChatGPT subscription and a remote executor. Sol uses Codex~0.162.0 via LiteLLM. DeepSeek uses Proximus (Codex in Table~\ref{tab:fullsuite}). We observe \texttt{ptxas} register diagnostics in command output during 154 of 180 Astra attempts. No agent receives H100 feedback. The comparisons include differences in tooling.

We match input hashes across all nine new ports on each task. Each port receives five input sets, giving 2,700 grades. Each valid grade includes eight paired rounds on an exclusive H100. In a separate control, we run the two archived ports on those same inputs (600 grades, Section~\ref{sec:gap}). To compare runtimes, we take each port's geometric mean over eight rounds per grade and compare the medians across grades. The ports may run on different cards.

\paragraph{What changes the tenfold decision?}
A grade counts as a success if the port passes and $R>10$. Within each task and system, we compare ten input pairs per port (30 pairs) and three port pairs per input set (15 pairs). Table~\ref{tab:matched-attempts} averages disagreement rates over tasks. For both this table and the paired differences in Section~\ref{sec:gap} on these 60 tasks, we resample whole tasks within strata 10,000 times. The 95\% percentile intervals condition on the observed attempts and inputs.

\begin{table}[h]
\centering
\caption{\textbf{Disagreement across input sets and across attempts} (\%). The difference is attempts minus inputs in percentage points. The last two columns split disagreements among 900 attempt pairs per system. Pairs within tasks share observations.}
\label{tab:matched-attempts}
\small
\begin{tabular*}{\linewidth}{@{\extracolsep{\fill}}llrrrrr@{}}
\toprule
System & Harness & Change inputs & Change attempts & Difference [95\% CI] & Both pass & One fails \\
\midrule
Astra~6.2 & Codex & 4.1 & 9.8 & $5.7\ [1.3,10.7]$ & 78 & 10 \\
Sol~6.1 & Codex & 2.2 & 7.8 & $5.6\ [1.7,10.1]$ & 50 & 20 \\
DeepSeek & Proximus & 1.3 & 6.4 & $5.1\ [1.1,9.6]$ & 18 & 40 \\
 
\bottomrule
\end{tabular*}
\end{table}

\paragraph{Aggregating five grades per program.}
A port clears $10\times$ with five passes and a median $R>10$. Across three rounds of 60 tasks, Astra clears it on 34, 32 and 31 tasks, Sol on 14, 14 and 12, and DeepSeek on 6, 7 and 6. All three attempts clear it on 29, 10 and 4 tasks, respectively. Of 180 attempt pairs per system, 14, 12 and 10 disagree under this rule. We average the three outcomes per task before comparing agents. These runs are separate from the leaderboard and the Sonnet pilot (Appendix~\ref{app:feedback}).

\paragraph{Replaying October leaders on 88 tasks.}
Among the 251 tasks in Figure~\ref{fig:margin}, we take all unflagged contests with leads below 10\% (28) or from 10\% to below 20\% (30) and sample 30 of the remaining 160. We give the original top two ports five shared input sets (880 grades), excluding one task with a failed grade from winner comparisons. A reversal requires a strictly higher $R$ for the runner-up. We also compare the same ports across all 20 ordered pairs of distinct inputs per task. We resample tasks within each group for Table~\ref{tab:matched-replay}.

\begin{table}[h]
\centering
\caption{\textbf{Reversals by original margin} $R_{\mathrm{leader}}/R_{\mathrm{runner\text{-}up}}-1$. Matched and crossed columns give mean reversal rates. The difference is matched minus crossed in percentage points, computed before rounding. The last column compares medians over five grades.}
\label{tab:matched-replay}
\small
\begin{tabular*}{\linewidth}{@{\extracolsep{\fill}}lrrrrr@{}}
\toprule
Original margin & Tasks & Matched & Crossed & Difference [95\% CI] & Median reversals \\
\midrule
Below 10\% & 27 & 28.1\% & 26.5\% & $+1.7\ [-1.5,4.8]$ & 5/27 \\
10\% to below 20\% & 30 & 26.7\% & 26.8\% & $-0.2\ [-5.2,5.0]$ & 5/30 \\
At least 20\% & 30 & 3.3\% & 3.5\% & $-0.2\ [-0.8,0.3]$ & 1/30 \\
 
\bottomrule
\end{tabular*}
\end{table}

\paragraph{Timing control.}
The two programs ran on the same physical H100 in only 11 of 435 matched comparisons. On the same 440 input sets we also ran the reference as both candidate and baseline. All 440 grades passed, with $\max(R,1/R)>1.1$ in 32 cases. This measures variation for identical code. The geometric mean of round ratios and the median candidate time can select different winners. For original leads below 10\%, they disagree on 21 of 135 matched comparisons. The control cannot isolate the cause of a reversal or establish a universal margin for a reliable lead. The offline script \nolinkurl{scripts/paper_matched.py} regenerates both tables from the frozen outcomes.

}

\begin{thebibliography}{22}
\providecommand{\natexlab}[1]{#1}
\providecommand{\url}[1]{\texttt{#1}}
\expandafter\ifx\csname urlstyle\endcsname\relax
  \providecommand{\doi}[1]{doi: #1}\else
  \providecommand{\doi}{doi: \begingroup \urlstyle{rm}\Url}\fi

\bibitem[Davis et~al.(2025)Davis, Nichols, Khillan, and Bhatele]{davis2025parevalrepo}
Davis, J.~H., Nichols, D., Khillan, I., and Bhatele, A.
\newblock {ParEval-Repo: A Benchmark Suite for Evaluating LLMs with Repository-level HPC Translation Tasks}.
\newblock In \emph{Proceedings of the 54th International Conference on Parallel Processing}, pp.\  94--103. ACM, 2025.
\newblock \doi{10.1145/3754598.3754669}.

\bibitem[Du et~al.(2024)Du, Luu, Ji, Liu, and Ng]{du2024mercury}
Du, M., Luu, A.~T., Ji, B., Liu, Q., and Ng, S.-K.
\newblock {Mercury: A Code Efficiency Benchmark for Code Large Language Models}.
\newblock In \emph{Advances in Neural Information Processing Systems}, volume~37, pp.\  16601--16622, 2024.
\newblock \doi{10.52202/079017-0529}.
\newblock URL \url{https://arxiv.org/abs/2402.07844}.

\bibitem[Du et~al.(2026)Du, Luu, Huang, and Ng]{du2026measuringchecker}
Du, M., Luu, A.~T., Huang, D., and Ng, S.-K.
\newblock {Measuring the Checker: Mutation Analysis for GPU-Kernel Benchmark Oracles}.
\newblock \emph{arXiv preprint arXiv:2609.22220}, 2026.
\newblock \doi{10.48550/arXiv.2609.22220}.
\newblock URL \url{https://arxiv.org/abs/2609.22220}.

\bibitem[He et~al.(2026)He, Liu, Du, Yan, Fan, Huang, Zheng, Yuan, and Ma]{he2026sweperf}
He, X., Liu, Q., Du, M., Yan, L., Fan, Z., Huang, Y., Zheng, Y., Yuan, Z., and Ma, Z.
\newblock {SWE-Perf: Can Language Models Optimize Code Performance on Real-World Repositories?}
\newblock In \emph{Proceedings of the 43rd International Conference on Machine Learning}, volume 306 of \emph{Proceedings of Machine Learning Research}, pp.\  41651--41666. PMLR, 2026.
\newblock URL \url{https://proceedings.mlr.press/v306/he26y.html}.

\bibitem[Huang et~al.(2026{\natexlab{a}})Huang, Du, Zhang, Lin, Luo, Zhang, and Ng]{huang2025nexus}
Huang, D., Du, M., Zhang, J.~M., Lin, Z., Luo, M., Zhang, Q., and Ng, S.-K.
\newblock {Nexus: Execution-Grounded Multi-Agent Test Oracle Synthesis}.
\newblock In \emph{ICML 2026 Workshop on Deep Learning for Code (DL4C)}, 2026{\natexlab{a}}.
\newblock \doi{10.48550/arXiv.2510.26423}.
\newblock URL \url{https://arxiv.org/abs/2510.26423}.

\bibitem[Huang et~al.(2026{\natexlab{b}})Huang, Zhang, Harman, Du, and Cui]{huang2026incorrectcode}
Huang, D., Zhang, J.~M., Harman, M., Du, M., and Cui, H.
\newblock {Measuring the Influence of Incorrect Code on Test Generation}.
\newblock In \emph{Proceedings of the IEEE/ACM 48th International Conference on Software Engineering}, pp.\  156--168. ACM, 2026{\natexlab{b}}.
\newblock \doi{10.1145/3744916.3764532}.
\newblock URL \url{https://arxiv.org/abs/2409.09464}.

\bibitem[Liu et~al.(2026)Liu, Guo, Yuan, Zhang, Shen, Wang, and Hu]{liu2026oakforge}
Liu, Z., Guo, M., Yuan, S., Zhang, J., Shen, J., Wang, Z., and Hu, Z.
\newblock {OAK-Forge: Measuring and Mitigating Verdict Errors in AI-Infrastructure Agents}.
\newblock \emph{arXiv preprint arXiv:2612.09760}, 2026.

\bibitem[Ma et~al.(2026)Ma, Hashemi, Yazdanbakhsh, Swersky, Press, Li, Reddi, and Ranganathan]{ma2025swefficiency}
Ma, J.~J., Hashemi, M., Yazdanbakhsh, A., Swersky, K., Press, O., Li, E., Reddi, V.~J., and Ranganathan, P.
\newblock {SWE-fficiency: Can Language Models Optimize Real-World Repositories on Real Workloads?}
\newblock In \emph{Proceedings of the 43rd International Conference on Machine Learning}, volume 306 of \emph{Proceedings of Machine Learning Research}, pp.\  84389--84427. PMLR, 2026.
\newblock URL \url{https://proceedings.mlr.press/v306/ma26l.html}.

\bibitem[{Moonshot AI}(2026)]{moonshot2026kimipricing}
{Moonshot AI}.
\newblock {Kimi API} platform: Model inference pricing.
\newblock \url{https://platform.kimi.ai/docs/pricing/chat}, 2026.
\newblock Accessed October 22, 2026; public USD token prices for \texttt{kimi-k2.6}.

\bibitem[Mukunoki et~al.(2026)Mukunoki, Mikasa, Hayashi, Hoshino, and Katagiri]{mukunoki2026deoptreopt}
Mukunoki, D., Mikasa, R., Hayashi, S., Hoshino, T., and Katagiri, T.
\newblock {LLM-Based Porting of Optimized C++ to CUDA Through Deoptimization and Reoptimization}.
\newblock \emph{arXiv preprint arXiv:2606.06063}, 2026.

\bibitem[Nichols et~al.(2024)Nichols, Davis, Xie, Rajaram, and Bhatele]{nichols2024pareval}
Nichols, D., Davis, J.~H., Xie, Z., Rajaram, A., and Bhatele, A.
\newblock {Can Large Language Models Write Parallel Code?}
\newblock In \emph{Proceedings of the 33rd International Symposium on High-Performance Parallel and Distributed Computing}, pp.\  281--294. ACM, 2024.
\newblock \doi{10.1145/3625549.3658689}.

\bibitem[{OpenAI}(2026)]{openai2026astrapricing}
{OpenAI}.
\newblock {GPT-6 Astra}: Model and {API} pricing.
\newblock \url{https://developers.openai.com/api/docs/models/gpt-6-astra}, 2026.
\newblock Accessed October 22, 2026; Standard-tier public tariff.

\bibitem[Ouyang et~al.(2025)Ouyang, Guo, Arora, Zhang, Hu, R{\'e}, and Mirhoseini]{ouyang2025kernelbench}
Ouyang, A., Guo, S., Arora, S., Zhang, A.~L., Hu, W., R{\'e}, C., and Mirhoseini, A.
\newblock {KernelBench: Can LLMs Write Efficient GPU Kernels?}
\newblock In \emph{Proceedings of the 42nd International Conference on Machine Learning}, volume 267 of \emph{Proceedings of Machine Learning Research}, pp.\  47356--47415. PMLR, 2025.
\newblock URL \url{https://proceedings.mlr.press/v267/ouyang25a.html}.

\bibitem[Press et~al.(2025)Press, Amos, Zhao, Wu, Ainsworth, Krupke, Kidger, Sajed, Stellato, Park, Bosch, Meril, Steppi, Zharmagambetov, Zhang, P{\'e}rez-Pi{\~n}eiro, Mercurio, Zhan, Abramovich, Lieret, Zhang, Huang, Bethge, and Press]{press2025algotune}
Press, O., Amos, B., Zhao, H., Wu, Y., Ainsworth, S.~K., Krupke, D., Kidger, P., Sajed, T., Stellato, B., Park, J., Bosch, N., Meril, E., Steppi, A., Zharmagambetov, A., Zhang, F., P{\'e}rez-Pi{\~n}eiro, D., Mercurio, A., Zhan, N., Abramovich, T., Lieret, K., Zhang, H., Huang, S., Bethge, M., and Press, O.
\newblock {AlgoTune: Can Language Models Speed Up General-Purpose Numerical Programs?}
\newblock In \emph{Advances in Neural Information Processing Systems}, volume~38, pp.\  118982--119027, 2025.
\newblock \doi{10.52202/085713-3585}.
\newblock URL \url{https://arxiv.org/abs/2507.15887}.

\bibitem[Qing et~al.(2025)Qing, Zhu, Du, Guo, Zhuo, Zhang, Zhang, Cui, Yiu, Huang, Ng, and Luu]{qing2025effibenchx}
Qing, Y., Zhu, B., Du, M., Guo, Z., Zhuo, T.~Y., Zhang, Q., Zhang, J.~M., Cui, H., Yiu, S.-M., Huang, D., Ng, S.-K., and Luu, A.~T.
\newblock {EffiBench-X: A Multi-Language Benchmark for Measuring Efficiency of LLM-Generated Code}.
\newblock In \emph{Advances in Neural Information Processing Systems}, volume~38, pp.\  82577--82620, 2025.
\newblock \doi{10.52202/085713-2491}.
\newblock URL \url{https://arxiv.org/abs/2505.13004}.

\bibitem[Shetty et~al.(2025)Shetty, Jain, Liu, Kethanaboyina, Sen, and Stoica]{shetty2025gso}
Shetty, M., Jain, N., Liu, J., Kethanaboyina, V., Sen, K., and Stoica, I.
\newblock {GSO: Challenging Software Optimization Tasks for Evaluating SWE-Agents}.
\newblock In \emph{Advances in Neural Information Processing Systems}, volume~38, pp.\  167761--167804, 2025.
\newblock \doi{10.52202/085713-5054}.
\newblock URL \url{https://arxiv.org/abs/2505.23671}.

\bibitem[Song et~al.(2026)Song, Bu, Wang, and Zhou]{song2026acceleval}
Song, C., Bu, T., Wang, M., and Zhou, Z.
\newblock {AccelEval: A Whole-Program Benchmark for LLM-Generated CPU-to-GPU Code Acceleration}.
\newblock In \emph{Advances in Neural Information Processing Systems (NeurIPS), Evaluations and Datasets Track}, 2026.
\newblock URL \url{https://openreview.net/forum?id=vM4e4oWq49}.

\bibitem[Sun et~al.(2026)Sun, He, Wang, and Zhu]{sun2026gpuphysbench}
Sun, Y., He, J., Wang, S., and Zhu, B.
\newblock {GPUPhysBench: Benchmarking Coding Agents for Correct and Efficient GPU Physics Simulation}.
\newblock \emph{arXiv preprint arXiv:2609.35639}, 2026.

\bibitem[Wu et~al.(2026)Wu, Ge, Chen, Zhang, Wu, Xie, Li, Peng, Zhang, Huang, Du, Huang, Zhang, Zhuo, and Ng]{wu2026lastsecure}
Wu, T., Ge, C., Chen, P., Zhang, F., Wu, Y., Xie, Y., Li, J., Peng, C., Zhang, K., Huang, D., Du, M., Huang, Y., Zhang, J., Zhuo, T.~Y., and Ng, S.-K.
\newblock {Last Secure Code Benchmark: Is the Code You Vibe Secure?}
\newblock \emph{arXiv preprint arXiv:2610.14766}, 2026.
\newblock \doi{10.48550/arXiv.2610.14766}.
\newblock URL \url{https://arxiv.org/abs/2610.14766}.

\bibitem[Wu et~al.(2025)Wu, Pan, Xie, Zhou, Zhao, Ma, Du, Mao, Luu, and Wang]{wu2025antileakbench}
Wu, X., Pan, L., Xie, Y., Zhou, R., Zhao, S., Ma, Y., Du, M., Mao, R., Luu, A.~T., and Wang, W.~Y.
\newblock {AntiLeakBench: Preventing Data Contamination by Automatically Constructing Benchmarks with Updated Real-World Knowledge}.
\newblock In \emph{Proceedings of the 63rd Annual Meeting of the Association for Computational Linguistics (Volume 1: Long Papers)}, pp.\  18403--18419. Association for Computational Linguistics, 2025.
\newblock \doi{10.18653/v1/2025.acl-long.901}.
\newblock URL \url{https://aclanthology.org/2025.acl-long.901/}.

\bibitem[Zhang et~al.(2026{\natexlab{a}})Zhang, Domke, Zhuang, Wu, Bai, and Wahib]{zhang2026omokage}
Zhang, L., Domke, J., Zhuang, C., Wu, D., Bai, Z., and Wahib, M.
\newblock {Omokage: Understanding How Agents Develop and Optimize HPC Kernels on GPUs}.
\newblock \emph{arXiv preprint arXiv:2611.39217}, 2026{\natexlab{a}}.

\bibitem[Zhang et~al.(2026{\natexlab{b}})Zhang, Yu, Wang, Fan, Reed, Mirhoseini, and Su]{zhang2026kernelbenchverified}
Zhang, Y., Yu, P., Wang, J., Fan, M.~X., Reed, J., Mirhoseini, A., and Su, W.
\newblock {KernelBench-Verified: Do LLM-Generated Kernels Actually Beat PyTorch?}
\newblock \emph{arXiv preprint arXiv:2607.16241}, 2026{\natexlab{b}}.

\end{thebibliography}
\end{document}